\documentclass[12pt]{iopart}
\usepackage{url}
\RequirePackage[T1]{fontenc}
\RequirePackage{graphicx}
\RequirePackage{mathptmx}
\RequirePackage{lmodern}
\RequirePackage[numbers,sort&compress]{natbib}
\RequirePackage[colorlinks,citecolor=blue,urlcolor=blue,linkcolor=blue]{hyperref}

\usepackage{bm}
\usepackage{amssymb}
\usepackage{color}
\usepackage{xcolor}
\usepackage{array}
\usepackage{textcomp}
\usepackage{tabularx}
\usepackage{caption}
\usepackage{subcaption}
\expandafter\let\csname equation*\endcsname\relax
\expandafter\let\csname endequation*\endcsname\relax
\usepackage{amsmath}
\usepackage{booktabs}
\usepackage{multirow}
\usepackage{float}
\usepackage{adjustbox}
\usepackage[section]{placeins}


\usepackage{xspace}
\usepackage{tikz}
\usetikzlibrary{arrows.meta,calc}

\usepackage{siunitx}

\usepackage{parskip}
\makeatletter
\def\@fnsymbol#1{\ifnum#1>0 \@arabic{#1}\fi}
\renewcommand\thefootnote{\ifnum\c@footnote>0 \arabic{footnote}\fi}
\def\@makefnmark{\hbox{$^{\@thefnmark}$}}
\long\def\@makefntext#1{\parindent 1em\noindent\makebox[1em][l]{\footnotesize$^{\@thefnmark}$}\footnotesize\rm #1}
\makeatother
\newcommand{\pT}{\ensuremath{p_\mathrm{T}}\xspace}

\newcommand{\ttbar}{\ensuremath{t\bar{t}}\xspace}

\newcommand{\HitFeatures}{$(x,y,z,r,\eta,\phi,u,v,s)$}
\newcommand{\RefPosFields}{$(r,\eta,\phi)$}
\newcommand{\RefDim}{256}
\newcommand{\RefEncLayers}{12}
\newcommand{\RefDecLayers}{8}
\newcommand{\RefWindow}{512}
\newcommand{\FilterLayers}{10}
\newcommand{\FilterWindow}{1024}
\newcommand{\BoxDphi}{0.15}
\newcommand{\BoxDeta}{0.3}
\newcommand{\EdgeDim}{32}
\newcommand{\RopePairs}{16}
\newcommand{\RopeHeadDim}{32}
\newcommand{\RopePhiPairs}{8}
\newcommand{\RopeEtaPairs}{8}
\newcommand{\RopePhiMin}{1}
\newcommand{\RopePhiMax}{1200}
\newcommand{\RopeEtaMin}{1}
\newcommand{\RopeEtaMax}{300}
\newcommand{\AcornModelClass}{\texttt{InteractionGNN2}}
\newcommand{\AcornEdgeCount}{6}
\newcommand{\AcornNodeFeatures}{$(r,\cos\phi,\sin\phi,z)$}
\newcommand{\AcornHidden}{128}
\newcommand{\AcornIters}{8}
\newcommand{\AcornMLPLayers}{3}
\newcommand{\AcornPeakLR}{5\times10^{-4}}
\newcommand{\AcornCheckpointLR}{6.08\times10^{-5}}
\newcommand{\AcornWarmupUpdates}{40{,}000}
\newcommand{\AcornDecayInterval}{120{,}000}
\newcommand{\AcornDecayPercent}{10}
\newcommand{\MapCutZZeroTwelveWidth}{4}
\newcommand{\MapCutCircleDZeroWidth}{6}
\newcommand{\SelectionMinMeasurements}{7}
\newcommand{\SelectionSeedSeparationMm}{10}
\newcommand{\MatchingVeryLoosePercent}{50}
\newcommand{\MatchingTightPercent}{90}
\newcommand{\AcornTrainSteps}{2{,}424{,}000}
\newcommand{\AcornTrainEvents}{80{,}000}
\newcommand{\AcornTrainGPUHours}{401.8}
\newcommand{\AcornTrainGPUCount}{1}
\newcommand{\AcornTrainGPUModel}{NVIDIA H100 NVL}
\newcommand{\GraphMFTrainEvents}{80{,}000}
\newcommand{\NumTrainEventsFullPileup}{80{,}000}
\newcommand{\NumValidationEventsPileupLadder}{128}
\newcommand{\DetailedPUEvents}{10{,}000}
\newcommand{\PtBinsCkfTightLowest}{81.9}
\newcommand{\PtBinsCkfTightHighest}{93.1}
\newcommand{\PtBinsTopMin}{15.2}
\newcommand{\PtBinsGraphMFLooseTop}{98.45}
\newcommand{\PtBinsCkfLooseTop}{98.42}
\newcommand{\DetailedAcornTightEfficiency}{92.73}
\newcommand{\DetailedDynKnnTightEfficiency}{93.31}
\newcommand{\PUTwoHundredBranchStep}{63{,}000}
\newcommand{\PUTwoHundredFinalStep}{84{,}000}
\newcommand{\PUTwoHundredDecayUpdates}{6{,}000}
\newcommand{\PUTwoHundredHitsPerEvent}{248{,}000}
\newcommand{\SwapVanillaEdgeTechTight}{83.70}
\newcommand{\SwapFlexFlexTechTight}{87.30}
\newcommand{\SwapFlexNoneTechTight}{87.29}
\newcommand{\SwapFlexEdgeTechTight}{91.43}
\newcommand{\SwapFlexEdgeGain}{4.1}
\newcommand{\SwapVanillaEdgeGain}{17.3}
\newcommand{\KFFitChiSquaredCut}{100}
\newcommand{\KFFitPtMinGeV}{0.9}
\newcommand{\KFMaxHoles}{2}
\newcommand{\KFMaxOutliers}{2}
\newcommand{\KFCoreNSigma}{3}
\newcommand{\KFLowPtMinGeV}{1}
\newcommand{\KFLowPtMaxGeV}{2}
\newcommand{\KFHighPtMinGeV}{5}
\newcommand{\KFHighPtMaxGeV}{15}
\newcommand{\KFGNNDZeroLowResolution}{61.8}
\newcommand{\KFGNNDZeroLowCorePercent}{95.4}
\newcommand{\KFGraphMFDZeroLowResolution}{61.3}
\newcommand{\KFGraphMFDZeroLowCorePercent}{95.0}
\newcommand{\KFRopeMFDZeroLowResolution}{68}
\newcommand{\KFRopeMFDZeroLowCorePercent}{94.5}
\newcommand{\KFDynKnnDZeroLowResolution}{61.3}
\newcommand{\KFDynKnnDZeroLowCorePercent}{95.1}
\newcommand{\KFMaskFormerDZeroLowResolution}{66.2}
\newcommand{\KFMaskFormerDZeroLowCorePercent}{93.6}
\newcommand{\KFTruthDZeroLowResolution}{61.5}
\newcommand{\KFTruthDZeroLowCorePercent}{95.8}
\newcommand{\KFGNNDZeroHighResolution}{24.3}
\newcommand{\KFGNNDZeroHighCorePercent}{96.8}
\newcommand{\KFGraphMFDZeroHighResolution}{24.3}
\newcommand{\KFGraphMFDZeroHighCorePercent}{96.5}
\newcommand{\KFRopeMFDZeroHighResolution}{26.3}
\newcommand{\KFRopeMFDZeroHighCorePercent}{96.0}
\newcommand{\KFDynKnnDZeroHighResolution}{24.3}
\newcommand{\KFDynKnnDZeroHighCorePercent}{96.5}
\newcommand{\KFMaskFormerDZeroHighResolution}{25.3}
\newcommand{\KFMaskFormerDZeroHighCorePercent}{96.0}
\newcommand{\KFTruthDZeroHighResolution}{23.9}
\newcommand{\KFTruthDZeroHighCorePercent}{97.3}
\newcommand{\KFGNNZZeroLowResolution}{114}
\newcommand{\KFGNNZZeroLowCorePercent}{79.9}
\newcommand{\KFGraphMFZZeroLowResolution}{111}
\newcommand{\KFGraphMFZZeroLowCorePercent}{79.0}
\newcommand{\KFRopeMFZZeroLowResolution}{137}
\newcommand{\KFRopeMFZZeroLowCorePercent}{80.8}
\newcommand{\KFDynKnnZZeroLowResolution}{111}
\newcommand{\KFDynKnnZZeroLowCorePercent}{79.3}
\newcommand{\KFMaskFormerZZeroLowResolution}{126}
\newcommand{\KFMaskFormerZZeroLowCorePercent}{77.4}
\newcommand{\KFTruthZZeroLowResolution}{111}
\newcommand{\KFTruthZZeroLowCorePercent}{80.2}
\newcommand{\KFGNNZZeroHighResolution}{21.7}
\newcommand{\KFGNNZZeroHighCorePercent}{86.2}
\newcommand{\KFGraphMFZZeroHighResolution}{21.6}
\newcommand{\KFGraphMFZZeroHighCorePercent}{84.4}
\newcommand{\KFRopeMFZZeroHighResolution}{24.8}
\newcommand{\KFRopeMFZZeroHighCorePercent}{84.4}
\newcommand{\KFDynKnnZZeroHighResolution}{21.5}
\newcommand{\KFDynKnnZZeroHighCorePercent}{84.6}
\newcommand{\KFMaskFormerZZeroHighResolution}{23}
\newcommand{\KFMaskFormerZZeroHighCorePercent}{83.2}
\newcommand{\KFTruthZZeroHighResolution}{21.4}
\newcommand{\KFTruthZZeroHighCorePercent}{85.9}
\newcommand{\KFGNNPhiLowResolution}{1.86}
\newcommand{\KFGNNPhiLowCorePercent}{95.1}
\newcommand{\KFGraphMFPhiLowResolution}{1.85}
\newcommand{\KFGraphMFPhiLowCorePercent}{95.0}
\newcommand{\KFRopeMFPhiLowResolution}{1.94}
\newcommand{\KFRopeMFPhiLowCorePercent}{94.9}
\newcommand{\KFDynKnnPhiLowResolution}{1.85}
\newcommand{\KFDynKnnPhiLowCorePercent}{95.0}
\newcommand{\KFMaskFormerPhiLowResolution}{1.97}
\newcommand{\KFMaskFormerPhiLowCorePercent}{94.6}
\newcommand{\KFTruthPhiLowResolution}{1.85}
\newcommand{\KFTruthPhiLowCorePercent}{95.5}
\newcommand{\KFGNNPhiHighResolution}{0.513}
\newcommand{\KFGNNPhiHighCorePercent}{95.8}
\newcommand{\KFGraphMFPhiHighResolution}{0.514}
\newcommand{\KFGraphMFPhiHighCorePercent}{95.5}
\newcommand{\KFRopeMFPhiHighResolution}{0.524}
\newcommand{\KFRopeMFPhiHighCorePercent}{95.2}
\newcommand{\KFDynKnnPhiHighResolution}{0.514}
\newcommand{\KFDynKnnPhiHighCorePercent}{95.5}
\newcommand{\KFMaskFormerPhiHighResolution}{0.526}
\newcommand{\KFMaskFormerPhiHighCorePercent}{95.0}
\newcommand{\KFTruthPhiHighResolution}{0.51}
\newcommand{\KFTruthPhiHighCorePercent}{96.0}
\newcommand{\KFGNNThetaLowResolution}{0.862}
\newcommand{\KFGNNThetaLowCorePercent}{95.3}
\newcommand{\KFGraphMFThetaLowResolution}{0.863}
\newcommand{\KFGraphMFThetaLowCorePercent}{95.0}
\newcommand{\KFRopeMFThetaLowResolution}{0.891}
\newcommand{\KFRopeMFThetaLowCorePercent}{94.6}
\newcommand{\KFDynKnnThetaLowResolution}{0.862}
\newcommand{\KFDynKnnThetaLowCorePercent}{95.0}
\newcommand{\KFMaskFormerThetaLowResolution}{0.867}
\newcommand{\KFMaskFormerThetaLowCorePercent}{94.9}
\newcommand{\KFTruthThetaLowResolution}{0.858}
\newcommand{\KFTruthThetaLowCorePercent}{95.7}
\newcommand{\KFGNNThetaHighResolution}{0.171}
\newcommand{\KFGNNThetaHighCorePercent}{96.2}
\newcommand{\KFGraphMFThetaHighResolution}{0.171}
\newcommand{\KFGraphMFThetaHighCorePercent}{95.8}
\newcommand{\KFRopeMFThetaHighResolution}{0.175}
\newcommand{\KFRopeMFThetaHighCorePercent}{94.9}
\newcommand{\KFDynKnnThetaHighResolution}{0.171}
\newcommand{\KFDynKnnThetaHighCorePercent}{95.8}
\newcommand{\KFMaskFormerThetaHighResolution}{0.172}
\newcommand{\KFMaskFormerThetaHighCorePercent}{95.1}
\newcommand{\KFTruthThetaHighResolution}{0.17}
\newcommand{\KFTruthThetaHighCorePercent}{96.6}
\newcommand{\KFGNNQOverPLowResolution}{2.89}
\newcommand{\KFGNNQOverPLowCorePercent}{94.2}
\newcommand{\KFGraphMFQOverPLowResolution}{2.89}
\newcommand{\KFGraphMFQOverPLowCorePercent}{94.4}
\newcommand{\KFRopeMFQOverPLowResolution}{2.89}
\newcommand{\KFRopeMFQOverPLowCorePercent}{94.3}
\newcommand{\KFDynKnnQOverPLowResolution}{2.89}
\newcommand{\KFDynKnnQOverPLowCorePercent}{94.6}
\newcommand{\KFMaskFormerQOverPLowResolution}{2.95}
\newcommand{\KFMaskFormerQOverPLowCorePercent}{93.6}
\newcommand{\KFTruthQOverPLowResolution}{2.84}
\newcommand{\KFTruthQOverPLowCorePercent}{95.0}
\newcommand{\KFGNNQOverPHighResolution}{0.654}
\newcommand{\KFGNNQOverPHighCorePercent}{94.1}
\newcommand{\KFGraphMFQOverPHighResolution}{0.655}
\newcommand{\KFGraphMFQOverPHighCorePercent}{94.1}
\newcommand{\KFRopeMFQOverPHighResolution}{0.65}
\newcommand{\KFRopeMFQOverPHighCorePercent}{94.2}
\newcommand{\KFDynKnnQOverPHighResolution}{0.652}
\newcommand{\KFDynKnnQOverPHighCorePercent}{94.3}
\newcommand{\KFMaskFormerQOverPHighResolution}{0.663}
\newcommand{\KFMaskFormerQOverPHighCorePercent}{93.5}
\newcommand{\KFTruthQOverPHighResolution}{0.642}
\newcommand{\KFTruthQOverPHighCorePercent}{95.0}
\newcommand{\KFGNNRelativeQOverPtLowResolution}{0.896}
\newcommand{\KFGNNRelativeQOverPtLowCorePercent}{92.3}
\newcommand{\KFGraphMFRelativeQOverPtLowResolution}{0.898}
\newcommand{\KFGraphMFRelativeQOverPtLowCorePercent}{92.5}
\newcommand{\KFRopeMFRelativeQOverPtLowResolution}{0.904}
\newcommand{\KFRopeMFRelativeQOverPtLowCorePercent}{92.8}
\newcommand{\KFDynKnnRelativeQOverPtLowResolution}{0.893}
\newcommand{\KFDynKnnRelativeQOverPtLowCorePercent}{92.6}
\newcommand{\KFMaskFormerRelativeQOverPtLowResolution}{0.955}
\newcommand{\KFMaskFormerRelativeQOverPtLowCorePercent}{92.1}
\newcommand{\KFTruthRelativeQOverPtLowResolution}{0.88}
\newcommand{\KFTruthRelativeQOverPtLowCorePercent}{93.2}
\newcommand{\KFGNNRelativeQOverPtHighResolution}{0.851}
\newcommand{\KFGNNRelativeQOverPtHighCorePercent}{91.5}
\newcommand{\KFGraphMFRelativeQOverPtHighResolution}{0.853}
\newcommand{\KFGraphMFRelativeQOverPtHighCorePercent}{91.9}
\newcommand{\KFRopeMFRelativeQOverPtHighResolution}{0.852}
\newcommand{\KFRopeMFRelativeQOverPtHighCorePercent}{91.7}
\newcommand{\KFDynKnnRelativeQOverPtHighResolution}{0.849}
\newcommand{\KFDynKnnRelativeQOverPtHighCorePercent}{91.4}
\newcommand{\KFMaskFormerRelativeQOverPtHighResolution}{0.881}
\newcommand{\KFMaskFormerRelativeQOverPtHighCorePercent}{90.8}
\newcommand{\KFTruthRelativeQOverPtHighResolution}{0.83}
\newcommand{\KFTruthRelativeQOverPtHighCorePercent}{92.2}
\newcommand{\KFGNNProtoEfficiency}{99.56}
\newcommand{\KFGNNFitEfficiency}{96.94}
\newcommand{\KFGNNProtoDuplicate}{0.018}
\newcommand{\KFGNNFitDuplicate}{0.005}
\newcommand{\KFGNNProtoFake}{1.29}
\newcommand{\KFGNNFitFake}{0.45}
\newcommand{\KFGraphMFProtoEfficiency}{98.68}
\newcommand{\KFGraphMFFitEfficiency}{96.82}
\newcommand{\KFGraphMFProtoDuplicate}{0.426}
\newcommand{\KFGraphMFFitDuplicate}{0.169}
\newcommand{\KFGraphMFProtoFake}{0.55}
\newcommand{\KFGraphMFFitFake}{0.14}
\newcommand{\KFRopeMFProtoEfficiency}{97.91}
\newcommand{\KFRopeMFFitEfficiency}{95.04}
\newcommand{\KFRopeMFProtoDuplicate}{0.631}
\newcommand{\KFRopeMFFitDuplicate}{0.259}
\newcommand{\KFRopeMFProtoFake}{1.13}
\newcommand{\KFRopeMFFitFake}{0.14}
\newcommand{\KFDynKnnProtoEfficiency}{98.92}
\newcommand{\KFDynKnnFitEfficiency}{97.30}
\newcommand{\KFDynKnnProtoDuplicate}{0.506}
\newcommand{\KFDynKnnFitDuplicate}{0.218}
\newcommand{\KFDynKnnProtoFake}{0.38}
\newcommand{\KFDynKnnFitFake}{0.11}
\newcommand{\KFMaskFormerProtoEfficiency}{93.46}
\newcommand{\KFMaskFormerFitEfficiency}{87.07}
\newcommand{\KFMaskFormerProtoDuplicate}{0.168}
\newcommand{\KFMaskFormerFitDuplicate}{0.055}
\newcommand{\KFMaskFormerProtoFake}{3.20}
\newcommand{\KFMaskFormerFitFake}{0.25}
\newcommand{\KFTruthProtoEfficiency}{100.00}
\newcommand{\KFTruthFitEfficiency}{97.38}
\newcommand{\KFTruthProtoDuplicate}{0.000}
\newcommand{\KFTruthFitDuplicate}{0.000}
\newcommand{\KFTruthProtoFake}{0.00}
\newcommand{\KFTruthFitFake}{0.00}
\newcommand{\SoftwarePythonVersion}{3.12}
\newcommand{\SoftwareTorchVersion}{2.10.0}
\newcommand{\SoftwareTorchCudaVersion}{13.0}
\newcommand{\SoftwareFlashAttnVersion}{2.8.3}
\newcommand{\SoftwareBuilderTorchVersion}{2.4.0}
\newcommand{\SoftwareBuilderCudaVersion}{12.1}
\newcommand{\SoftwarePyactsVersion}{48.5.0}
\newcommand{\ReachPublishedNarrowPercent}{13}
\newcommand{\ReachPublishedWidePercent}{41}
\newcommand{\GraphMFLoggedGPUHoursAbout}{280}
\newcommand{\RopeMFLoggedGPUHoursAbout}{720}
\newcommand{\MaskFormerLoggedGPUHoursAbout}{690}
\newcommand{\DynKnnStepIncreaseDefaultPercent}{17}
\newcommand{\DynKnnStepIncreaseContiguousPercent}{23}
\newcommand{\GNNScatterKernelMs}{160}
\newcommand{\GNNBfKernelMs}{204}
\newcommand{\GNNNoAutocastMs}{104}
\newcommand{\CKFSharedHitPercent}{0.69}
\newcommand{\CKFTracksWithSharedHitPercent}{14}
\newcommand{\AblConfigurations}{37}
\newcommand{\AblEmulations}{five}
\newcommand{\AblPublishedModels}{two}
\newcommand{\AblSeedsMin}{six}
\newcommand{\AblSeedsMax}{eight}
\newcommand{\AblTestEvents}{1{,}000}
\newcommand{\AblDevEvents}{1{,}000}
\newcommand{\AblSeedSdGraphMF}{0.49}
\newcommand{\AblSeedSdRopeMF}{0.32}
\newcommand{\AblSignificantSingleGains}{five}
\newcommand{\AblSignificantSingleGainsPublic}{four}
\newcommand{\AblDynKnnGain}{3.5}
\newcommand{\AblDenoiseGain}{1.3}
\newcommand{\AblHingeGain}{1.0}
\newcommand{\AblSinkhornScaledGain}{0.6}
\newcommand{\AblClusterSizeGain}{1.3}
\newcommand{\AblClusterSizeGainHighPt}{1.2}
\newcommand{\AblNoEdgeFeaturesLoss}{34.7}
\newcommand{\AblNoMaskAttentionLoss}{12.6}
\newcommand{\AblNoRopeSeeds}{six}
\newcommand{\AblNoRopeTight}{64.9}
\newcommand{\AblMoneyArmSeedsMin}{six}
\newcommand{\AblMoneyArmSeedsMax}{eight}
\newcommand{\AblMoneyEmuSeedsMin}{three}
\newcommand{\AblMoneyEmuSeedsMax}{eight}
\newcommand{\EmuEdgeGain}{0.84}
\newcommand{\EmuHeptGraphDiff}{+0.35}
\newcommand{\PuZeroGraphMFTightEfficiency}{92.02}
\newcommand{\PuZeroRopeMFTightEfficiency}{89.27}
\newcommand{\PuZeroVanillaMFTightEfficiency}{72.92}
\newcommand{\PuZeroHeptInspiredTightEfficiency}{92.20}
\newcommand{\EmuHeptFlexGain}{2.95}
\newcommand{\EmuLshSeeds}{five}
\newcommand{\EmuLshTight}{92.46}
\newcommand{\EmuHeptTight}{92.20}
\newcommand{\EmuLshHeptDiff}{+0.26}
\newcommand{\EmuRefTight}{77.1}
\newcommand{\EmuAhrTight}{72.5}
\newcommand{\TokOraclePredPred}{52.2}
\newcommand{\TokOracleTrueTrue}{89.3}
\newcommand{\VanillaLossWindowFiveTwelve}{0.452}
\newcommand{\VanillaLossScratchTwenty}{0.659}
\newcommand{\VanillaLossWindowFiveTwelveTwenty}{0.769}
\newcommand{\VanillaLossRopeMF}{0.156}
\newcommand{\VanillaLossGraphMF}{0.107}
\newcommand{\VanillaScratchTight}{25.5}
\newcommand{\LrScreenRopeHalf}{64.3}
\newcommand{\LrScreenRopePeak}{73.9}
\newcommand{\LrScreenVanillaHalf}{18.1}
\newcommand{\LrScreenVanillaPeak}{29.3}
\newcommand{\VanillaPreDecayGain}{2.3}
\newcommand{\LateGainGraphMF}{6.8}
\newcommand{\LateGainRopeMF}{7.4}
\newcommand{\LateGainVanillaMF}{16.5}
\newcommand{\PidGnnElectronGain}{18.7}
\newcommand{\PidGnnSigmaPlusLoss}{29.8}
\newcommand{\PuZeroStudyFinalGPUHoursAbout}{1400}
\newcommand{\PuZeroStudyFinalRuns}{264}
\newcommand{\EmuScopeTrackFormersGPUHours}{100}
\newcommand{\EmuScopeAlphaHitsGPUHours}{120}
\newcommand{\EmuScopeVanillaMFGPUHours}{160}
\newcommand{\EmuScopeDynamicQueryGPUHours}{120}
\newcommand{\DynKnnLoggedGPUHoursAbout}{250}
\newcommand{\HitFilterTrainGPUHours}{64}
\newcommand{\PuTwoHundredTrainGPUHoursAbout}{2000}
\newcommand{\AcornTrainGPUHoursAbout}{400}
\newcommand{\PuZeroHistoryRankTenK}{0.92}
\newcommand{\HighptEvents}{10{,}000}
\newcommand{\HighptGroups}{79}
\newcommand{\HighptPtMin}{8.1}
\newcommand{\HighptCkfHighPt}{93.21}
\newcommand{\HighptGnnHighPt}{86.85}
\newcommand{\HighptGnnVLFake}{1.29}
\newcommand{\HighptEdgeKnnHighPt}{90.89}
\newcommand{\HighptEdgeKnnVLFake}{0.38}
\newcommand{\HighptEdgeKnnClusterHighPt}{93.01}
\newcommand{\HighptFlexTechTight}{87.30}
\newcommand{\HighptFlexHighPt}{81.01}
\newcommand{\HighptFlexVLFake}{1.13}
\newcommand{\HighptFlexClusterTechTight}{93.63}
\newcommand{\HighptFlexClusterHighPt}{89.49}
\newcommand{\HighptFlexClusterVLFake}{0.58}
\newcommand{\HighptFlexOverlayTechTight}{86.53}
\newcommand{\HighptFlexOverlayHighPt}{82.59}
\newcommand{\HighptOverlayGainAllSize}{0.78}
\newcommand{\HighptOverlayGainHighPtSize}{1.58}
\newcommand{\HighptKnnClusterOverKnnAllSize}{1.75}

\usepackage{cleveref}
\usepackage{etoolbox}
\newlength{\contentsnumberwidth}
\makeatletter
\patchcmd{\l@section}{1.5em}{\contentsnumberwidth}{}{}
\patchcmd{\l@section}{\addvspace{1.0em \@plus\p@}}{\addvspace{0.6em \@plus\p@}}{}{}
\newlength{\subcontentsnumberwidth}
\renewcommand\l@subsection{\@dottedtocline{2}{1.5em}{\subcontentsnumberwidth}}
\makeatother
\hypersetup{pdftitle={Training for Track \& Field: A Benchmark of Machine-Learning-Based Track Finders in High-Luminosity LHC Conditions},
  pdfauthor={Benjamin Huth, Daniel Murnane}}
\makeatletter
\AtBeginDocument{\let\@mkboth\@gobbletwo}
\makeatother

\begin{document}

\makeatletter
\def\@stitle[#1]#2{\markboth{#1}{#1}\thispagestyle{myheadings}\vspace*{3pc}{\exhyphenpenalty=10000\hyphenpenalty=10000\Large\centering\bf#2\par}}
\def\@fauthor#1{\vspace*{1.5pc}{\centering\normalsize\bf#1\par}\smallskip}
\renewcommand{\address}[1]{{\centering\footnotesize\rm#1\par}}
\makeatother

\vspace*{-3.9cm}
\title[Training for Track \& Field]{Training for Track \& Field: A Benchmark of Machine-Learning-Based Track Finders in High-Luminosity LHC Conditions}

\author{Benjamin Huth$^{1,*}$\footnote[0]{$^*$Equal contributions:
\href{mailto:benjamin.huth@cern.ch}{benjamin.huth@cern.ch},
\href{mailto:daniel.thomas.murnane@cern.ch}{daniel.thomas.murnane@cern.ch}},
Daniel Murnane$^{2,3,*}$}

\address{\adjustbox{max width=\linewidth}{$^1$\,CERN \enspace $^2$\,Niels Bohr Institute, University of Copenhagen \enspace $^3$\,Lawrence Berkeley National Laboratory}}

\vspace{10pt}
\begin{list}{}{\setlength{\leftmargin}{0.06\textwidth}\setlength{\rightmargin}{0.06\textwidth}\setlength{\topsep}{0pt}}
\item[]\centering
\includegraphics[width=0.66\textwidth]{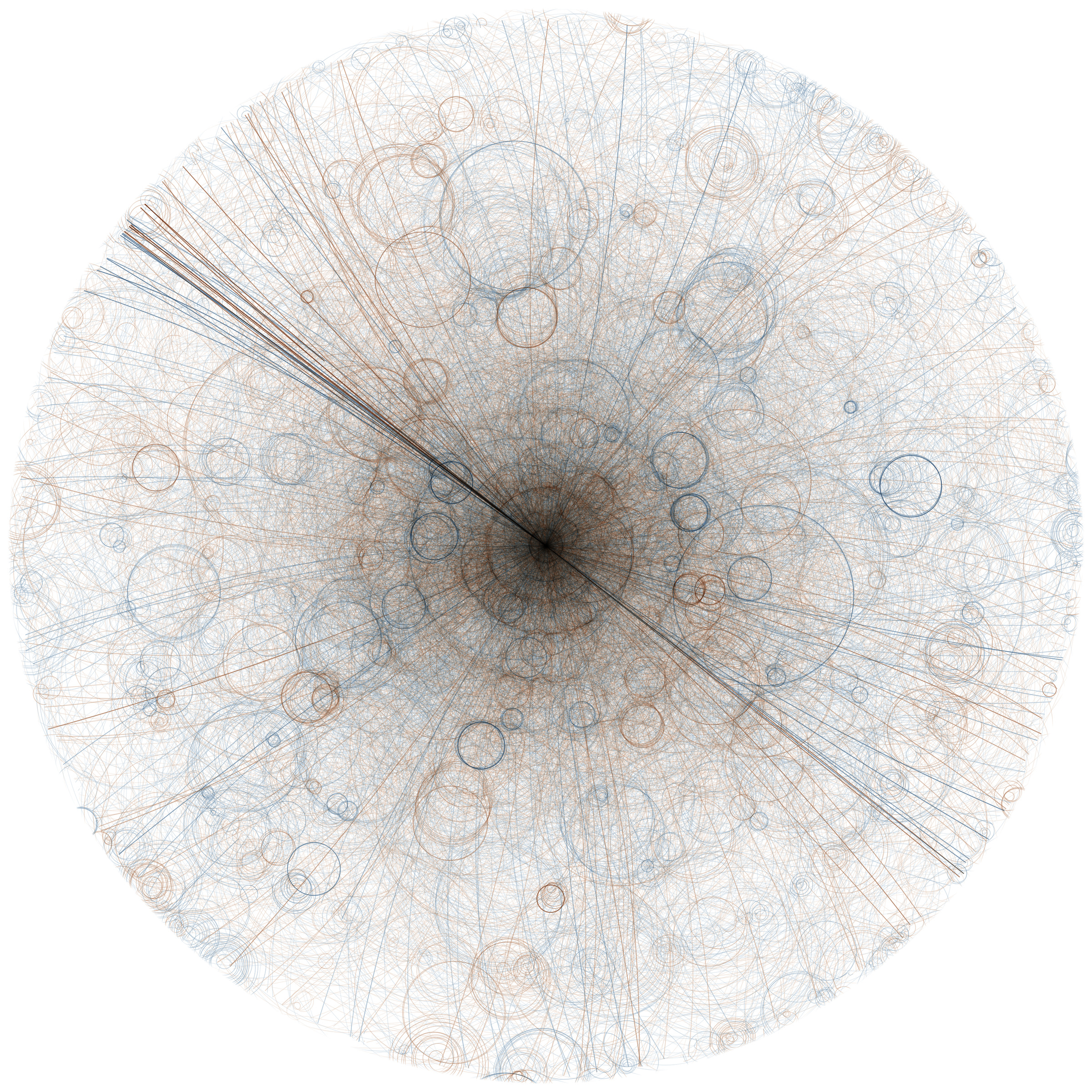}\\[2pt]
{\footnotesize\itshape Every charged particle with a hit in one simulated $t\bar{t}$ event at a pileup of 200, with two energetic back-to-back jets, in the transverse plane. Orange: positive charge; blue: negative charge.\par}
\end{list}

\vspace{0.4\baselineskip}
\begin{list}{}{\setlength{\leftmargin}{0pt}\setlength{\rightmargin}{0pt}\setlength{\topsep}{0pt}}
\item[]\fontsize{10}{12.6}\selectfont\textbf{Abstract.} Machine learning (ML) track-finders present a promising direction for reconstructing multiple exotic and unconventional track signatures, with one approach. This first requires knowing how well they perform the simpler task of reconstructing conventional tracks, but published results use different datasets, particle selections and definitions of a matched track. We compare graph neural network (GNN) and transformer track-finders with the combinatorial Kalman filter (CKF) tracks of the open ColliderML dataset, on simulated top-quark pair events at a pileup of 200, with one common evaluation. We first establish which published models scale to this high-luminosity environment out of the box. To improve performance, we then explore \AblConfigurations{} configurations at a pileup of 0, across graph-based models, object condensation, binned track parameters, MaskFormers and others. We select three representative MaskFormers and train them at a pileup of 200. With a matching that requires a track-particle overlap of at least \MatchingTightPercent\%, the most performant of the configurations achieves \DetailedDynKnnTightEfficiency\% efficiency, compared with \DetailedAcornTightEfficiency\% for the GNN pipeline and 82.92\% for the CKF tracks. At high transverse momentum, the CKF tracks are still the most efficient. We release the code, the trained models and the evaluation.
\end{list}

\vspace{0.4\baselineskip}
\begin{list}{}{\setlength{\leftmargin}{0pt}\setlength{\rightmargin}{0pt}\setlength{\topsep}{0pt}}\item[]\fontsize{10}{12.6}\selectfont{\it Keywords}: track reconstruction, transformers, graph neural networks, High-Luminosity LHC, pileup\end{list}

\vspace{1pc}

\clearpage
\section{Introduction}
\label{sec:intro}

Charged particles produced in a collision bend in a magnetic field and leave energy deposits, called \emph{hits}, in
the layers of a tracking detector. At the Large Hadron Collider (LHC), each crossing of two proton bunches, an
\emph{event}, contains the collision of interest, the \emph{hard scatter}, and simultaneous proton-proton collisions,
called \emph{pileup}. At the High-Luminosity LHC (HL-LHC)~\citep{hllhcTdr2020}, the mean pileup will be up to 200
collisions per crossing~\citep{atlasItk2025}, with about \PUTwoHundredHitsPerEvent{} hits per event in the simulation used in this work - the ColliderML dataset.

Track reconstruction groups these hits into the trajectories of the particles, called \emph{tracks}, and estimates
their parameters, such as the momentum and the point of origin~\citep{strandlieFruhwirth2010}. Tracks are the input to
much of the later reconstruction, from the collision points, called \emph{primary vertices}~\citep{cmsPflow2017}, to the
identification of \emph{jets}, collimated sprays of particles, from $b$ quarks~\citep{atlasFtag2023,cmsBtag2018}. In
ATLAS and CMS, the two general-purpose LHC experiments, the standard \emph{track-finder} builds short track candidates
from a few seed hits and extends them with a combinatorial Kalman filter (CKF), which also estimates
the track parameters~\citep{cmsTracking2014,atlasItk2025}.

A machine learning (ML) track-finder is trained on simulated events to map hits to tracks. One model could then also
reconstruct \emph{unconventional tracks}, such as those of long-lived particles, for which classical track-finders are
adapted case by case~\citep{atlasLrt2023,exatrkxLrt2023,quirks2026}. A first step is to know how well ML track-finders
reconstruct conventional tracks that originate from the collision points. We call the chain of steps from the hits to the tracks a \emph{pipeline}. We investigate two ML
baselines - the GNN4ITk pipeline of ATLAS~\citep{gnn4itkPhysics2024}, a graph neural network that classifies the
edges of a graph of hits, which we call \emph{the GNN}, and an approach based on the MaskFormer~\citep{maskformer2021,mask2former2022}, a transformer in which each learned track candidate selects its hits, as adapted to tracking in Ref.~\citep{vanstroud2024}. We call this
published MaskFormer, trained with our recipe, \textit{VanillaMF}.

Published results of such models are difficult to compare: they come from different datasets, particle selections and
definitions of a matched track, and most use closed experiment simulations or the simplified TrackML
simulation~\citep{trackml2019}. ColliderML~\citep{colliderml2025} is an open dataset of diverse physics processes with a
full Geant4 detector simulation, at pileups of 0 and 200. It also provides reference tracks from the CKF of
A Common Tracking Software (ACTS)~\citep{acts2022} (\cref{sec:ckf}). We use its top-quark pair (\ttbar) events at a pileup of 200, and evaluate every
pipeline with the same ACTS-based evaluation on the particles from the collision points (\cref{sec:evaluation}). We call
the exchangeable parts of a pipeline, such as the attention pattern or the training loss, its \emph{building blocks},
and a published track-finder rebuilt from them and trained with our recipe an \emph{emulation}. The main contributions
are:
\begin{enumerate}
\item A comparison of CKF, GNN and MaskFormer track-finders on the same events with the same evaluation, covering
  pattern recognition, track fitting and inference time (\cref{sec:pu200}).
\item To our knowledge, the first transformer-based track finding on all hits of the tracking detector of a full
  Geant4 simulation at a pileup of 200, including one model that takes all hits of the event as input (\cref{sec:pu200}).
\item A study of \AblConfigurations{} configurations of the building blocks of ML track-finders at a pileup of 0 (PU0) under one training recipe, including
  two new encoders for the MaskFormer and emulations of published track-finders, and three selected models trained at a
  pileup of 200 (\cref{sec:lego,sec:pu200}).
\item An open release of the code, the checkpoints of trained models and the evaluation.
\end{enumerate}

This work has two parts. In \cref{sec:related,sec:dataset,sec:evaluation,sec:baselines}, we introduce the track-finding
problem and the performance of current solutions, which motivates the question: \textbf{What makes a good ML
track-finder?} We attempt to answer it systematically and empirically in \cref{sec:lego,sec:pu200}.

\section{Related work}
\label{sec:related}

Published ML track-finders fall into several families. Among the GNNs and embedding methods, edge
classifiers score the edges of a graph of hits and build tracks from the kept edges~\citep{choma2020,exatrkx2021,euclidnet2023,gnn4itkPhysics2024}.
Object condensation~\citep{condensation2020,lieret2023} and related losses~\citep{influencer2024} map the hits to an
embedding space in which the hits of one particle lie close together. EggNet~\citep{eggnet2024} rebuilds its graph from
the hidden state of the network. Among the transformers, MaskFormers~\citep{vanstroud2024,duckett2026} predict one set of hits, a
\emph{mask}, for each track candidate. The transformers HEPT (hashing-based efficient point transformer) and
HEPTv2~\citep{hept2024,miao2026} restrict attention to hits grouped by locality-sensitive hashing (LSH), and the
Evolving-Geometry Transformer (EGT)~\citep{ou2026} rebuilds its attention neighbourhoods from the hidden state.
Panda~V2~\citep{young2026}, a MaskFormer-like transformer for track finding in the sPHENIX time
projection chamber, rotates the query and key vectors of its attention by the 3D positions of the points, a rotary
position encoding~\citep{rope2021}. Other
transformers classify each hit into bins of track parameters~\citep{caron2025,caron2026}. Recurrent
networks~\citep{farrell2018}, language models~\citep{huang2024} and quantum algorithms~\citep{bapst2019} have also been
used for track finding. While promising, we do not study them here. Conventional track finding is also being moved to GPUs and
parallel CPUs, for example in traccc~\citep{traccc2025}, Patatrack~\citep{bocci2020} and mkFit~\citep{lantz2020}.

Several experiments are investigating ML track finding approaches. ATLAS reports GNN4ITk results for its Inner Tracker (ITk) at a pileup of
200, on simulated top-quark pair events~\citep{gnn4itkComputing2024,gnn4itkOptimizations2025}, and a MaskFormer for
tracking in the dense cores of jets~\citep{atlasMaskformerDense2025}. Belle~II reconstructs tracks in its central
drift chamber with a GNN and object condensation~\citep{reuter2025}, Correia~et~al.~\citep{correia2024} study GNN
track finding in the vertex detector of LHCb, and DUNE separates track-like from shower-like deposits in ProtoDUNE-SP
with a convolutional network~\citep{dune2022}.

We use GNN4ITk, in its Acorn implementation~\citep{acornSoftware}, and the MaskFormer of
Ref.~\citep{vanstroud2024}, in the hepattn code~\citep{hepattn7cfdeeb}, as baselines, since both have public code and
published results at a pileup of 200. Other published methods enter as emulations at a pileup of 0
(\cref{sec:lego}).
\section{Dataset}
\label{sec:dataset}

We use the ColliderML Release 1 dataset~\citep{colliderml2025}: proton-proton collisions of many physics processes
at $\sqrt{s} = 14$~TeV, at pileups of 0 and 200, simulated with Geant4~\citep{geant4} in the Open Data Detector (ODD).
The ODD is a cylindrical detector designed for HL-LHC algorithm research, with a coverage of $|\eta| < 3$. Its tracking
detector has a \emph{pixel} detector (transverse radius $r < 200$~mm), a \emph{short-strip} detector
($200 < r < 700$~mm) and an outer \emph{long-strip} detector with a one-dimensional readout. Our Kalman fits
(\cref{sec:evaluation}) assume a constant field of 3~T along the beam axis.

\begin{figure}[tbp]
  \centering
  \includegraphics[width=0.85\textwidth]{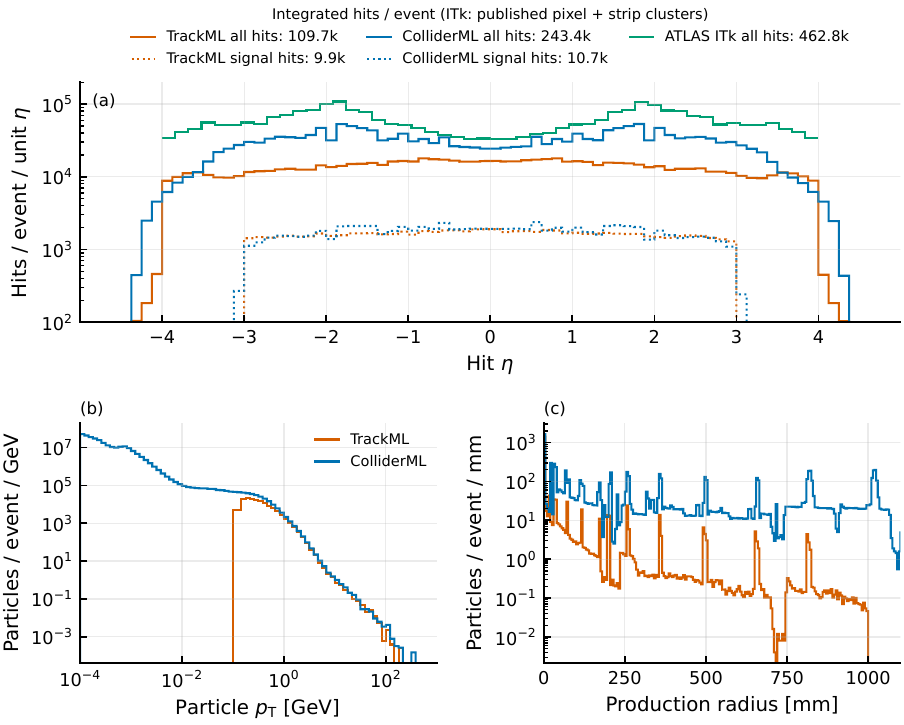}
  \caption{Comparison of ColliderML and TrackML \ttbar events at a pileup of 200, with 100 events per dataset.
  (a) Hit pseudorapidity, for all hits (solid) and for hits of signal particles (dotted). The ATLAS ITk curve is the
  sum of the pixel and strip clusters in Figure~9 of Ref.~\cite{atlasItk2025}.
  (b, c) Transverse momentum and production radius of the charged particles with at least one hit, each counted once.
  All distributions are normalised per event and per unit of the horizontal coordinate.}
  \label{fig:dataset-comparison}
\end{figure}

The detector of the TrackML dataset~\cite{trackml2019} has the same three kinds of subdetector, but TrackML uses a fast
parameterised simulation~\citep{fatras2008,acts2022} with a simpler material description. \Cref{fig:dataset-comparison}
compares the two. We call \emph{signal particles} the particles with \pT{} above 1~GeV and $|\eta| < 3$, produced within
2~mm of the beam axis and 200~mm of the nominal interaction point along the beam. ColliderML has about twice as many
hits per event as TrackML, with a similar number of signal hits, and many more low-momentum and displaced particles,
from the material interactions of the full simulation and from particles below the 0.1~GeV threshold of TrackML. In
the number of hits per event, ColliderML is closer to the ATLAS simulation of the HL-LHC.

Unless stated otherwise, we use the \ttbar{} sample of 100{,}000 events with a mean pileup of 200 (PU200), a usual
benchmark of tracking studies~\citep{trackml2019,atlasItk2025}, with tracks over a wide range of momentum and local
track density. A test event has about \PUTwoHundredHitsPerEvent{} hits. We train on \NumTrainEventsFullPileup{} events,
compare checkpoints and choose thresholds on \NumValidationEventsPileupLadder{} \emph{development events}, and
compare the pipelines in \cref{sec:pu200} on the \DetailedPUEvents{} events of the test split, the \emph{test events}.

For the building-block study of \cref{sec:lego}, we use PU0 events, in which only the hard scatter remains. Every
particle in ColliderML carries the index of its primary vertex, including secondaries, and every hit links the particle that
left it~\citep{colliderml2025}. Thus we can build each PU0 event from a PU200 event by keeping the particles of the hard-scatter
vertex, their descendants and their hits. We train on 10{,}000 of these events and validate on
\NumValidationEventsPileupLadder{} held-out events.

\section{Evaluation}
\label{sec:evaluation}

We call the hit lists returned by the ML track-finders \emph{tracks}. After a Kalman fit, we call them \emph{fitted tracks}. ACTS provides Python bindings, so we evaluate every pipeline with the truth matching, Kalman fit and performance code of ACTS. We run the full evaluation, including the Kalman fit, on the test events after inference, and the truth matching on the development events during training. Shared hits are allowed, that is one hit may belong to more than one track.\footnote{In the CKF tracks published with the dataset, \CKFSharedHitPercent\% of the hits on tracks are shared after ambiguity resolution, and \CKFTracksWithSharedHitPercent\% of the tracks contain at least one shared hit.}

\paragraph{Truth matching} A track matches a particle if its \emph{purity} (the fraction of the track's hits from the particle) and its \emph{completeness} (the fraction of the particle's hits on the track) are both above a threshold. This is called \emph{double matching} (DM). \emph{Loose DM} requires at least \MatchingVeryLoosePercent\% purity and completeness, and \emph{tight DM} at least \MatchingTightPercent\%.

\paragraph{Efficiency} is the fraction of selected truth particles that are matched to at least one track. We report efficiencies for the particle selections of~\cref{tab:evaluation_particles}. The physics and technical selections both require charged primary prompt particles from all collision vertices, and the technical selection adds a minimum number of hits. The hard-scatter selection is the physics selection restricted to the particles of the hard-scatter vertex. We call the efficiency for each selection the technical, physics and
hard-scatter efficiency, and quote the technical efficiency unless stated otherwise.

\paragraph{Track selection} For the detailed PU200 comparison in~\cref{sec:pu200}, a track must have at least \SelectionMinMeasurements{} hits. The Kalman fit starts from a triplet seed formed from pixel and short-strip hits with a minimum transverse separation of \SelectionSeedSeparationMm\,mm. When evaluating a track collection after a Kalman fit, we additionally require a fitted \pT{} of at least \KFFitPtMinGeV{}~GeV and not more than \KFMaxHoles{} holes (sensitive surfaces without a hit on the track) and \KFMaxOutliers{} outliers (hits failing the $\chi^2$-cut of \KFFitChiSquaredCut{}).\footnote{With a large $\chi^2$-cut, hits after a non-Gaussian effect such as large-angle scattering are not rejected.}

\paragraph{Fake rate} is the fraction of selected reconstructed tracks that cannot be associated with any truth particle according to the truth-matching criterion. The matching includes all particles, also those outside the particle selection, so the fake rate is the same for every particle selection. The matching can be evaluated for each reconstructed track because ColliderML contains the full truth record for all hits.

\paragraph{Duplicate rate} If two or more selected tracks are matched to the same particle,
one is counted as matched and the others as \emph{duplicates}. The duplicate rate is the number of duplicates divided by the total number of matched and duplicate tracks. Fake tracks are excluded from the denominator, so the duplicate rate is not lowered by a large fake rate. At tight DM, two tracks without a shared hit cannot both be matched to the same particle, so duplicates occur only
with shared hits.

Loose DM is common in track reconstruction studies, but it allows many missing or wrong hits on a track. We therefore focus on the tight DM efficiency, which can reveal differences between models and kinematic regions (efficiencies at other matching thresholds are in \cref{tab:matching_tolerance}).
We quote fake rates at loose DM, since a track with at least half of its hits from one particle, and at least half of that particle's hits, should not count as fake.

\begin{table}[tbp]
\centering
  \caption{Evaluation particle selections. Primary particles are particles that originate directly from a primary vertex within the beam spot. Particles with no hits are not included in the evaluation, so the physics and hard-scatter selections have an effective minimum of one hit. The production radius is the distance of the production vertex from the beam axis.}
\label{tab:evaluation_particles}
\begin{tabular}{lccc}
\toprule
Requirement & Physics & Hard scatter & Technical \\
\midrule
Minimum $\pT$ [GeV] & $1$ & $1$ & $1$ \\
Upper bound $|\eta|$ & $3$ & $3$ & $3$ \\
Upper bound production radius [mm] & $2$ & $2$ & $2$ \\
Upper bound production $|z|$ [mm] & $200$ & $200$ & $200$ \\
Minimum measurements & $0$ & $0$ & $7$ \\
Charged primary & Yes & Yes & Yes \\
Primary vertex ID & All & $1$ & All \\
\bottomrule
\end{tabular}
\end{table}

\section{Baselines}
\label{sec:baselines}

\begin{figure}[tbp]
\centering
\includegraphics[width=\linewidth]{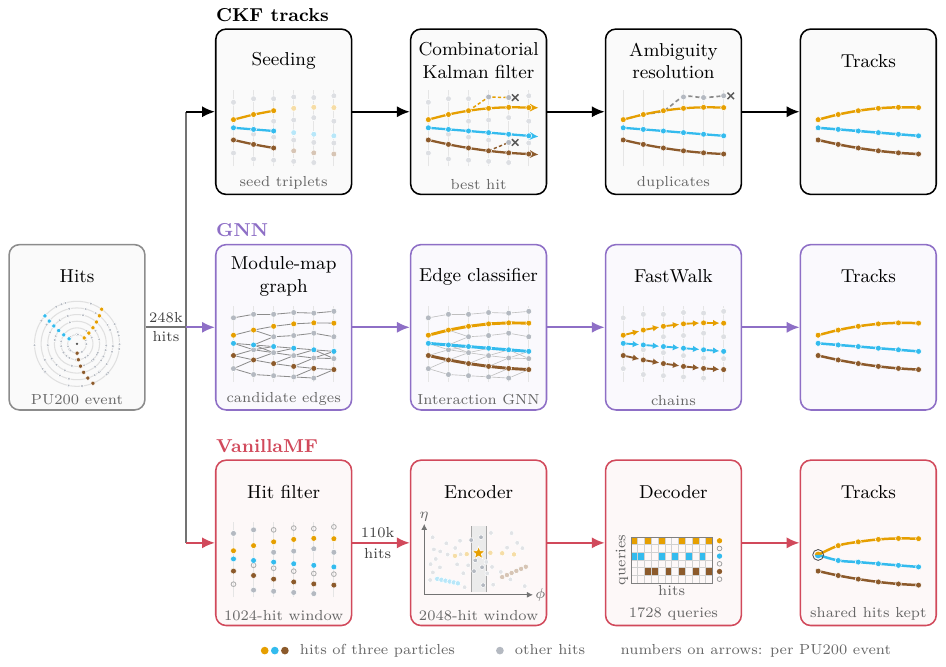}
\caption{The three baseline pipelines: the CKF, the GNN and VanillaMF, the published MaskFormer of Van Stroud
et~al.~\citep{vanstroud2024} trained with our recipe. Each stage shows what it does to the hits of one toy event, with
the hits of three particles in colour and all other hits in grey. The numbers on the arrows are hits per event at a
pileup of 200.}
\label{fig:pipelines_baselines}
\end{figure}

We compare every ML track-finder in this work with three baselines (Fig.~\ref{fig:pipelines_baselines}): the CKF
tracks published with the dataset, the GNN and VanillaMF. We run the GNN and VanillaMF from their published code,
Acorn~\citep{acornSoftware} and hepattn~\citep{hepattn7cfdeeb} respectively. We keep their published architectures,
but tune their hyperparameters on ColliderML: the graph construction and training of the GNN (\ref{app:gnn}), and for
the MaskFormer the learning rate, the attention window and a training recipe that all our MaskFormers share
(\ref{app:recipe} and \ref{app:vanilla}).

Every track-finder in this work receives only the hit positions, and derives its own input features from them. It
does not receive the size or shape of the \emph{cluster} of readout cells that forms each hit. The exceptions are a few
models with cluster inputs (\ref{app:ablation}, \ref{app:highpt_cluster}) and the published CKF tracks, whose fit uses
cluster-dependent uncertainties (\cref{sec:ckf}).

\subsection{Published CKF tracks}
\label{sec:ckf}

The ColliderML release includes a set of CKF tracks~\citep{colliderml2025}. They were reconstructed with the
standard ACTS pipeline, which forms seeds from the detector hits and extends them with the CKF through the whole
detector. Neighbouring active cells are
clustered, and the pixel clusters are converted into space points in the global frame. Triplets of pixel space points
form seeds, which give a first estimate of the track parameters. From each seed, the CKF propagates the track
parameters through the magnetic field, in both directions, from one sensitive surface to the next. On each surface, the CKF
keeps the single hit most compatible with the prediction, if its $\chi^2$ is below 15, and a Kalman update
combines the prediction with this hit. A track may have at most three holes and outliers in total. Candidates with fewer
than six hits are rejected, and a greedy ambiguity resolution removes the weaker of the candidates that share
hits, until no candidate has more than three shared hits. The fits in this pipeline used calibrated uncertainties for
each cluster size, which are not in the public dataset, so the hits of each CKF track depend on them. We
evaluate the hits of the CKF tracks in the same way as those of the ML tracks, with the same track selection, seed and
Kalman refit (\cref{sec:evaluation}).

The published CKF tracks have one misconfiguration: the seed finder assumes a field of 2~T, the ACTS default,
while the detector field is 3~T. In a test on 64 events, seeding at 3~T increases the efficiency above 1~GeV by about one
percentage point.

\subsection{GNN pipeline}
\label{sec:acorn}

Tracking pipelines based on edge-classifying GNNs have been studied for several years~\citep{farrell2018,ju2019}. An event is represented as a graph, with detector hits as nodes and potential track segments as edges. These pipelines typically consist of a graph-construction stage, an edge-classification stage, and a graph-segmentation stage that assembles tracks and resolves ambiguities. Following studies on the TrackML dataset~\citep{exatrkx2021,dezoort2021}, this approach has been developed further using ATLAS ITk simulation for the HL-LHC~\citep{caillou2022} and has shown competitive physics performance compared with standard reconstruction~\citep{gnn4itkPhysics2024,gnn4itkOptimizations2025}. It has also been applied to the ODD~\citep{huth2022}.

We construct the graph using a module map~\citep{moduleMap2021} in its triplet-based formulation~\citep{gnn4itkComputing2024}. The map records which triplets of detector modules a particle can traverse. For each recorded triplet, geometric cuts on the three hit positions determine which candidate edges enter the graph. In the published ATLAS method~\citep{gnn4itkOptimizations2025}, every cut uses the same window multiplier: each window extends a fixed number of standard deviations on either side of the mean, clipped to the observed extrema. The mean, standard deviation and extrema are calculated separately for each cut quantity and module triplet. We start from four standard deviations for every cut. In ColliderML the strips have no space points, so we apply the module map to the strip centres, add four triplet cuts and tune the cut windows. The cuts, the selected map and the fraction of true edges it keeps are in \ref{app:gnn}.

We score candidate edges with Acorn's \AcornModelClass{}~\citep{acornSoftware}, a message-passing Interaction Network~\citep{interactionNetworks2016}. The node features are \AcornNodeFeatures, with $r$ and $z$ divided by 1~m and 3~m, respectively. The \AcornEdgeCount{} edge features are $\Delta r$, $\Delta\phi$, $\Delta z$, $\Delta\eta$, $\Delta\phi/\Delta r$ and the product of $\Delta\phi/\Delta r$ with the mean endpoint radius. Here $\Delta\phi$ is the wrapped azimuthal difference in radians divided by $\pi$. At each of \AcornIters{} message-passing steps, an edge multilayer perceptron (MLP) updates each edge from its current features and those of its endpoints. A node MLP then updates each node using separate sums of incoming and outgoing edge messages. Each step has its own parameters. The hidden width is \AcornHidden{}, and the input and update MLPs have \AcornMLPLayers{} layers with ReLU activations and layer normalisation.

We train it with a weighted binary cross-entropy on graphs from the selected module map. The particles it is trained on and the learning-rate schedule are in \ref{app:gnn}. Our default track builder, \emph{FastWalkthrough}~\citep{gnn4itkComputing2024}, extracts chains of hits without branches and traverses the remaining graph to form tracks. We also evaluate two alternatives. Pure connected components (CC) treats each connected component of the graph of edges with a score above a threshold as a track. Connected components with junction removal (CC\&JR) adds a step that resolves \emph{junctions}, hits with several high-scoring incoming or outgoing edges. \ref{app:gnn-track-builders} compares all three builders on the same GNN edge scores and gives their thresholds.

\subsection{MaskFormer}
\label{sec:maskformer}

As a second ML baseline we use VanillaMF, the MaskFormer of Ref.~\citep{vanstroud2024}, which adapts a set-prediction
architecture from image segmentation \citep{maskformer2021,mask2former2022} to track finding. The model holds a fixed
number $N_q$ of \emph{queries}, each representing a track. The initial query vectors are learned
parameters and are identical across events. An \emph{encoder} first updates each hit by attention to other hits. In
the \emph{decoder}, the queries are then updated per event through cross-attention to the hits and self-attention among
the queries. From each updated query the model predicts whether it corresponds to a particle (object score), and
which hits belong to it (assignment score, between 0 and 1 for every query-hit pair). During inference at a pileup of 200, we keep the
queries with an object score of at least 0.2 and, for each of them, the hits with an assignment score of at least 0.5,
its mask. Each kept query is then a reconstructed track. A hit can belong to more than one track, and unassigned hits are treated as noise\footnote{The query embeddings can additionally feed regression heads, for example for the track parameters (for learned track fits, see~\citep{miller2025,renusch2026}), though in this work we use only the two predictions above.}.

\begin{figure}[H]
\centering
\includegraphics[width=\linewidth]{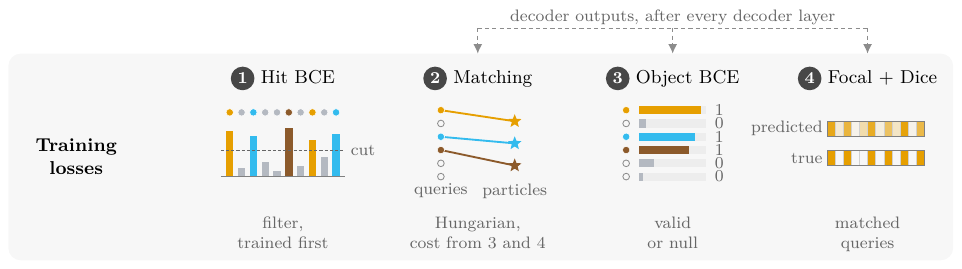}
\caption{Training losses of the MaskFormer pipeline. (1) A hit filter is trained first, with a binary
cross-entropy (BCE) loss on each hit, and hits below a score cut are removed before the MaskFormer. (2) After every decoder layer, queries (circles)
are matched to particles (stars) by Hungarian matching, with a cost built from the terms of (3) and (4). (3) A BCE
loss on the object score of each query, with target 1 for a matched query (valid) and 0 otherwise (null). (4) Focal
and Dice losses on the masks of the matched queries.}
\label{fig:pipelines_losses}
\end{figure}

The object prediction is trained with a binary cross-entropy loss, and the hit mask with a focal
\citep{focal2017} and a Dice \citep{dice2016} loss. Since the queries have no intrinsic order, training requires a
choice of which query predicts which particle. This is made by \textit{Hungarian matching} \citep{kuhn1955}: for each event, a
cost is computed for every query-particle pair from the same three terms, and the one-to-one assignment with the
lowest total cost is selected. Matched queries are trained towards the hits of their particle, and unmatched queries
towards predicting no particle (Fig.~\ref{fig:pipelines_losses}). The number of queries $N_q$ is fixed per pileup level and must exceed the largest number of \emph{target particles},
the particles the model is trained to reconstruct, in an event: we use 256 queries at PU0 and 1{,}728 at PU200.

In principle, the model predicts the hit-to-track assignment in a single step. However, since the number of assignment scores scales with the number of hits, in Ref.~\citep{vanstroud2024} a separate \emph{hit filter} first removes hits unlikely to originate from a target particle, analogous to the graph construction cuts of the GNN pipeline. The hit filter is a \FilterLayers{}-layer transformer encoder
in which each hit attends to a window of the \FilterWindow{} hits closest to it in $\phi$, and hits with a score below its threshold are removed. The kept hits then
pass through the steps above. Detailed descriptions of the architecture implementations are in \ref{app:maskformer}, with training details in \ref{app:recipe}.

For VanillaMF at a pileup of 200, we keep the published model size and tune the attention window and the learning
rate. In its encoder, each hit attends to a window of the hits closest to it in $\phi$. We compare windows of
\RefWindow{} hits (the published value) and 2{,}048 hits. We use the 2{,}048-hit window, which gives the higher tight
efficiency (Table~\ref{tab:vanilla_tunings}).

\subsection{Baseline physics performance}

\leavevmode
In \cref{tab:selection_metrics}, we compare the tracks of the two ML baselines with the published CKF
tracks at a pileup of 200. For the ML baselines, we choose the score thresholds, the \emph{working point}, by balancing efficiency
against fake rate (\cref{sec:pu200_calibration},
Fig.~\ref{fig:pu200_calibration}). Their training budgets are compared in \ref{app:training_cost}.

The GNN has a higher efficiency than the CKF tracks at both loose and tight DM, and a lower fake rate. For the CKF
tracks, the drop in efficiency from loose to tight DM is larger in the lowest \pT{} interval of
\cref{tab:highpt_technical} than in the highest. Tight efficiency is \PtBinsCkfTightLowest\% in the lowest
interval and \PtBinsCkfTightHighest\% in the highest. Low-\pT{} particles
dominate the \ttbar{} sample, so this drop lowers the overall CKF efficiency. VanillaMF has the lowest efficiency of the three: 93.5\% at loose DM and 66.4\% at
tight DM. While the training objective of the MaskFormer aligns well with the tracking problem, this low tight efficiency motivates the question: \textbf{What makes a good ML track-finder?} We study its building blocks in \cref{sec:lego}. In \cref{sec:pu200}
we compare the above baselines with the three MaskFormers that we select in \cref{sec:lego}.
\section{Building blocks of ML track-finders}
\label{sec:lego}

We study how the building blocks of an ML track-finder affect its efficiency. VanillaMF has a low tight efficiency at a
pileup of 200 (\cref{sec:baselines}), so we look for blocks that raise it. We vary the blocks of two \emph{default models}, MaskFormers that differ from
VanillaMF only in the encoder (\cref{sec:lego_blocks}), and we rebuild other kinds of published track-finders from the
same blocks: edge classification, object condensation, HEPTv2, EGT and classification of hits into bins of track
parameters. The blocks fall into six kinds: the encoder, the losses, the hit inputs, the decoder, the matching, and
auxiliary losses. 

To keep the configuration space tractable, we use two classes: \textit{variations}, mostly single changes
to a block or to the training recipe of one default model, and \textit{emulations}, each a
published track-finder rebuilt from our blocks and trained with our recipe. We use the emulations to check whether
published combinations of blocks give a gain beyond single changes. In total we test \AblConfigurations{}
configurations: 30 variations, \AblEmulations{} emulations and
the \AblPublishedModels{} published MaskFormers~\citep{vanstroud2024,duckett2026}. We run them at a pileup of 0, where a study of this size is
computationally feasible. Also, we omit the hit filter, since at a pileup of 0
only the hard scatter remains. Some choices may have a different effect at a pileup of 200, so we also train three of the
models at a pileup of 200 (\cref{sec:pu200}). The main results are in \cref{sec:component_ablations}, and the
protocol and detailed results are in \ref{app:ablation}.
The \PuZeroStudyFinalRuns{} training runs behind these results required approximately \PuZeroStudyFinalGPUHoursAbout{} A100 GPU-hours.

\subsection{\texorpdfstring{Two default MaskFormers}{Two default MaskFormers}}
\label{sec:lego_blocks}

\leavevmode The two default models differ from VanillaMF only in the encoder of the track-finder. The encoder blocks
define the attention neighbourhood of each hit and how the relative positions of hits enter the attention. In
VanillaMF, this neighbourhood is a \emph{rank window}, a fixed number of the hits closest in $\phi$. On the PU0 test events without a hit filter, after
60{,}000 updates, VanillaMF has a technical tight efficiency of \PuZeroVanillaMFTightEfficiency\%
(\cref{tab:litemu_final}). 

\begin{figure}[tbp]
\centering
\adjustbox{max width=\textwidth}{\includegraphics{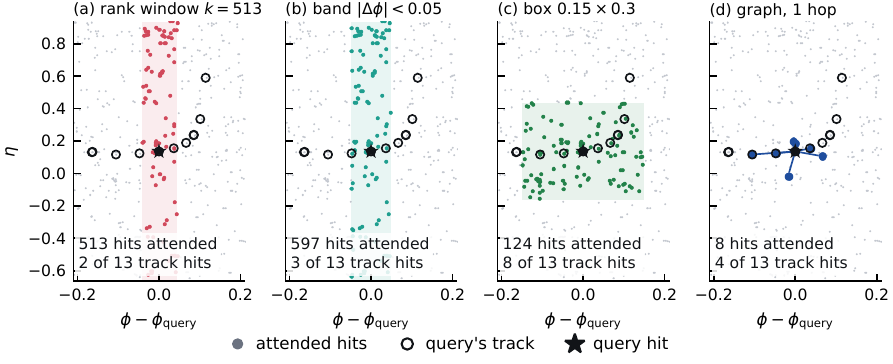}}
\caption{Four attention neighbourhoods of the same hit (star) in an event at a pileup of 20. Open
circles: hits of the particle of this hit. The rank window and the band extend beyond the $\eta$ range shown.
Lines in (d): module-map edges of this hit.}
\label{fig:neighbourhoods}
\end{figure}

Starting from VanillaMF, we restrict the attention to the graph built by the module map of
the GNN pipeline (\cref{sec:acorn}), with an edge-aware graph transformer encoder. Each layer builds a message for
each edge from the two hit embeddings and their relative geometry, and adds it to the attention scores and the
values of multi-head dot-product attention. The MaskFormer decoder is unchanged. This model is \textit{GraphMF}, and its tight efficiency is \PuZeroGraphMFTightEfficiency\%. As a graph-free alternative, we
restrict attention to a $(\phi,\eta)$ box around each hit, with a rotary position encoding (RoPE) in $(\phi,\eta)$.
This model is \textit{RopeMF}, and its tight efficiency is \PuZeroRopeMFTightEfficiency\%.\footnote{Without the rotary
encoding, the box attention has a tight efficiency of \AblNoRopeTight\% over \AblNoRopeSeeds{} training runs (\cref{tab:ablation_final}).} The neighbourhoods, the edge-aware encoder and RoPE are described in full in \ref{app:blocks}. Fig.~\ref{fig:neighbourhoods} shows four neighbourhoods of one hit: the rank window, a band in $\phi$ around the
hit, the RopeMF box and the module-map graph. 

\subsection{Components at a pileup of 0}
\label{sec:component_ablations}
\begin{figure}[tbp]
\centering
\includegraphics[width=\linewidth]{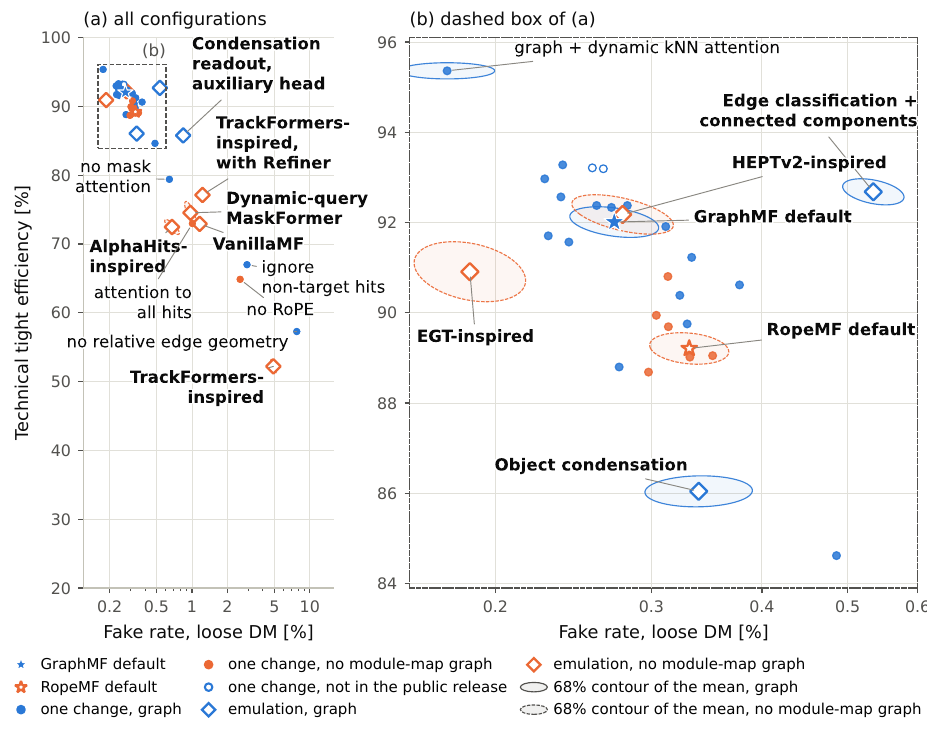}
\caption{Technical tight efficiency against loose fake rate at PU0 on the \AblTestEvents{} test events. Panel (a)
shows all configurations and panel (b) the region inside the dashed box of (a). Dots: configurations with one change from the matched
default, named in Fig.~\ref{fig:ablation_forest}; open dots use cluster-size inputs that are not in the public
release. Diamonds: emulations and published architectures. Stars: the GraphMF (filled) and RopeMF (open) defaults. Blue: with the module-map graph; orange: without it. Ellipses: 68\%
contours of the labelled means (\ref{app:ablation}). Every MaskFormer is evaluated with an object threshold of 0.3 and a mask threshold of 0.5.}
\label{fig:ablation_pareto}
\end{figure}

\begin{figure}[tbp]
\centering
\includegraphics[width=\linewidth,height=0.78\textheight,keepaspectratio]{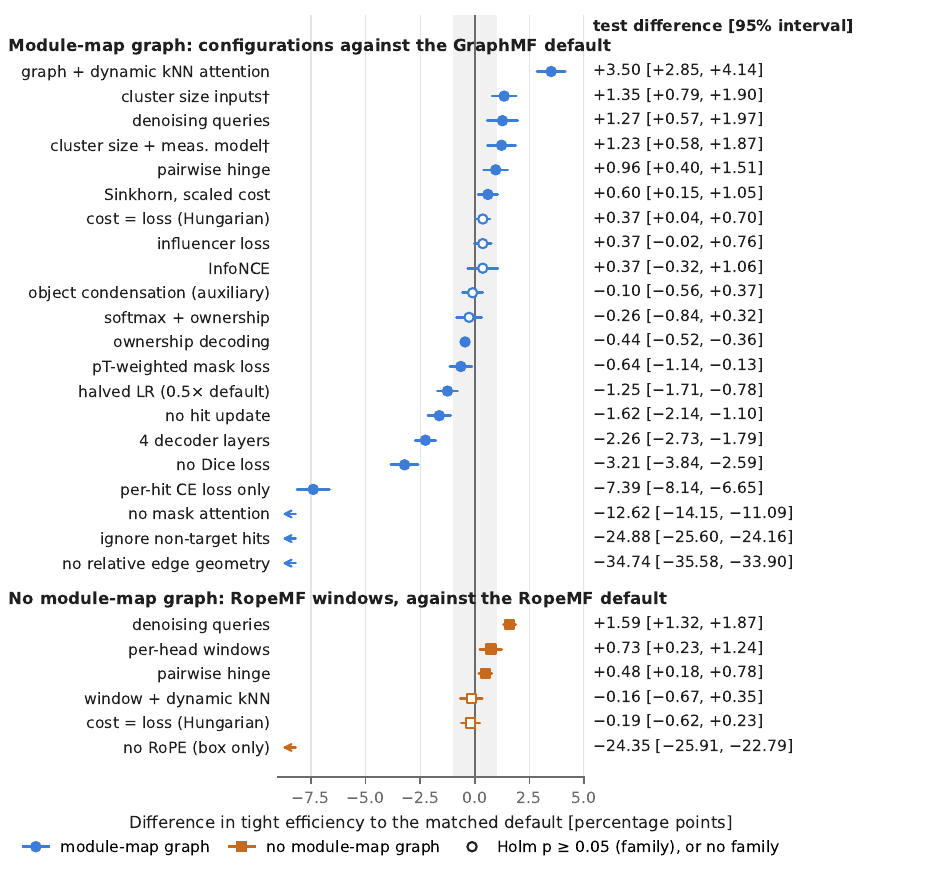}
\caption{Paired difference in technical tight efficiency before the fit between each PU0 configuration and its
matched default, on the \AblTestEvents{} test events. Lines: unadjusted 95\% intervals over training runs and events. Filled
markers: $p<0.05$ after the Holm correction within the family; open markers: $p\geq0.05$, or no family. Shaded band:
$\pm1$ percentage point. $\dagger$: cluster-shape inputs that are not in the public release. The GraphMF configurations without the
module-map graph are in \cref{tab:ablation_final}.}
\label{fig:ablation_forest}
\end{figure}

We train each configuration \AblSeedsMin{} to \AblSeedsMax{} times with different random seeds, without a hit filter,
and evaluate it on the \AblTestEvents{} PU0 test events. Configurations built on RopeMF are compared with RopeMF. Every other configuration, including those without the
module-map graph, is compared with GraphMF. The full table and a description of each configuration are in
\ref{app:ablation}. The efficiencies during training are in Fig.~\ref{fig:pu0_histories}. In Fig.~\ref{fig:ablation_pareto}, we show the ablation
configurations, the two defaults and the emulations of published track-finders (below) on the axes of tight efficiency
and loose fake rate. The difference between each configuration and its matched default is shown in
Fig.~\ref{fig:ablation_forest} and \cref{tab:ablation_final}.

\textbf{A few blocks are essential.} These are the relative edge geometry of the graph attention, the masked decoder cross-attention, in which each query
attends only to the hits of its current mask, the hits of non-target particles in the mask loss, the Dice
loss, and enough decoder layers. Without the relative edge geometry, the masking or the non-target hits, the tight efficiency is \AblNoMaskAttentionLoss{} to
\AblNoEdgeFeaturesLoss{} percentage points lower (\cref{tab:ablation_final}).

\textbf{Few single changes give a significant gain.} Most single changes do not raise the tight efficiency
significantly. Only \AblSignificantSingleGains{} single-change configurations on GraphMF do, with
\AblSignificantSingleGainsPublic{} of them using public data. When we set the matching cost equal to the loss, or add a
contrastive (InfoNCE), object-condensation or influencer loss on a hit embedding, no difference from the default is significant
after the Holm correction. We test many configurations, so some differences would have $p<0.05$ by chance. The Holm
correction raises the $p$-values within each family of related configurations (\cref{tab:ablation_final}), so that
the probability of at least one false significant result in a family is at most 5\%. We call a difference
significant if its corrected $p$-value is below 0.05 (filled markers in Fig.~\ref{fig:ablation_forest}).

\textbf{Dynamic attention neighbourhoods give the largest gain.} Attention to the $k$ nearest neighbours (kNN) of each hit in
the hidden state, which we call \emph{dynamic kNN}, joined with the module-map graph, adds \AblDynKnnGain{} percentage
points of tight efficiency. In the dynamic kNN configuration, the 16 nearest neighbours of each hit in the hidden state
are recomputed every two encoder layers, from the third layer on. They are joined with the module-map graph in the
attention mask of the next two layers. In EggNet~\citep{eggnet2024} and EGT~\citep{ou2026}, the neighbourhoods are also rebuilt from the hidden state, as in GravNetNorm for jet tagging~\citep{gravnetnorm2023}, while in HEPTv2~\citep{miao2026} the attention buckets are hashed from fixed
detector coordinates. At PU200, a training step with the dense kNN search takes \DynKnnStepIncreaseDefaultPercent{}
to \DynKnnStepIncreaseContiguousPercent\% longer than a GraphMF step on one A100 GPU, depending on the decoder masking. A related block we considered out-of-scope is the learned pooling of
hierarchical GNNs~\citep{liu2023hgnn}, in which hits are grouped into super-nodes that represent tracks, and messages also pass between these
super-nodes.

\textbf{Training targets and matching give smaller gains.} Denoising queries~\citep{dndetr2022,mpformer2023} add
\AblDenoiseGain{} percentage points of tight efficiency. During training only, we add one extra query per target
particle. In every decoder layer, its attention mask is the true track with 20\% of the hits dropped and 10\% swapped
for nearby hits, and its training target is the true track. A pairwise-hinge loss on a hit embedding adds \AblHingeGain{} percentage points. This
loss is lower when the hits of a particle are close together and the nearest hits of other particles lie beyond a
margin, whereas HEPTv2 trains its hit embedding with a contrastive InfoNCE loss. Replacing Hungarian with Sinkhorn
matching~\citep{cuturi2013}, with the cost scaled by the number of target particles, adds \AblSinkhornScaledGain{}
percentage points.

\textbf{Cluster sizes help, but are not public.} The CKF tracks use measurement uncertainties that depend on the cluster
size (\cref{sec:ckf}), while our models use only the public hit positions. To measure the effect of this difference, we
train configurations with cluster sizes as additional inputs. Including cluster-size inputs adds about \AblClusterSizeGain{}
percentage points of tight efficiency, but they are not in the published release (\ref{app:ablation}). They can be generated with the public ColliderML production code~\citep{collidermlProduction}. For the
cluster sizes alone, the gain at high \pT{} (\HighptPtMin{} to 100~GeV) is \AblClusterSizeGainHighPt{} percentage points, with an interval that
includes zero. We study these features at high \pT{} in \ref{app:highpt}.

\textbf{Edge classification on the GraphMF encoder is more efficient than the default, at a higher fake rate.} We emulate five published
methods at PU0, rebuilt from our building blocks and trained with our recipe
(Fig.~\ref{fig:ablation_pareto}, \ref{app:ablation}). Two emulations have a higher tight efficiency than the
GraphMF default, which has \PuZeroGraphMFTightEfficiency\%. Edge classification with connected components on the
GraphMF encoder has a paired difference of $+\EmuEdgeGain$ percentage points, at about twice the loose fake rate. The HEPTv2-inspired emulation has a tight efficiency of
\PuZeroHeptInspiredTightEfficiency\% and a paired difference of $\EmuHeptGraphDiff$ percentage points. This emulation is RopeMF with an added multi-positive
InfoNCE loss on a hit embedding (\cref{tab:emulation_scope}) and twice the peak learning rate, and its improvement over RopeMF is $+\EmuHeptFlexGain$
percentage points.

\textbf{Models trained at a pileup of 200.} To test whether the order of the models at PU0 holds at a pileup of 200,
we train three of them at that pileup (\cref{sec:pu200}) and call them the \emph{three PU200 MaskFormers}. The first two are the default models of \cref{sec:lego_blocks}:
RopeMF, without the module-map graph, and GraphMF, with attention on the module-map graph. The third is GraphMF with
dynamic kNN attention joined with the module-map graph, which we call \textit{GraphMF-kNN}. Dynamic kNN is the single
change with the largest gain at PU0, \AblDynKnnGain{} percentage points of tight efficiency over GraphMF
(\cref{tab:ablation_final}).

\FloatBarrier

\section{Detailed comparison at a pileup of 200}
\label{sec:pu200}

\begin{figure}[tbp]
\centering
\includegraphics[width=\linewidth,height=0.72\textheight,keepaspectratio]{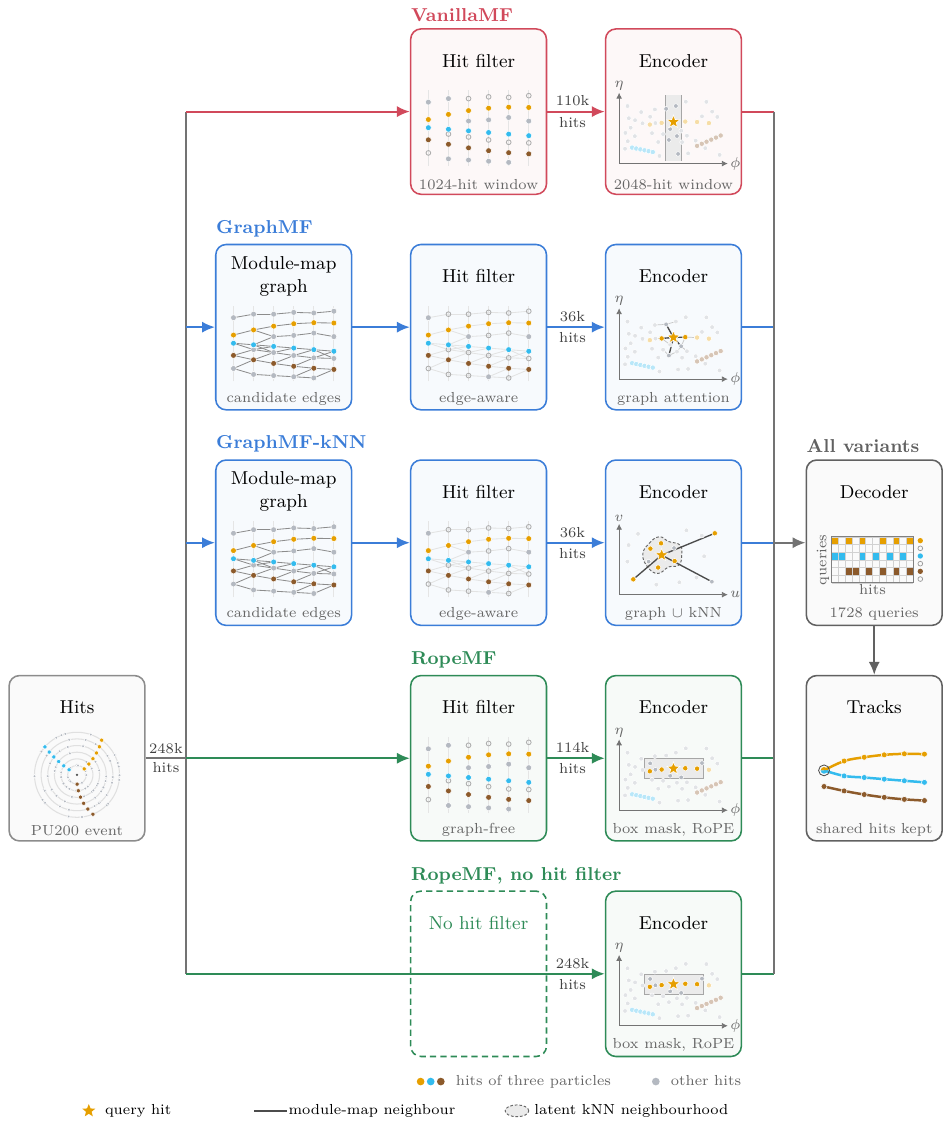}
\caption{The MaskFormer pipelines that are trained and evaluated at a pileup of 200. Arrow labels give the mean number of hits per event.}
\label{fig:pipelines_variants}
\end{figure}

In this section, we ask whether the results at a pileup of 0 carry over to a pileup of 200 for the three PU200
MaskFormers of \cref{sec:lego}: the default models GraphMF and RopeMF, and GraphMF-kNN. We compare them with the three
baselines. \Cref{fig:pipelines_variants} shows the MaskFormer pipelines. We first describe the training, the hit filters and the calibration of the selected pipelines. The detailed comparison uses the same \DetailedPUEvents{} test events for every pipeline. \Cref{sec:pu200_pattern_reco} compares pattern recognition, the task the models are trained for. \Cref{sec:pu200_track_fitting} compares the tracks after a Kalman fit, and \cref{sec:compute}
the computational performance of the pipelines on one GPU.

\subsection{Training}

We train VanillaMF, GraphMF, RopeMF and GraphMF-kNN on the same
\GraphMFTrainEvents{} PU200 events for \PUTwoHundredFinalStep{} updates,
with one seed per model. Each MaskFormer update uses four events, one per GPU, and each GNN update uses a single event. Training the four MaskFormers and their hit filters took about \PuTwoHundredTrainGPUHoursAbout{} A100
GPU-hours in total, of which RopeMF took the most, about \RopeMFLoggedGPUHoursAbout. The GNN took about \AcornTrainGPUHoursAbout{} GPU-hours on one H100. Learning-rate schedules are given in \ref{app:pu200_training}, and the training cost in
\ref{app:training_cost}.

GraphMF and GraphMF-kNN share the same hit filter, random seed and learning-rate schedule. This comparison isolates
the effect of dynamic kNN attention. RopeMF uses its own hit filter, so its comparison
with GraphMF measures the combined effect of changing the filter and the
encoder.

\subsection{Hit filters}
\label{sec:hitfilter}

The compute cost of an ML track-finder grows with the number of hits, and for dense attention it grows with
its square~\citep{hept2024}. Many
pipelines therefore restrict the hits or edges with a cheaper step before the track finding: the graph construction
and filter of Exa.TrkX~\citep{exatrkx2021}, the module-map graph of GNN4ITk~\citep{gnn4itkComputing2024}, and the hit
filter of the MaskFormer~\citep{vanstroud2024}. Each hit filter is the published filter with the attention of its track-finder: the VanillaMF filter is unchanged, the RopeMF filter uses the RopeMF box, and the GraphMF filter attends along the edges of the module-map graph.

RopeMF does not use the module-map graph, so without a hit filter it is a pipeline of a single step. We fine-tune RopeMF without a hit filter from update \PUTwoHundredBranchStep{} (\ref{app:filter_swap}). Its technical
tight efficiency is \SwapFlexNoneTechTight\%, against \SwapFlexFlexTechTight\% behind its own filter. A single model
therefore reaches the efficiency of its two-step pipeline, though the hit filter reduces the inference time: on one H100 GPU, the
pipeline takes 287~ms per event with the filter and 351~ms without it (\cref{sec:compute}).

The GraphMF and VanillaMF filters are calibrated to a signal-hit efficiency (the fraction of target-particle hits
kept) of about 97\%. At this efficiency, the GraphMF filter keeps about a third as many hits as the VanillaMF filter. The GraphMF filter has the largest effect among the hit filters. On the \DetailedPUEvents{} test events, RopeMF and VanillaMF are both more efficient behind the GraphMF filter than behind their own
filters. The technical tight efficiency of RopeMF is \SwapFlexEdgeTechTight\% behind the GraphMF filter (\SwapFlexEdgeGain{} percentage points higher than behind its own filter). For VanillaMF, it is \SwapVanillaEdgeTechTight\% (\SwapVanillaEdgeGain{} percentage points higher than behind its own filter). Behind the GraphMF filter, RopeMF is therefore above GraphMF, and VanillaMF is above the CKF tracks. The calibration and the track-finders behind each filter are in
\ref{app:hit_filters}.

\subsection{Calibration}
\label{sec:pu200_calibration}

\begin{figure}[tbp]
\centering
\includegraphics[width=\textwidth]{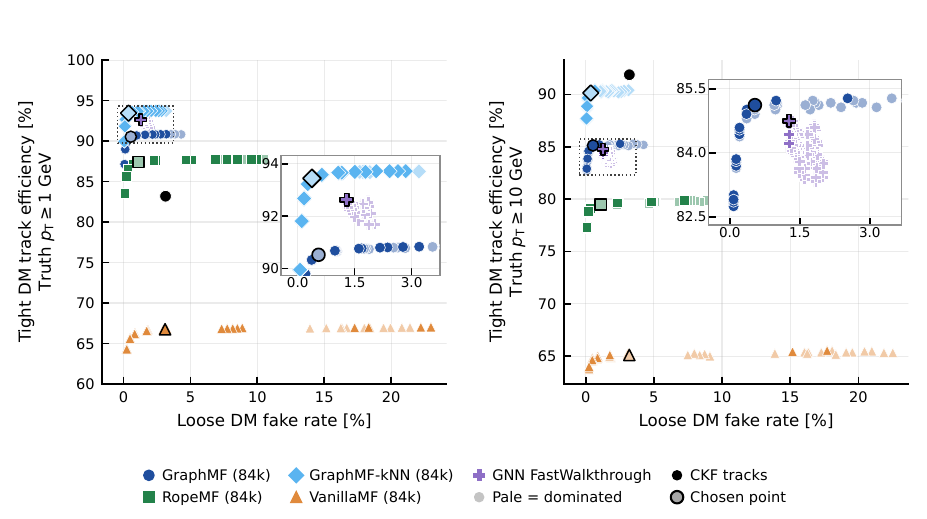}
\caption{Technical tight efficiency against the loose fake rate before the fit, at a pileup of 200, for truth
particles with $\pT\geq1$~GeV (left) and $\pT\geq10$~GeV (right). The legend gives the number of training updates of
each MaskFormer checkpoint in parentheses. Pale markers: dominated working points, for which another working point of the same model has at least
the same efficiency at no higher fake rate.
Insets: the dotted regions, enlarged.}
\label{fig:pu200_calibration}
\end{figure}

By \emph{calibration} we mean the choice of the
parameters that act only at inference, such as the object and mask thresholds of the MaskFormer models and the
edge-score cut of the GNN. We choose them by a grid scan. \Cref{fig:pu200_calibration} shows the efficiency and fake rate of the investigated working points. More working points are in~\cref{fig:pu200_calibration_appendix}. We choose working points on or close to the Pareto frontier with a balance between efficiency and fake rate. For GraphMF, GraphMF-kNN, RopeMF and VanillaMF, the selected point is an object threshold of 0.2 and a mask threshold of 0.5. For the GNN, it is FastWalkthrough with an edge-score cut of 0.075 (thresholds of all three track builders in \ref{app:gnn-track-builders}). 

\subsection{Pattern recognition}
\label{sec:pu200_pattern_reco}

All models have high efficiencies at loose DM, with differences appearing at tight DM (\cref{tab:selection_metrics}). There, GraphMF-kNN leads with \DetailedDynKnnTightEfficiency\% technical efficiency, followed by the GNN, GraphMF and RopeMF. These four pipelines are all more efficient than the CKF tracks, which have 82.92\%, and VanillaMF is less efficient. The gain from dynamic kNN attention at a pileup of 0 carries over: GraphMF-kNN is 3.0 percentage points above GraphMF. GraphMF-kNN also has the lowest fake rate, \HighptEdgeKnnVLFake\%, against \HighptGnnVLFake\% for the GNN. VanillaMF has the highest fake rate among the ML models. The MaskFormers have higher duplicate rates than the GNN, since in a MaskFormer one hit can belong to several tracks, whereas the tracks of the GNN track builders are mostly disjoint.

\begin{table}[tbp]
\centering
\small
\resizebox{\textwidth}{!}{\begin{tabular}{lrrrr}
\toprule
 & \multicolumn{3}{c}{Loose DM [\%]} & Tight DM [\%] \\
Model & Efficiency & Fake rate & Duplicate rate & Efficiency \\
\midrule
GNN & $\mathbf{99.558}\pm0.002$ & $1.288\pm0.003$ & $0.0180\pm0.0005$ & $92.73\pm0.01$ \\
GraphMF & $98.677\pm0.004$ & $0.554\pm0.002$ & $0.4265\pm0.0023$ & $90.34\pm0.01$ \\
RopeMF & $97.906\pm0.005$ & $1.132\pm0.003$ & $0.6311\pm0.0028$ & $87.30\pm0.01$ \\
GraphMF-kNN & $98.919\pm0.004$ & $\mathbf{0.375}\pm0.002$ & $0.5063\pm0.0025$ & $\mathbf{93.31}\pm0.01$ \\
VanillaMF & $93.457\pm0.009$ & $3.201\pm0.006$ & $0.1679\pm0.0015$ & $66.36\pm0.02$ \\
CKF tracks & $96.378\pm0.007$ & $3.284\pm0.005$ & $\mathbf{0.0087}\pm0.0003$ & $82.92\pm0.01$ \\
\bottomrule
\end{tabular}
\unskip}
\caption{Pattern recognition metrics for the technical selection on \DetailedPUEvents{} test events, in percent, with
binomial uncertainties. Each ML model is one training run, and the seed spread at a pileup of 0 is in
\ref{app:ablation}. The highest efficiency and the lowest fake and duplicate rates of each column are in bold. The physics and hard-scatter selections are in
Table~\ref{tab:selection_metrics_appendix}.}
\label{tab:selection_metrics}
\end{table}

\begin{figure}[tbp]
\centering
\includegraphics[width=\textwidth,height=.67\textheight,keepaspectratio]{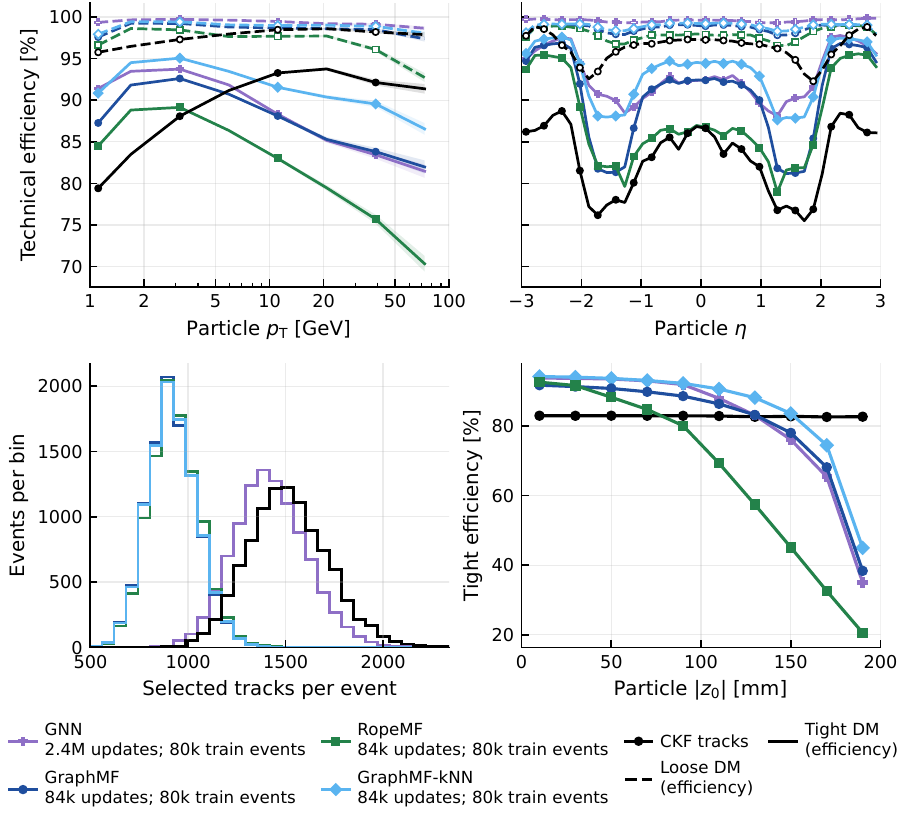}
\caption{Selected comparison plots on the \DetailedPUEvents{} test events at a pileup of 200. Top: technical efficiency versus truth \pT and $\eta$, at loose DM (dashed) and tight DM (solid), with binomial error bands. Bottom left: selected tracks per event before truth matching. Bottom right: technical tight efficiency versus truth $|z_0|$, with binomial error bands.}
\label{fig:pu200_comparison}
\end{figure}

Low-\pT{} particles dominate the \ttbar{} sample, so the aggregate efficiencies hide the high-\pT{} region, where
the order of the pipelines changes (\cref{fig:pu200_comparison,tab:highpt_technical}). At high \pT{}, the ML pipelines find the particles but build less pure tracks than the CKF. From \PtBinsTopMin{} to
100~GeV, the loose-DM efficiency of GraphMF is \PtBinsGraphMFLooseTop\%, against \PtBinsCkfLooseTop\% for the CKF
tracks, while at tight DM every ML pipeline is below the CKF tracks (\cref{tab:highpt_technical}). The CKF tracks use
cluster information that is not in the public release. As those features are not yet public, we do not present studies on them in the main body of this work. As reported in \ref{app:highpt}, with cluster features in its hit inputs, we observe GraphMF-kNN achieving a tight efficiency of \HighptEdgeKnnClusterHighPt\% from \HighptPtMin{} to 100~GeV, against \HighptCkfHighPt\% for the
CKF tracks.

The bottom right panel of \cref{fig:pu200_comparison} shows the technical tight efficiency against the longitudinal impact parameter $z_0$, the position along the beam
axis at which the particle passes closest to the beam axis (in two \pT{} ranges in \cref{fig:eff_d0_z0}). The efficiency of the CKF tracks is almost constant in $|z_0|$, and that of every
ML pipeline is lower at large $|z_0|$. For $|z_0|<50$~mm, RopeMF and GraphMF have almost the same technical tight
efficiency. Between 100 and 140~mm, that of RopeMF is 20 percentage points lower. The source of this drop remains to be explained.

The bottom left panel of \cref{fig:pu200_comparison} compares the number of selected tracks before truth matching. The GNN pipeline and the CKF produce substantially more tracks, and the GNN pipeline also produces more short tracks (\cref{fig:pu200_quality}). This is plausible, as the classified graph is segmented by a rule-based algorithm that has no notion of target particles.

\begin{table}[tbp]
\centering
\resizebox{\linewidth}{!}{\begin{tabular}{llrrrrrr}
\toprule
Truth matching & Truth $\pT$ [GeV] & GNN & GraphMF & RopeMF & GraphMF-kNN & VanillaMF & CKF tracks \\
\midrule
Tight DM & 1--2.3 & 92.67 & 90.04 & 87.13 & \textbf{93.08} & 64.99 & 81.89 \\
 & 2.3--8.1 & 93.47 & 92.34 & 88.75 & \textbf{94.83} & 74.61 & 88.50 \\
 & 8.1--15.2 & 88.31 & 88.10 & 82.99 & 91.55 & 69.03 & \textbf{93.27} \\
 & 15.2--100 & 84.36 & 84.58 & 77.61 & 89.79 & 63.73 & \textbf{93.10} \\
\midrule
Loose DM & 1--2.3 & \textbf{99.54} & 98.60 & 97.84 & 98.85 & 92.98 & 96.19 \\
 & 2.3--8.1 & \textbf{99.70} & 99.16 & 98.34 & 99.36 & 96.20 & 97.39 \\
 & 8.1--15.2 & \textbf{99.46} & 98.67 & 97.68 & 98.97 & 95.76 & 98.47 \\
 & 15.2--100 & \textbf{99.12} & 98.45 & 96.81 & 98.88 & 95.32 & 98.42 \\
\bottomrule
\end{tabular}
\unskip}
\caption{Technical efficiency [\%] on \DetailedPUEvents{} events, in four intervals of truth $\pT$.}
\label{tab:highpt_technical}
\end{table}

\subsection{Track fitting}
\label{sec:pu200_track_fitting}

To understand downstream performance of models trained only on the finding task, we compare the track collections of the selected models after a Kalman fit, using the same \DetailedPUEvents{} PU200 test events as in the previous subsection. After the fit, we apply the track selection of \cref{sec:evaluation}. Implicitly, a valid triplet seed is required for fitting, and the fit must succeed without error. Our reference in this section is the truth tracks (hits grouped by simulated particle and ordered by simulation time), in place of refitted CKF tracks. With this reference, the hit assignment is ideal, while seed and fit failures, fit outliers and selection losses remain.

All pipelines use the same hit-based triplet seed, fitter and track selection. The dataset lacks calibrated cluster uncertainties, so the fitter assigns measurement uncertainties from the detector pitch divided by $\sqrt{12}$.\footnote{The CKF tracks published with the dataset are fitted using calibrated cluster uncertainties, so the resolutions differ from the resolutions in the present study.} We apply only loose DM in this section, since the fit and the track selection already remove tracks with more than \KFMaxHoles{} holes or \KFMaxOutliers{} outliers.

\begin{table}[tbp]
\centering
\small
\setlength{\tabcolsep}{5pt}
\begin{tabular}{l*{6}{>{\raggedleft\arraybackslash}p{14mm}}}
\toprule
Model & \multicolumn{2}{c}{Efficiency [\%]} & \multicolumn{2}{c}{Duplicate rate [\%]} & \multicolumn{2}{c}{Fake rate [\%]} \\
\cmidrule(lr){2-3}\cmidrule(lr){4-5}\cmidrule(lr){6-7}
 & Pre-fit & Post-fit & Pre-fit & Post-fit & Pre-fit & Post-fit \\
\midrule
GNN & \textbf{\KFGNNProtoEfficiency} & \KFGNNFitEfficiency & \textbf{\KFGNNProtoDuplicate} & \textbf{\KFGNNFitDuplicate} & \KFGNNProtoFake & \KFGNNFitFake \\
GraphMF & \KFGraphMFProtoEfficiency & \KFGraphMFFitEfficiency & \KFGraphMFProtoDuplicate & \KFGraphMFFitDuplicate & \KFGraphMFProtoFake & \KFGraphMFFitFake \\
RopeMF & \KFRopeMFProtoEfficiency & \KFRopeMFFitEfficiency & \KFRopeMFProtoDuplicate & \KFRopeMFFitDuplicate & \KFRopeMFProtoFake & \KFRopeMFFitFake \\
GraphMF-kNN & \KFDynKnnProtoEfficiency & \textbf{\KFDynKnnFitEfficiency} & \KFDynKnnProtoDuplicate & \KFDynKnnFitDuplicate & \textbf{\KFDynKnnProtoFake} & \textbf{\KFDynKnnFitFake} \\
VanillaMF & \KFMaskFormerProtoEfficiency & \KFMaskFormerFitEfficiency & \KFMaskFormerProtoDuplicate & \KFMaskFormerFitDuplicate & \KFMaskFormerProtoFake & \KFMaskFormerFitFake \\
Truth tracks & \KFTruthProtoEfficiency & \KFTruthFitEfficiency & \KFTruthProtoDuplicate & \KFTruthFitDuplicate & \KFTruthProtoFake & \KFTruthFitFake \\
\bottomrule
\end{tabular}
\caption{Aggregate pre-fit and post-fit performance metrics on the same \DetailedPUEvents{} test events under loose DM and the technical particle selection. Bold marks the highest efficiency and the lowest duplicate and fake rates of the ML models in each column.}
\label{tab:kf_fitting_effects}
\end{table}

\begin{figure}[tbp]
\centering
\includegraphics[width=.88\textwidth]{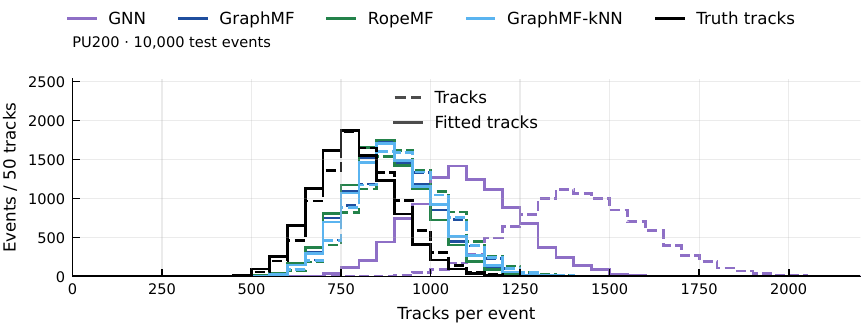}
\caption{Selected tracks per event before fitting (dashed) and after fitting and selection (solid), on the \DetailedPUEvents{} PU200 test events.}
\label{fig:kf_performance}
\end{figure}

\Cref{tab:kf_fitting_effects} compares the efficiency, duplicate rate and fake rate before and after fitting and selection at loose DM. After the fit, the efficiency of the truth tracks is 2.6 percentage points lower. This is expected, as a small fraction of the tracks undergo larger non-Gaussian material effects (large-angle scattering, radiative energy loss), and thus cannot be fitted successfully under the assumption of Gaussian material effects. For the ML models the loss is between 1.6 and 6.4 percentage points. The largest loss is that of VanillaMF. GraphMF-kNN has the highest efficiency after the fit, \KFDynKnnFitEfficiency\%, against \KFGNNFitEfficiency\% for the GNN and \KFTruthFitEfficiency\% for the truth tracks. Before the fit, the GNN has the highest loose-DM efficiency. After the fit, the ML pipelines have the same order in efficiency as in the tight-DM efficiency before the fit (\cref{tab:selection_metrics}). In exchange, the fake rate drops for all pipelines. \Cref{fig:kf_performance} shows the number of selected tracks per event before and after fitting. The large drop for the GNN pipeline shows that many of its tracks fail the fit or the selection after it.

\begin{figure}[tbp]
\centering
\includegraphics[width=\textwidth]{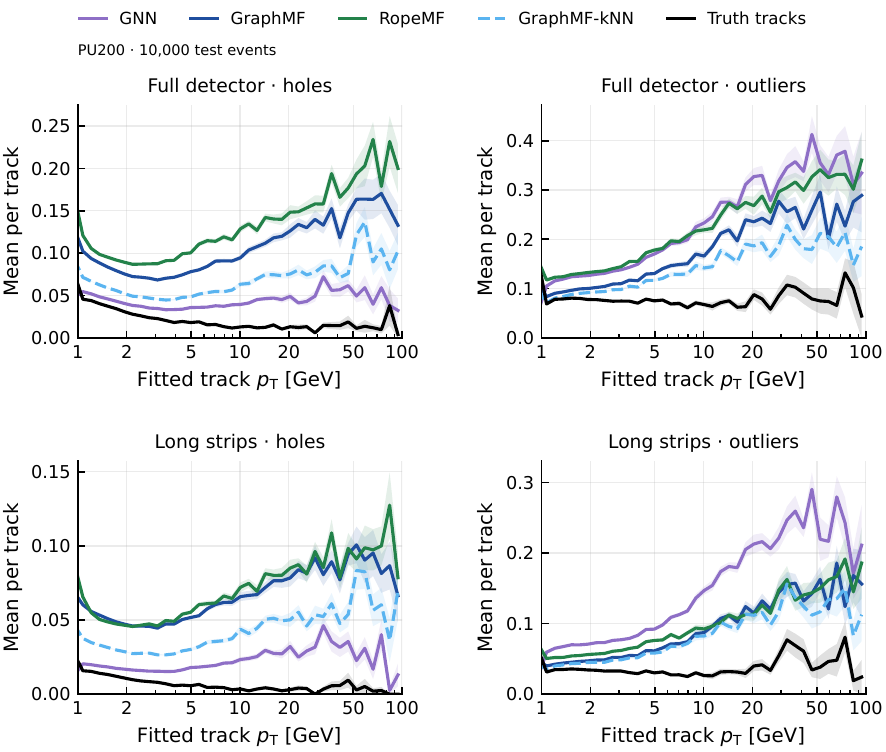}
\caption{Mean holes (left) and outliers (right) per fitted track versus fitted transverse momentum before either veto, on the \DetailedPUEvents{} test events. The upper row counts holes and outliers in the full detector. The lower row counts those in the long strips for the same tracks. Shading shows one standard error from a jackknife over paired event groups.}
\label{fig:kf_quality_profiles}
\end{figure}

\Cref{fig:kf_quality_profiles} compares the mean numbers of outliers and holes with those of the truth tracks versus fitted \pT, separately for the full detector and the long strips. The truth tracks also have a small number of holes and outliers. This is expected, as the fit may pass, e.g., module edges of unrelated modules, and particles can undergo non-Gaussian material effects, so the fit rejects some of their hits. All ML pipelines have more outliers and holes, more so as the fitted \pT{} rises, and in the long-strip part of the detector. The GNN pipeline tends to have more outliers, while the MaskFormers generally have more holes. A possible reason is that the graph segmentation of the GNN keeps chains of hits connected by the graph, while a MaskFormer mask can leave out hits between two kept hits, which gives a hole.

\begin{figure}[tbp]
\centering
\includegraphics[width=\textwidth]{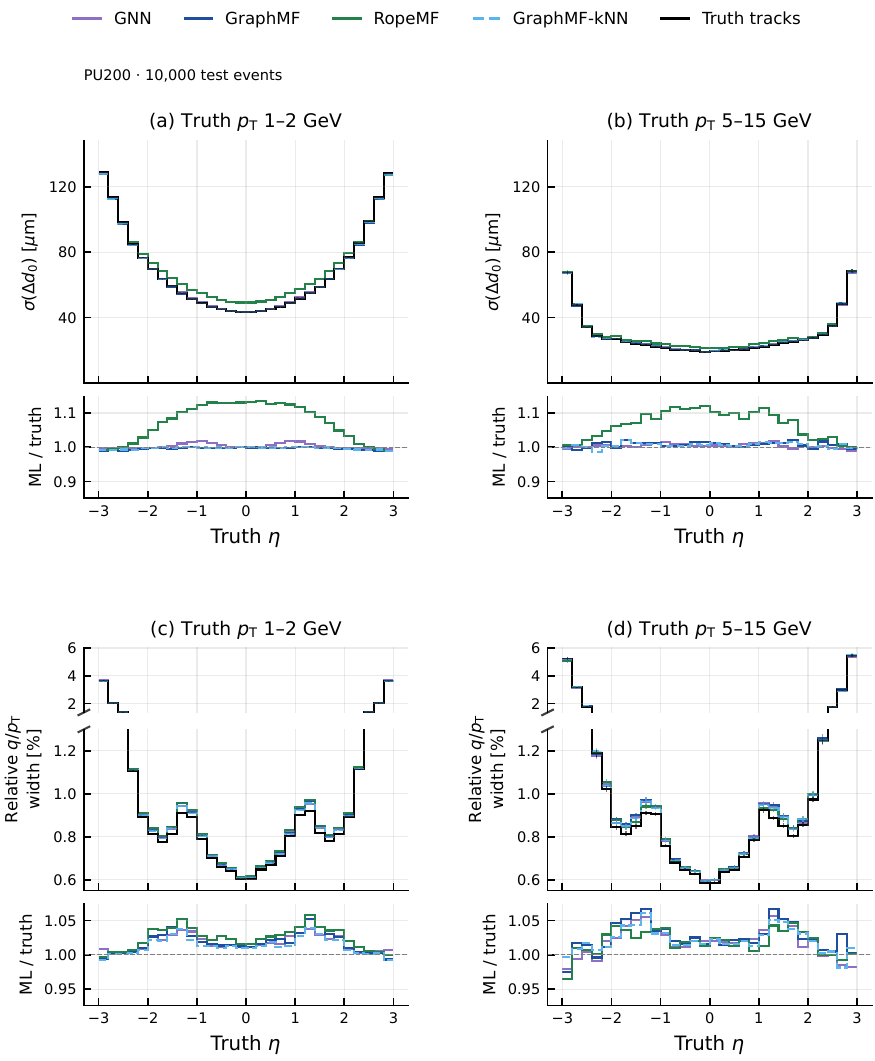}
\caption{Gaussian core widths of the transverse impact-parameter residual (top) and relative inverse-transverse-momentum residual (bottom) versus truth pseudorapidity, for truth particles from \KFLowPtMinGeV{} to \KFLowPtMaxGeV~GeV (left) and from \KFHighPtMinGeV{} to \KFHighPtMaxGeV~GeV (right) in $\pT$.  The broken momentum-width axes omit 1.30--1.36\%. Resolutions use selected fitted tracks matched by loose DM to technical truth particles. Lower panels divide each ML width by the truth-track width.}
\label{fig:kf_resolution_profiles}
\end{figure}

The Gaussian core fits are clipped at $\pm \KFCoreNSigma\sigma$ after each iteration, in two ranges of truth \pT{} so
that the many low-\pT{} tracks do not dominate. The GNN, GraphMF and GraphMF-kNN have resolutions similar to those of
the truth tracks, while RopeMF and VanillaMF have a worse resolution in the transverse and longitudinal impact parameters $d_0$ and $z_0$
(all six parameters in \cref{tab:kf_resolutions}; $d_0$ against $\eta$ in \cref{fig:kf_resolution_profiles}). Every ML pipeline has a slightly
worse \pT{} resolution, which may be related to the larger number of holes and outliers, especially in the long-strip
detector (\cref{fig:kf_quality_profiles}).

\subsection{Compute performance}
\label{sec:compute}

\begin{figure}[H]
\centering
\includegraphics[width=.92\linewidth]{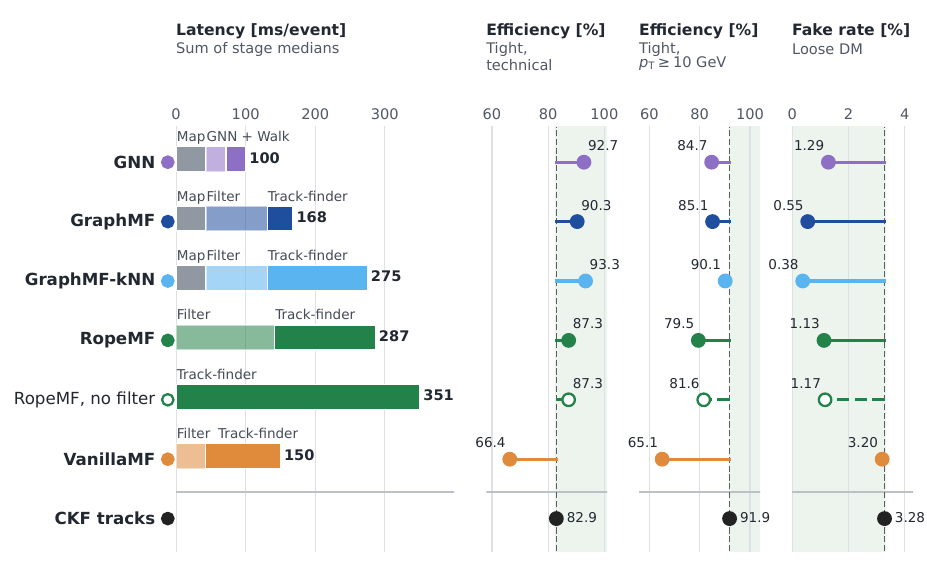}
\caption{Latency and tracking performance at a pileup of 200. Each bar is the summed median latency of the
pipeline components on one H100 GPU (Table~\ref{tab:refresh_compute}); the grey bar is the module-map graph
construction. Hollow marker and dashed stem: RopeMF without a hit filter. Right panels: technical tight
efficiency, tight efficiency for particles with $\pT\geq10$~GeV, and loose fake rate, each against the CKF tracks
(dashed line; shading marks better values).}
\label{fig:compute_headline}
\end{figure}

\Cref{fig:compute_headline} compares the latency of each pipeline without a track fit on one H100 GPU with its tracking performance. We apply model compilation and mixed precision equally on all networks. The software versions, the timed stages and the latencies on two other GPUs are in \ref{app:compute}.

The GNN pipeline has the lowest latency, at about 100~ms per event, and the MaskFormers with a hit filter take 150 to 290~ms
(\cref{fig:compute_headline}, \ref{app:latency}). GraphMF and GraphMF-kNN differ only in the track-finder. The dynamic kNN attention adds about
107~ms per event, for a tight efficiency that is 3.0 percentage points higher. Without a hit filter, RopeMF takes
351~ms.

The GNN and GraphMF-kNN are the two most efficient pipelines, and the choice between them is a trade-off. GraphMF-kNN has a tight efficiency that is 0.6 percentage points higher, and 4.0 points higher from \HighptPtMin{} to 100~GeV. Its fake rate is less than a third of that of the GNN. The GNN pipeline is about 2.7 times faster, and its duplicate rate is far lower (\cref{tab:selection_metrics}).

These timings compare our implementations. The graph attention of GraphMF uses compiled gather and scatter operations
on the explicit edges instead of a dedicated attention kernel, so a specialised kernel could reduce its inference time. How
far each pipeline can be optimised, and how they compare to classical tracking on GPUs (e.g.,
traccc~\citep{traccc2025}) and on CPUs with ACTS, remain to be studied.

\FloatBarrier

\section{Conclusions}
\label{sec:conclusion}

We compare ML track-finders with published CKF tracks on ColliderML \ttbar{} events at a pileup of 200, with the same ACTS evaluation for every pipeline. On conventional tracks and without cluster shape information, the best ML track-finders are now more efficient than the CKF tracks overall, but not yet at high \pT{}. At tight double matching, the technical efficiency is \DetailedDynKnnTightEfficiency{}\% for GraphMF-kNN and \DetailedAcornTightEfficiency{}\% for the GNN, against 82.92\% for the CKF tracks. At high \pT{} (\HighptPtMin{} to 100~GeV), it is \HighptEdgeKnnHighPt{}\% and \HighptGnnHighPt{}\% vs. \HighptCkfHighPt{}\% respectively. Cluster features, which are not in the public release, bring GraphMF-kNN much closer to the CKF tracks at high \pT{}. After a Kalman fit of the tracks, the ML pipelines have the same relative ordering in efficiency as at tight matching before the fit.

The GNN pipeline carries over to ColliderML almost as published: we apply the module map to the strip centres, add cuts to it and select the thresholds of the track building. Its high efficiency is in line with its published results on the simulation of the ATLAS tracking detector for the HL-LHC~\citep{gnn4itkPhysics2024}. The published MaskFormer carries over less well: VanillaMF has a low tight efficiency within our training budget, even with a wider attention window. At a pileup of 200, the most efficient MaskFormers use the module-map graph of the GNN pipeline.

Our study of \AblConfigurations{} configurations at a pileup of 0 shows that several blocks are essential, such as the relative edge geometry in graph attention and the masked decoder cross-attention, and that few additions give a significant gain. The largest gain comes from joining the module-map graph with dynamic kNN attention, which combines a physics prior with a small learned attention neighbourhood. The gain carries over to a pileup of 200.

At a pileup of 0, GraphMF is more efficient than RopeMF. At a pileup of 200, behind the GraphMF hit filter, RopeMF is more efficient. A screen at a pileup of 0 is a useful tool for exploring ML tracking configurations, though it does not guarantee an equivalent relative ordering at a pileup of 200. The ML pipelines take 0.10 to 0.35~s per event on one H100 GPU without a track fit, and the GNN is the fastest. We note that it is likely the beneficiary of the most compute optimisation effort~\citep{lazar2023}.

In this paper, we evaluate only particles from the collision points. On these particles, the ML pipelines are still less efficient than the CKF tracks at high \pT{} and at large $|z_0|$, and we are yet to isolate how far cluster information and more training data remove these differences. Future work will include training and evaluating these models on unconventional tracks. For the pipelines with the module-map graph, this may require a module map that also contains such tracks, while graph-free pipelines such as RopeMF do not use a module map. Without a hit filter, RopeMF is a pipeline of a single model with the efficiency of its two-step pipeline, and we leave its further study to future work. The released code, models and evaluation are a common starting point for this work. We welcome community contributions and improved model implementations in this challenging reconstruction environment.

\section*{Acknowledgement}

We thank Andreas Salzburger for early discussions.
This work has been partially funded by the Eric \& Wendy Schmidt Fund for Strategic Innovation through the CERN Next Generation Triggers project under grant agreement number SIF-2023-004. This research used resources of the National Energy Research Scientific Computing Center (NERSC), a DOE Office of Science User Facility supported by the Office of Science of the U.S. Department of Energy under Contract No.~DE-AC02-05CH11231 using NERSC awards HEP-ERCAP0036579 and HEP-ERCAP0037609. DM was supported by the Danish
Data Science Academy, which is funded by the Novo Nordisk Foundation (NNF21SA0069429). OpenAI and Anthropic models were used to produce code and edit the text of this work.

\section*{Code and data availability}

\noindent The code and the scripts that reproduce every result of this paper are in a public
repository at \url{https://github.com/OpenDataDetector/Track-And-Field-Public}~\citep{trackAndField34a05ef}.
The trained models (the GNN, the hit filters and the MaskFormer track-finders) and the module maps are on
Zenodo~\citep{trackAndFieldZenodo2026}. The MaskFormer track-finders are built on
hepattn~\citep{hepattn7cfdeeb}. The GNN pipeline is built on Acorn~\citep{acorn7e10a43,acorn48b703b} and on
ModuleMapGraph~\citep{moduleMapGraph20ef7e1}, through PyMMG~\citep{pymmg9ae3a7a}. All events are taken or
subsampled from ColliderML Release~1~\citep{colliderml2025} (\cref{sec:dataset}).

\FloatBarrier
\clearpage

\appendix
\crefalias{section}{appendix}\crefalias{subsection}{appendix}\crefformat{appendix}{#2#1#3}\Crefformat{appendix}{#2#1#3}
\addtocontents{toc}{\protect\setcounter{tocdepth}{1}}
\addtocontents{toc}{\protect\setlength{\protect\contentsnumberwidth}{7em}\protect\setlength{\protect\subcontentsnumberwidth}{6em}}
\clearpage
\section*{Appendices}
\noindent
These appendices give the high-\pT{} extensions (\ref{app:highpt}), the details of the GNN and
MaskFormer pipelines (\ref{app:baseline_details}), the PU0 ablations and emulations (\ref{app:ablation}), the PU200
training recipe and calibration (\ref{app:pu200_training}), the hit filters (\ref{app:hit_filters}), further details of PU200
results (\ref{app:technical}), and more thorough compute and training cost (\ref{app:compute}).

\section{\texorpdfstring{Extensions for high-\pT tracking}{Extensions for high-pT tracking}}
\label{app:highpt}

\begin{figure}[tbp]
\centering
\includegraphics[width=\linewidth,height=0.6\textheight,keepaspectratio]{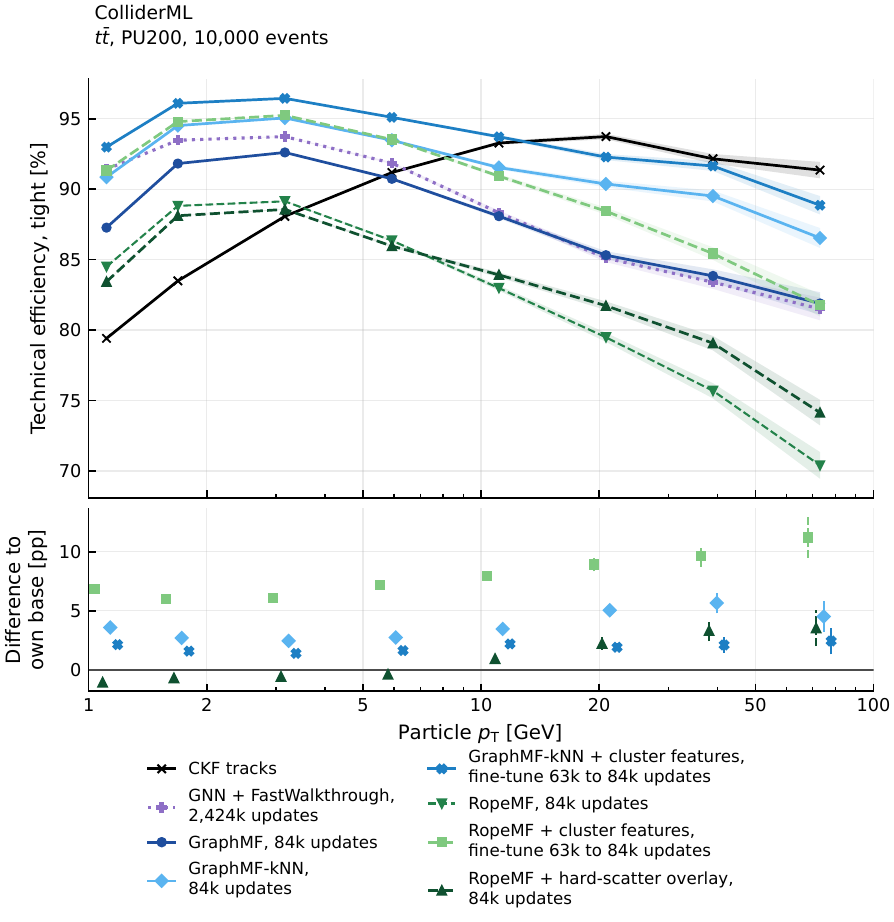}
\caption{Technical tight efficiency against truth \pT{} on \HighptEvents{} events at a pileup of 200, with
binomial bands. Bottom: each model minus its base, averaged over \HighptGroups{} groups of test events, with 95\% intervals over the groups.
The base is RopeMF for the RopeMF variants (dashed), GraphMF for GraphMF-kNN, and GraphMF-kNN for
GraphMF-kNN + cluster features, all at \PUTwoHundredFinalStep{} updates.}
\label{fig:highpt_eff_pt}
\end{figure}

At a pileup of 200 and tight DM, the CKF tracks are more efficient than every ML model at high \pT{} (\HighptPtMin{} to 100~GeV)
(\cref{tab:highpt_technical}). In this appendix, we test two extensions aimed at this gap: cluster features in the
hit inputs (\ref{app:highpt_cluster}), and training events with more high-\pT{} hard-scatter particles
(\ref{app:highpt_overlay}). \Cref{fig:highpt_eff_pt} shows both, with the PU200 models of \cref{sec:pu200} and the CKF tracks for
reference. We evaluate track finding before fitting, allowing shared hits (Sec.~\ref{sec:evaluation}), on the \HighptEvents{}
test events. 

\subsection{Cluster features}
\label{app:highpt_cluster}

The CKF tracks are built with hit uncertainties calibrated for each cluster size (\cref{sec:ckf}), while the inputs of
our models are hit positions only. The public ColliderML release has no cluster shapes, so we take them from a re-run of
the ColliderML digitisation, with its hits matched to the released hits by position\footnote{We plan to release these features.}. We use 15 per-hit features: the
cluster sizes and cell count, the measurement uncertainties and the orientation of the local measurement frame. They
enter the input embedding of each hit through a network with one hidden layer of 64 units, whose output layer is initialised to zero. We
fine-tune RopeMF and GraphMF-kNN with these features from update \PUTwoHundredBranchStep{} to
\PUTwoHundredFinalStep{}, on the same events in the same order as their base runs.

The cluster features raise the tight efficiency of both models, and bring GraphMF-kNN close to the CKF tracks at high
\pT{}. For RopeMF, the tight efficiency rises from \HighptFlexTechTight\% to \HighptFlexClusterTechTight\%. At high \pT{} (\HighptPtMin{} to 100~GeV), it rises from
\HighptFlexHighPt\% to \HighptFlexClusterHighPt\%, and the gain is positive in every \pT{} bin
(\cref{fig:highpt_eff_pt}). The loose fake rate falls from \HighptFlexVLFake\% to \HighptFlexClusterVLFake\%. On
GraphMF-kNN, the features add \HighptKnnClusterOverKnnAllSize{} percentage points on all particles. At high \pT{}, its tight efficiency rises from
\HighptEdgeKnnHighPt\% to \HighptEdgeKnnClusterHighPt\%, against \HighptCkfHighPt\% for the CKF tracks. The digitisation of this dataset never
merges clusters of different particles, so the cluster shapes are cleaner than in a real detector, and the gain there
may be smaller.

\subsection{\texorpdfstring{Training on events with more high-\pT hard-scatter particles}{Training on events with more high-pT hard-scatter particles}}
\label{app:highpt_overlay}

High-\pT{} particles are rare in the training events, so the loss contains few of them. To test whether this limits the high-\pT{} efficiency, we train RopeMF on modified PU200 events. In each event, we remove the hard-scatter vertex with its particles and hits, and insert one hard scatter from a \ttbar{} event simulated without pileup (a \emph{donor}). From 919{,}000 such events, the donors are the 280{,}000 with the most technical target particles above 10~GeV, each used once. The pileup of each of the 80{,}000 training events is reused with three or four donors, which gives 280{,}000 \emph{overlay events}. A donor has on average 8.2 target particles above 10~GeV, against 4.5 in the original hard scatters.

The hit filter, the recipe and the learning-rate schedule are those of RopeMF, with \PUTwoHundredFinalStep{}
updates. Validation and evaluation use the regular events. We use RopeMF because GraphMF would need a
module-map graph for each of the 280{,}000 overlay events.

Training on the overlay events gives RopeMF a small gain at high \pT{} and a small loss on all particles. At high \pT{} (\HighptPtMin{} to 100~GeV), the tight efficiency is \HighptFlexOverlayHighPt\%, against
\HighptFlexHighPt\% without them. The gain is \HighptOverlayGainHighPtSize{} percentage points. On all particles, the tight efficiency is
\HighptFlexOverlayTechTight\%, against \HighptFlexTechTight\%. It is \HighptOverlayGainAllSize{} percentage points
lower, with the largest drop in the lowest \pT{} bin. In the same number
of updates, each regular training event is seen about 4.2 times, and each overlay event about 1.2 times.

\section{Model and pipeline details}
\label{app:baseline_details}

In this appendix, we specify the GNN pipeline (module-map graph, training and track builders), the MaskFormer
backbone and the encoder blocks of the MaskFormer variants.

\subsection{GNN graph construction and training}
\label{app:gnn}

\begin{figure}[tbp]
\centering
\includegraphics[width=0.49\textwidth]{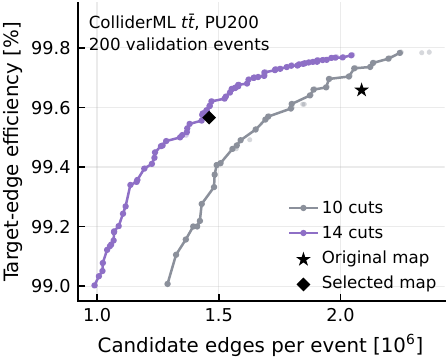}\hfill
\includegraphics[width=0.49\textwidth]{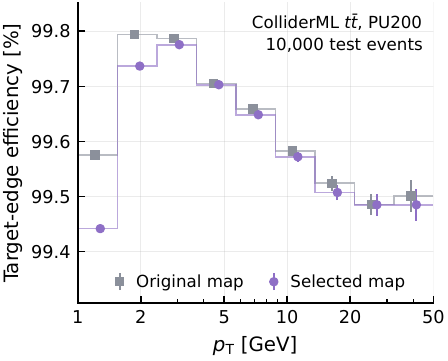}
\caption{ Left: target-edge efficiency against the mean number of candidate edges per event on 200
validation events, with the Pareto frontiers of the original and extended cut sets before cleaning. The cut windows of
the selected map were chosen on these validation events. The black markers are the original four-standard-deviation map
and the selected map after cleaning. Right: target-edge efficiency against \pT{} for these two maps on the
\DetailedPUEvents{} test events, with binomial standard errors. On the test events, the selected map has 1.49 million
edges per event, against 2.12 million for the original map. Its target-edge efficiency is 99.56\%, against 99.66\%.}
\label{fig:module_maps}
\end{figure}

In strip detectors, the ATLAS method uses three-dimensional space points combined from pairs of strip measurements with a direction hypothesis~\citep{gnn4itkComputing2024}. ColliderML provides strip-centre coordinates but no corresponding strip space points, so we apply the module map directly to the strip centres. To reduce the number of candidate edges, we extend the ten original geometric cuts with four triplet cuts (\cref{tab:module_map_cuts}) and adapt the graph-building software \emph{ModuleMapGraph}~\citep{moduleMapGraph} to read ColliderML data and apply these cuts~\citep{moduleMapGraph20ef7e1}. We tune the window multiplier separately for each cut type and test whether to pool the cut statistics across module triplets related by rotation or reflection (\cref{fig:module_maps}).

\begin{table}[tbp]
\centering
\small
\renewcommand{\arraystretch}{1.35}
\begin{minipage}[t]{0.48\textwidth}
\vspace{0pt}
\begin{tabularx}{\linewidth}{@{}lX@{}}
\toprule
\multicolumn{2}{@{}l}{Original cuts} \\
\midrule
$z_{0,ij}$ & $z_i-r_i\,\Delta z_{ij}/\Delta r_{ij}$ \\
$\Delta\phi_{ij}$ & $\operatorname{wrap}(\phi_j-\phi_i)$ \\
$\phi'_{ij}$ & $\Delta\phi_{ij}/\Delta r_{ij}$ \\
$\Delta\eta_{ij}$ & $\eta_j-\eta_i$ \\
$\Delta(y')$ & $\Delta y_{12}/\Delta x_{12}-\Delta y_{23}/\Delta x_{23}$ \\
$\Delta(z')$ & $\Delta z_{12}/\Delta r_{12}-\Delta z_{23}/\Delta r_{23}$ \\
\bottomrule
\end{tabularx}
\end{minipage}\hfill
\begin{minipage}[t]{0.48\textwidth}
\vspace{0pt}
\begin{tabularx}{\linewidth}{@{}lX@{}}
\toprule
\multicolumn{2}{@{}l}{Additional triplet cuts} \\
\midrule
$d_0^{\mathrm{circ}}$ & $\operatorname{sgn}(\kappa_{123})(R_{123}-|\mathbf{c}_{123}|)$ \\
$\kappa_{123}$ & $2[(\mathbf{q}_2-\mathbf{q}_1)\times(\mathbf{q}_3-\mathbf{q}_1)]/(\ell_{12}\ell_{23}\ell_{13})$ \\
$\Delta\kappa_0$ & $\kappa_{012}-\kappa_{023}$ \\
$\delta z$ & $z_2-z_1-s_{12}(z_3-z_1)/(s_{12}+s_{23})$ \\
\bottomrule
\end{tabularx}
\end{minipage}
\unskip
\caption{ Original and additional module-map cuts. Indices $1,2,3$ label the three ordered points of a triplet, and $0$ denotes the origin. The pair quantities apply to $ij\in\{12,23\}$. Here $\mathbf{q}_i=(x_i,y_i)$ is the transverse hit position and $\ell_{ij}=|\mathbf{q}_j-\mathbf{q}_i|$ is the transverse chord length between hits $i$ and $j$. The quantities $\kappa_{123}$, $R_{123}$ and $\mathbf{c}_{123}$ denote the signed curvature, radius and centre of the circle through points $1,2,3$ in the transverse plane; $s_{ij}$ denotes the corresponding transverse arc length between points $i$ and $j$.}
\label{tab:module_map_cuts}
\end{table}

The selected module map is configured as follows: a window multiplier of \MapCutZZeroTwelveWidth{} is used for all cuts except $d_0^{\mathrm{circ}}$ and $\Delta\kappa_0$, for which \MapCutCircleDZeroWidth{} is used. Each window is clipped to the observed extrema, and identical settings are used for both adjacent hit pairs. Local statistics are used for $\Delta\phi$ and the four additional cuts. For the remaining original cuts, statistics are pooled across symmetry-related module triplets\footnote{For $\Delta(y')$, pooling is restricted to half-turn and reflection symmetries because a general rotation about the beam axis changes the Cartesian slopes $\Delta y/\Delta x$.}, with sign changes applied where required. After the local window is clipped to the observed extrema, pooling may widen each side by at most one local standard deviation, and may tighten it without restriction. After the cut windows are set, the selected map is cleaned by removing module triplets that occurred at most once in the training sample or for which any of the ten original cut quantities had zero observed range. Both criteria use the original, unpooled training statistics.
We compare maps by their target-edge efficiency: the fraction of consecutive hit pairs of target particles
that are edges of the graph. Here, the target particles are primary particles other than electrons and positrons,
with at least three hits, $\pT\geq1$~GeV, $|\eta|\leq3$, a production radius of at most 260~mm, $|d_0|\leq2$~mm and
$|z_0|\leq150$~mm, as in the tuning of the map.

We train the Interaction Network of \cref{sec:acorn} on graphs built with the selected
module map, using \AcornTrainEvents{} events and one graph per update. The weighted binary cross-entropy assigns
weight~1 to true edges (consecutive hits of one particle) from selected particles, 0.1 to false edges and zero to all
other true edges. For training, we select the target particles above without the $d_0$ and $z_0$ requirements. We use AdamW with weight decay 0.01. The learning rate
warms up to $\AcornPeakLR$ over the first \AcornWarmupUpdates{} updates. It then decreases by \AcornDecayPercent\% at
every multiple of \AcornDecayInterval{} updates, and is $\AcornCheckpointLR$ at the evaluated checkpoint. We evaluate
the checkpoint at \AcornTrainSteps{} updates, which had the lowest validation loss. The GNN is trained on one
GPU.

\subsection{Track building from scored graphs}
\label{app:gnn-track-builders}
We apply three track builders to the same GNN edge scores on the same
\DetailedPUEvents{} PU200 test events. FastWalkthrough uses thresholds of 0.075, 0.2 and 0.6 for
component building and the minimum and add thresholds of its walk~\citep{gnn4itkComputing2024}, respectively.
CC joins hits connected by edges passing a score
threshold of 0.8. CC\&JR uses 0.8 for the edge-score and the junction thresholds, and a
minimum track length of seven hits.

At these thresholds and before fitting, FastWalkthrough has the highest tight physics efficiency, over all \pT{}
and at high \pT{} (\cref{tab:gnn-track-builders}), and CC\&JR and pure CC have a lower loose fake rate.

\begin{table}[tbp]
\centering
\resizebox{\linewidth}{!}{\begin{tabular}{lrrrrr}
\toprule
 & \multicolumn{3}{c}{Loose DM [\%]} & \multicolumn{2}{c}{Tight DM efficiency [\%]} \\
\cmidrule(lr){2-4}\cmidrule(lr){5-6}
Track builder & Efficiency & Fake rate & Duplicate rate & All \pT & High \pT \\
\midrule
FastWalkthrough & 91.19 & 1.29 & 0.02 & 84.46 & 81.01 \\
CC\&JR & 90.58 & 0.76 & 0.03 & 83.57 & 78.57 \\
Pure CC & 90.41 & 0.76 & 0.02 & 83.97 & 77.17 \\
\bottomrule
\end{tabular}
\unskip}
\caption{GNN track builders at \AcornTrainSteps{} updates, before fitting, on the \DetailedPUEvents{} test events. Efficiency is
measured on physics targets, over all \pT{} and at high \pT{} (\HighptPtMin{} to 100~GeV). The fake rate uses all selected tracks (\cref{sec:evaluation}). Binomial errors are below 0.2 percentage
points in the last column and below 0.05 in the others.}
\label{tab:gnn-track-builders}
\end{table}

\subsection{MaskFormer architecture}
\label{app:maskformer}

In the two MaskFormer backbones of Refs.~\citep{vanstroud2024,duckett2026}, an input network embeds the
input hits with an absolute position encoding of \RefPosFields. The encoder is a stack of
\RefEncLayers{} transformer layers of width \RefDim. In VanillaMF, each hit attends only to a window of the hits
closest to it in $\phi$ order, wrapped at $\phi=\pm\pi$: 2{,}048 hits at a pileup of 200, and \RefWindow{} at PU0. Since the window has a fixed number of hits, it covers
a smaller range in $\phi$ at higher pileup. The published window of \RefWindow{} hits contains about
\ReachPublishedNarrowPercent\% of the other hits of the same particle at a pileup of 200, against
\ReachPublishedWidePercent\% for 2{,}048 hits, as the mean over development events behind the VanillaMF filter.

The decoder has \RefDecLayers{} layers. In each layer, the queries first attend to the hits through masked
cross-attention, in which a query attends only to the hits of its mask predicted by the previous layer
\citep{mask2former2022}, and then to each other through self-attention. The hit embeddings are in turn updated by
cross-attention to the queries. The loss of \cref{sec:maskformer} is applied after every decoder layer, each with its
own matching. The two backbones differ in the queries. In Ref.~\citep{vanstroud2024} they are learned parameters, as
in \cref{sec:maskformer}. In the dynamic-query model of Ref.~\citep{duckett2026}, they are initialised per event from
the hits, with two added losses, one on this initialisation and one on a predicted mask quality.

\subsection{Building blocks of the MaskFormer variants}
\label{app:blocks}
\label{sec:ablation}

VanillaMF, RopeMF, GraphMF and GraphMF-kNN share the backbone of \ref{app:maskformer}, with learned (that is, not dynamic) queries, and
differ only in the encoder attention (\cref{tab:encoder_variants}).

\begin{table}[tbp]
\centering
\small
\begin{tabularx}{\textwidth}{@{}lXX@{}}
\toprule
Variant & Each hit attends to & Relative position \\
\midrule
VanillaMF & the 2{,}048 hits closest in $\phi$ at a pileup of 200, and the \RefWindow{} closest at PU0 and in the published model & none \\
RopeMF & the hits with $|\Delta\phi|<\BoxDphi$ and $|\Delta\eta|<\BoxDeta$ & rotary encoding of $(\phi,\eta)$ \\
GraphMF & its neighbours in the module-map graph and itself & edge state from the relative geometry \\
GraphMF-kNN & as GraphMF, and its 16 nearest neighbours in the hidden state & as GraphMF \\
\bottomrule
\end{tabularx}
\caption{Encoder attention of the MaskFormer variants. The decoder, the losses and the hit inputs are the
same for all of them.}
\label{tab:encoder_variants}
\end{table}

\paragraph{Box attention.} We implement the RopeMF box of \cref{tab:encoder_variants} as block-sparse attention with FlexAttention
\citep{flexattention2024}, with no tensor stored per hit pair.

\paragraph{Edge-aware encoder.} GraphMF attends along the edges of the module-map graph, in both directions and with
self loops. Each edge carries a state of dimension \EdgeDim. In each layer the state is rebuilt from the two hit
embeddings and the relative geometry of the hits ($\Delta r$, $\Delta z$, $\sin\Delta\phi$, $1-\cos\Delta\phi$,
$\Delta\eta$). A linear map of the edge state is added to the attention score as a bias per head, and another to
the value of each message.

In each layer, let $h_i$ be the embedding of hit $i$ at the input of the layer, $\mathcal{N}(i)$ the hits
connected to $i$ (including $i$ itself), and $g_{ij}$ the five relative-geometry features of the edge from $j$ to
$i$, with $\Delta r$ in units of 1\,m and $\Delta z$ in units of 3\,m. The edge state is
\begin{align}
\tilde e_{ij} &= W_g\, g_{ij}, \\
e_{ij} &= \tilde e_{ij} + W_2\, \mathrm{SiLU}\big(W_1 \big[\mathrm{LN}(h_i), \mathrm{LN}(h_j),
\mathrm{LN}(\tilde e_{ij})\big] + b_1\big) + b_2,
\end{align}
where LN is a layer normalisation and $[\cdot]$ a concatenation. $W_g$ is initialised to zero. For head $m$, with
the query, key and value vectors $q^m_i$, $k^m_j$ and $v^m_j$ of dimension $d$ of the standard attention layer, the
attention weights and the output of hit $i$ are
\begin{align}
\alpha^m_{ij} &= \operatorname*{softmax}_{j\in\mathcal{N}(i)} \left( \frac{q^m_i\cdot k^m_j}{\sqrt{d}} +
\big(W_b\, e_{ij} + c_b\big)_m \right), \\
o_i &= W_o \Big[ \sum_{j\in\mathcal{N}(i)} \alpha^m_{ij} \big( v^m_j + (W_v\, e_{ij})_m \big) \Big]_{m=1,\dots,H} + b_o,
\end{align}
where $(\cdot)_m$ is the part of a vector that belongs to head $m$, and the outer brackets concatenate the $H$ heads.
Each layer has its own matrices, and the edge state is not carried from one layer to the next. The rest of the layer
(residual connections and feed-forward network) is that of the published encoder. We implement this attention with
gathers and scatter reductions over the explicit edges. From the third layer on, GraphMF-kNN adds the 16 nearest
neighbours in the hidden state to the graph neighbours, with a dense cosine-similarity search every two layers.

\begin{figure}[tbp]
\centering
\includegraphics[width=0.75\linewidth]{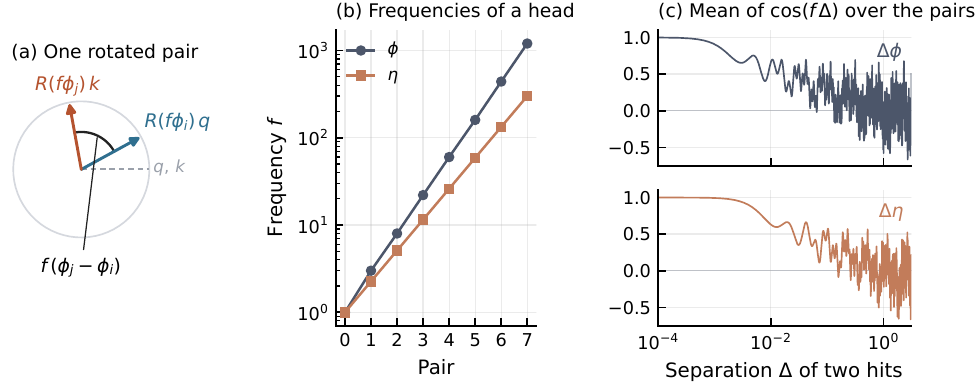}
\caption{Rotary position encoding on $(\phi,\eta)$ in RopeMF. (a) One pair of query and key dimensions,
rotated by $f\phi_i$ and $f\phi_j$, with the angle $f(\phi_j-\phi_i)$ between them. (b) The frequencies $f$ of the
\RopePairs{} pairs of a head, for $\phi$ and for $\eta$. (c) The mean of $\cos(f\Delta)$ over the pairs of each angle,
against the separation $\Delta$ of two hits.}
\label{fig:rope_diagram}
\end{figure}

\paragraph{Rotary position encoding.} In the RoPE~\citep{rope2021} of RopeMF, each pair
of query and key dimensions is rotated by an angle proportional to $\phi$ or $\eta$ of the hit (\cref{fig:rope_diagram}).
A head has \RopeHeadDim{} dimensions. \RopePhiPairs{} pairs are rotated by $f\phi$, with integer frequencies $f$ from
\RopePhiMin{} to \RopePhiMax{}, so the encoding is periodic in $\phi$. The other \RopeEtaPairs{} pairs are rotated by
$f\eta$, with $f$ from \RopeEtaMin{} to \RopeEtaMax{}. Values are not rotated, and RoPE has no learned parameters.

\par\vskip 0pt plus 0.2\textheight\penalty-250\vskip 0pt plus -0.2\textheight
\section{Ablations and emulations at a pileup of 0}
\label{app:ablation}

In this appendix, we give the protocol and the configurations of the PU0 ablation study (\cref{tab:ablation_final}),
and the scope and test results of the emulations of published track-finders (\cref{tab:emulation_scope,tab:litemu_final}).

\subsection{\texorpdfstring{Protocol and configurations}{Protocol and configurations}}
\label{app:ablation_protocol}

Each configuration differs from its default in a single change. The default is GraphMF at PU0 with the
shared recipe (\ref{app:recipe}), 60{,}000 updates and no hit filter. Configurations that change the RopeMF encoder,
and those repeated on RopeMF, are compared with RopeMF instead. Each configuration has \AblSeedsMin{} to
\AblSeedsMax{} seeds, chosen to resolve a difference of 1.5 percentage points. The seed standard deviation of the
defaults is \AblSeedSdGraphMF{} percentage points for GraphMF and \AblSeedSdRopeMF{} for RopeMF.

The primary endpoint is technical tight efficiency before the fit. Each configuration is compared with its
matched default on the same seeds, with seed and event errors combined, and with the Holm correction within each
family of \cref{tab:ablation_final}. The configuration without the rotary encoding is not in a Holm family. Three further registered variations (no matched focal loss, losses on the final decoder layer only, and Sinkhorn matching with the default cost) had failed or collapsed training runs. They are not shown, but they stay in their Holm families. The configuration list and the tests were fixed before the evaluation on the \AblTestEvents{} test events.
Every configuration is scored there once, at 60{,}000 updates and with object and mask thresholds of 0.3
and 0.5. Unless a configuration changes the decoding, each hit goes to at most one track at PU0: the track whose mask probability for the hit is largest.

In Fig.~\ref{fig:ablation_pareto}, each point is the mean over the seeds of its configuration.
These are \AblMoneyArmSeedsMin{} to \AblMoneyArmSeedsMax{} seeds per configuration and \AblMoneyEmuSeedsMin{} to
\AblMoneyEmuSeedsMax{} per emulation. The ellipses are computed in ($\log_{10}$ fake rate, efficiency) from a
bootstrap over seeds and test events. With three seeds or fewer, they are rough estimates.

\Cref{tab:ablation_configs} defines each configuration. Configurations listed under RopeMF in
\cref{tab:ablation_final} apply the same change to the RopeMF default, and rows written as $A - B$ are paired
differences between two configurations. The cluster features of the configurations marked $\dagger$ are not in the
public ColliderML release (\ref{app:highpt_cluster}). As such the main PU200 comparison omits them.

\begin{table}[tbp]
\centering
\scriptsize
\renewcommand{\arraystretch}{1.08}
\begin{tabularx}{\textwidth}{@{}>{\raggedright\arraybackslash}p{4.0cm}>{\raggedright\arraybackslash}X@{}}
\toprule
Configuration & Change from the matched default \\
\midrule
\multicolumn{2}{@{}l}{\textit{Default components}} \\
no relative edge geometry & the five relative-geometry inputs of the edge-aware encoder set to zero; graph and learned edge messages kept \\
no mask attention & decoder cross-attention without the mask from the previous layer \\
no hit update & the decoder does not update the hit embeddings \\
\midrule
\multicolumn{2}{@{}l}{\textit{Hit inputs}} \\
cluster size inputs$^\dagger$ & the hit features gain the cluster sizes \\
cluster size + meas.\ model$^\dagger$ & the cluster sizes, the measurement uncertainties and the local frame, without the charge \\
\midrule
\multicolumn{2}{@{}l}{\textit{Losses}} \\
\pT-weighted mask loss & the mask loss of each particle weighted by its \pT, as in the PU200 recipe \\
no Dice loss & the Dice loss removed from the loss and the matching cost \\
per-hit CE loss only & a per-hit cross-entropy over the queries and a noise slot in place of the Dice and focal losses, with its own matching cost \\
ignore non-target hits & hits of non-target particles count neither as positive nor as negative in the mask loss \\
\midrule
\multicolumn{2}{@{}l}{\textit{Matching}} \\
cost = loss & the matching cost equals the change of the default loss when a query is assigned to a target \\
Sinkhorn, scaled cost & entropic optimal transport in place of the Hungarian matching, with the cost of the default multiplied by the number of target particles \\
\midrule
\multicolumn{2}{@{}l}{\textit{Decoder and queries}} \\
denoising queries & training-only queries built from the true tracks, with 20\% of the hits dropped and 10\% swapped, and their own loss \\
4 decoder layers & four decoder layers instead of eight, initialised from the first four of the default \\
ownership decoding & at inference only, on the default checkpoints, each hit goes to the query with the largest mask probability, after a softmax over the queries and a noise slot \\
softmax + ownership & a cross-entropy loss with a learned noise logit, ownership decoding, and decoder cross-attention of each query to the hits it owns \\
\midrule
\multicolumn{2}{@{}l}{\textit{Auxiliary losses on a hit-embedding head}} \\
InfoNCE, pairwise hinge, object condensation (auxiliary) & the named loss \\
influencer loss & the loss of Ref.~\citep{influencer2024}, with its two repulsive terms weighted equally, one margin of 1.0 for both, and an average over the 256 nearest hits of other particles \\
\midrule
\multicolumn{2}{@{}l}{\textit{Encoder attention}} \\
graph + dynamic kNN attention & the graph mask joined with the 16 nearest neighbours in the hidden state, recomputed every two layers \\
dynamic kNN attention & the graph replaced by these neighbours, with the same edge geometry \\
attention to all hits & the GraphMF encoder attending to all hits, without the module-map graph or edge messages \\
per-head windows & RopeMF with attention windows of different sizes per head \\
no RoPE (box only) & the RopeMF default without the rotary $(\phi,\eta)$ encoding, with the box unchanged \\
window + dynamic kNN attention & the nearest neighbours joined with the RopeMF window \\
\midrule
\multicolumn{2}{@{}l}{\textit{Composite and recipe}} \\
cluster inputs + denoising$^\dagger$ & cluster size + meas.\ model combined with denoising queries \\
halved LR & a quarter of the published learning rate, half that of the default \\
same-seed rerun & the default trained a second time on the same seeds \\
\bottomrule
\end{tabularx}
\caption{The PU0 ablation configurations of \cref{tab:ablation_final}. $\dagger$: cluster-shape inputs that
are not in the public ColliderML release.}
\label{tab:ablation_configs}
\end{table}

\begin{table}[tbp]
\centering
\resizebox{0.97\linewidth}{!}{\begin{tabular}{@{}lrrrr@{}}
\toprule
Configuration & $\Delta$ tight, test [pp] & $\Delta$ perfect, test [pp] & $\Delta$ loose DM fake rate, test [pp] & Holm $p$ \\
\midrule
\multicolumn{5}{@{}l}{\textit{Default components}} \\
no relative edge geometry & $-34.74$ [$-35.58$, $-33.90$]\,$^\ast$ & $-35.42$ [$-36.18$, $-34.65$] & $+7.477$ & $<10^{-4}$ \\
no mask attention & $-12.62$ [$-14.15$, $-11.09$]\,$^\ast$ & $-20.79$ [$-22.73$, $-18.84$] & $+0.371$ & $<10^{-4}$ \\
no hit update & $-1.62$ [$-2.14$, $-1.10$]\,$^\ast$ & $-3.02$ [$-3.86$, $-2.18$] & $+0.051$ & 0.0002 \\
\midrule
\multicolumn{5}{@{}l}{\textit{Hit input features}} \\
cluster size inputs$^\dagger$ & $+1.35$ [$+0.79$, $+1.90$]\,$^\ast$ & $+7.76$ [$+6.81$, $+8.70$] & $-0.019$ & 0.0016 \\
\midrule
\multicolumn{5}{@{}l}{\textit{High-$p_\mathrm{T}$ weighting}} \\
$p_\mathrm{T}$-weighted mask loss & $-0.64$ [$-1.14$, $-0.13$]\,$^\ast$ & $-1.59$ [$-2.55$, $-0.64$] & $+0.057$ & 0.0230 \\
\midrule
\multicolumn{5}{@{}l}{\textit{Mask loss form}} \\
no Dice loss & $-3.21$ [$-3.84$, $-2.59$]\,$^\ast$ & $-6.99$ [$-8.01$, $-5.98$] & $+0.004$ & $<10^{-4}$ \\
per-hit CE loss only & $-7.39$ [$-8.14$, $-6.65$]\,$^\ast$ & $-13.39$ [$-14.54$, $-12.24$] & $+0.213$ & $<10^{-4}$ \\
\midrule
\multicolumn{5}{@{}l}{\textit{Training targets}} \\
ignore non-target hits & $-24.88$ [$-25.60$, $-24.16$]\,$^\ast$ & $-27.34$ [$-28.00$, $-26.67$] & $+2.656$ & $<10^{-4}$ \\
\midrule
\multicolumn{5}{@{}l}{\textit{Matching}} \\
cost = loss (Hungarian) & $+0.37$ [$+0.04$, $+0.70$] & $+0.69$ [$-0.07$, $+1.44$] & $-0.001$ & 0.0701 \\
Sinkhorn, scaled cost & $+0.60$ [$+0.15$, $+1.05$]\,$^\ast$ & $+1.38$ [$+0.66$, $+2.10$] & $-0.035$ & 0.0495 \\
\midrule
\multicolumn{5}{@{}l}{\textit{Decoder and queries}} \\
denoising queries & $+1.27$ [$+0.57$, $+1.97$]\,$^\ast$ & $+3.61$ [$+2.24$, $+4.98$] & $-0.034$ & 0.0036 \\
4 decoder layers & $-2.26$ [$-2.73$, $-1.79$]\,$^\ast$ & $-4.96$ [$-5.84$, $-4.07$] & $+0.057$ & $<10^{-4}$ \\
ownership decoding & $-0.44$ [$-0.52$, $-0.36$]\,$^\ast$ & $-0.33$ [$-0.40$, $-0.26$] & $-0.030$ & $<10^{-4}$ \\
\midrule
\multicolumn{5}{@{}l}{\textit{Encoder objectives}} \\
InfoNCE & $+0.37$ [$-0.32$, $+1.06$] & $+0.74$ [$-0.66$, $+2.14$] & $+0.009$ & 0.4997 \\
pairwise hinge & $+0.96$ [$+0.40$, $+1.51$]\,$^\ast$ & $+1.69$ [$+0.59$, $+2.79$] & $-0.045$ & 0.0187 \\
object condensation (auxiliary) & $-0.10$ [$-0.56$, $+0.37$] & $-0.23$ [$-1.43$, $+0.96$] & $+0.039$ & 0.6286 \\
influencer loss & $+0.37$ [$-0.02$, $+0.76$] & $+0.32$ [$-0.41$, $+1.06$] & $-0.012$ & 0.1810 \\
\midrule
\multicolumn{5}{@{}l}{\textit{Encoder attention (GraphMF)}} \\
graph + dynamic kNN attention & $+3.50$ [$+2.85$, $+4.14$]\,$^\ast$ & $+10.33$ [$+9.07$, $+11.58$] & $-0.100$ & $<10^{-4}$ \\
\midrule
\multicolumn{5}{@{}l}{\textit{Training recipe}} \\
halved LR (0.5$\times$ default) & $-1.25$ [$-1.71$, $-0.78$]\,$^\ast$ & $-2.57$ [$-3.40$, $-1.74$] & $+0.101$ & 0.0010 \\
\midrule
\multicolumn{5}{@{}l}{\textit{Bundles}} \\
cluster size + meas. model$^\dagger$ & $+1.23$ [$+0.58$, $+1.87$]\,$^\ast$ & $+7.49$ [$+6.26$, $+8.72$] & $-0.007$ & 0.0070 \\
softmax + ownership & $-0.26$ [$-0.84$, $+0.32$] & $-1.17$ [$-2.46$, $+0.12$] & $-0.042$ & 0.3109 \\
\midrule
\multicolumn{5}{@{}l}{\textit{Contrasts between configurations}} \\
softmax + ownership $-$ CE only & $+7.07$ [$+6.29$, $+7.85$]\,$^\ast$ & $+12.20$ [$+11.10$, $+13.31$] & $-0.255$ & $<10^{-4}$ \\
InfoNCE $-$ hinge & $-0.59$ [$-1.21$, $+0.03$] & $-0.95$ [$-2.23$, $+0.32$] & $+0.055$ & 0.0583 \\
\midrule
\multicolumn{5}{@{}l}{\textit{Two-block composite (contrasts)}} \\
cluster inputs + denoising $-$ cluster inputs$^\dagger$ & $+0.86$ [$+0.53$, $+1.19$]\,$^\ast$ & $+2.63$ [$+2.13$, $+3.13$] & $+0.003$ & 0.0013 \\
cluster inputs + denoising $-$ denoising$^\dagger$ & $+0.77$ [$+0.05$, $+1.49$]\,$^\ast$ & $+6.48$ [$+4.99$, $+7.98$] & $+0.031$ & 0.0393 \\
\midrule
\multicolumn{5}{@{}l}{\textit{No module-map graph (GraphMF encoder, against the GraphMF default)}} \\
attention to all hits & $-19.00$ [$-19.79$, $-18.21$]\,$^\ast$ & $-25.44$ [$-26.32$, $-24.55$] & $+0.738$ & $<10^{-4}$ \\
dynamic kNN attention & $-3.28$ [$-3.99$, $-2.58$]\,$^\ast$ & $-4.28$ [$-5.41$, $-3.15$] & $+0.026$ & $<10^{-4}$ \\
\midrule
\multicolumn{5}{@{}l}{\textit{No module-map graph (contrasts)}} \\
attention to all hits $-$ no relative edge geometry & $+15.70$ [$+14.75$, $+16.66$]\,$^\ast$ & $+9.94$ [$+9.43$, $+10.45$] & $-6.745$ & $<10^{-4}$ \\
dynamic kNN attention $-$ graph + dynamic kNN & $-6.70$ [$-7.41$, $-5.99$]\,$^\ast$ & $-14.42$ [$-15.11$, $-13.74$] & $+0.116$ & $<10^{-4}$ \\
\midrule
\multicolumn{5}{@{}l}{\textit{Window attention (RopeMF default)}} \\
per-head windows & $+0.73$ [$+0.23$, $+1.24$]\,$^\ast$ & $+1.47$ [$+0.57$, $+2.36$] & $-0.027$ & 0.0131 \\
no RoPE (box, no rotary encoding) & $-24.35$ [$-25.91$, $-22.79$] & $-28.74$ [$-30.51$, $-26.97$] & $+2.233$ & N/A \\
\midrule
\multicolumn{5}{@{}l}{\textit{Configurations on RopeMF (RopeMF default)}} \\
denoising queries & $+1.59$ [$+1.32$, $+1.87$]\,$^\ast$ & $+4.84$ [$+4.53$, $+5.16$] & $-0.018$ & 0.0001 \\
pairwise hinge & $+0.48$ [$+0.18$, $+0.78$]\,$^\ast$ & $+1.20$ [$+0.49$, $+1.90$] & $-0.017$ & 0.0272 \\
cost = loss (Hungarian) & $-0.19$ [$-0.62$, $+0.23$] & $-0.35$ [$-1.18$, $+0.48$] & $+0.001$ & 0.5999 \\
window + dynamic kNN attention & $-0.16$ [$-0.67$, $+0.35$] & $+0.30$ [$-0.66$, $+1.26$] & $+0.021$ & 0.5999 \\
\midrule
\multicolumn{5}{@{}l}{\textit{Descriptive (not in the protocol), against the GraphMF default}} \\
cluster inputs + denoising$^\dagger$ & $+2.09$ [$+1.68$, $+2.49$] & $+10.12$ [$+9.31$, $+10.94$] & $-0.004$ & \\
same-seed rerun & $+0.17$ [$-0.14$, $+0.48$] & $+0.42$ [$-0.19$, $+1.03$] & $-0.012$ & \\
\bottomrule
\end{tabular}
\unskip}
\caption{PU0 ablation configurations: difference to the matched default on the \AblTestEvents{} test
events, with unadjusted 95\% intervals. Perfect: double matching at 100\%. $\ast$: Holm $p$ below 0.05 within
the family. $\dagger$: cluster-shape inputs that are not in the public
ColliderML release. Configurations on RopeMF are compared with the RopeMF default, rows $A - B$ with $B$, and all others with the GraphMF
default. CE: cross-entropy. LR: learning rate. pp: percentage points.}
\label{tab:ablation_final}
\end{table}

\begin{figure}[tbp]
\centering
\includegraphics[width=\linewidth]{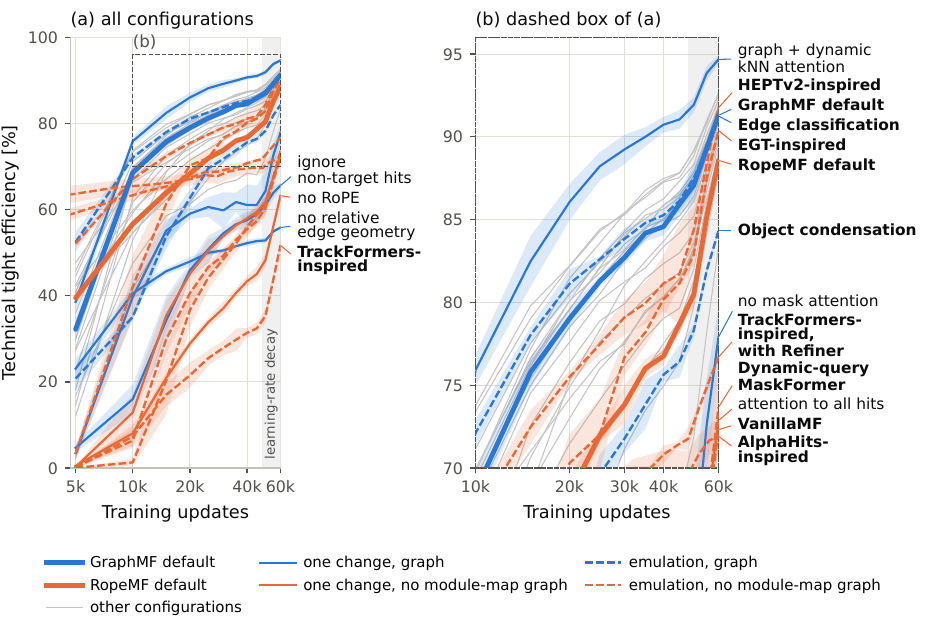}
\caption{Technical tight efficiency at PU0 during training, evaluated on 128 development events every
5{,}000 updates. Each line is the mean over the training runs of one configuration of
Fig.~\ref{fig:ablation_pareto}. Panel (a) shows all configurations and panel (b) the region inside the dashed box
of (a). Thick lines: the GraphMF and RopeMF defaults. Thin coloured lines: the labelled configurations with one change from the matched
default. Grey lines: the other configurations with one change. Dashed lines: emulations and published architectures. Blue: with the module-map graph; orange: without
it. Grey band: the updates over which the learning rate decays linearly to zero. The curves of the two models with the Refiner have one point every 4{,}000 updates. Bands: one standard deviation over seeds, for the labelled configurations.}
\label{fig:pu0_histories}
\end{figure}

Fig.~\ref{fig:pu0_histories} shows the tight efficiency of each configuration during training, on 128
development events. The order of the configurations is largely set early: the rank correlation between the
efficiencies at 10{,}000 and at 60{,}000 updates is \PuZeroHistoryRankTenK, and the graph + dynamic kNN configuration has the
highest efficiency from 10{,}000 updates on.

\subsection{\texorpdfstring{Emulations of published track-finders}{Emulations of published track-finders}}
\label{app:emulations}

\begin{figure}[tbp]
\centering
\includegraphics[width=\linewidth,height=0.86\textheight,keepaspectratio]{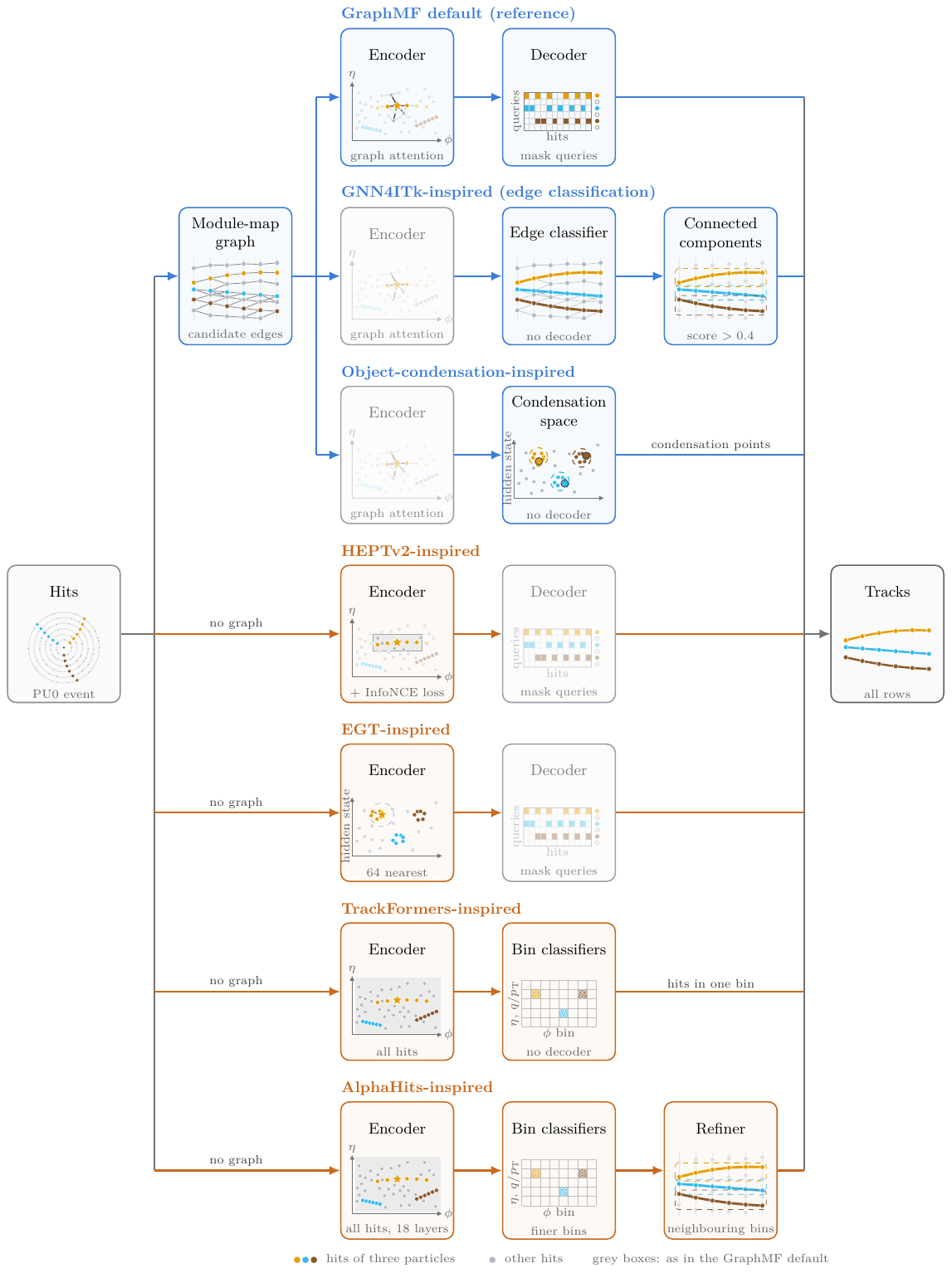}
\caption{ The emulations of published track-finders at PU0, drawn
as in Fig.~\ref{fig:pipelines_baselines}. The first row is the GraphMF default. Blue rows use the module-map graph and
orange rows do not. Grey stages are identical to those of the GraphMF default.}
\label{fig:pipelines_emulations}
\end{figure}

The emulations are inspired by published track-finders, and they are not reproductions of them. We rebuild
the main idea of each from our blocks and train it with our PU0 recipe. VanillaMF and the dynamic-query MaskFormer
are the exception: they use the published hepattn code, trained with our recipe. A
published model, tuned for this dataset, may perform considerably better or worse than its emulation, and we will strive to move where possible to published first-party implementations in future work. \Cref{fig:pipelines_emulations} shows the emulations, and \cref{tab:emulation_scope}
lists what each one captures and what it leaves out or changes.

We emulate five methods: the HEPTv2-inspired model after HEPTv2~\citep{miao2026}, the EGT-inspired model
after EGT~\citep{ou2026}, edge classification with connected components after
Exa.TrkX and GNN4ITk~\citep{exatrkx2021,gnn4itkPhysics2024}, object
condensation~\citep{condensation2020,lieret2023}, and the TrackFormers-inspired and AlphaHits-inspired models after TrackFormers and
AlphaHits~\citep{caron2025,caron2026}. Edge classification forms tracks from connected components of the edges with a
score above 0.4, without junction removal, and object condensation uses a 24-dimensional clustering
space. The row ``Condensation readout, auxiliary head'' of \cref{tab:litemu_final} reads tracks out of the auxiliary
object-condensation head of \cref{tab:ablation_configs}, in place of the decoder, on the
same checkpoints. In EggNet~\citep{eggnet2024}, the graph is rebuilt from the node embeddings at every iteration and tracks are
read out by clustering. These two parts correspond to the EGT-inspired emulation and to object condensation, so there
is no separate EggNet row.

Each emulation was tuned with a fixed effort: four configurations screened at 20{,}000 updates, three
learning rates at 60{,}000 updates for the selected configuration, and three to five seeds shared with the default. The Refiner stage was screened at six learning rates. The object and
mask thresholds of every MaskFormer row and the readout of every decoder-free model were chosen on the \AblDevEvents{}
development events, with a loose fake rate at most one percentage point above that of the GraphMF default.

\begin{table}[tbp]
\centering
\scriptsize
\renewcommand{\arraystretch}{1.15}
\hyphenpenalty=10000
\begin{tabularx}{\textwidth}{@{}>{\raggedright\arraybackslash}p{2.1cm}>{\raggedright\arraybackslash}p{2.45cm}>{\raggedright\arraybackslash}p{2.2cm}>{\raggedright\arraybackslash}X>{\raggedright\arraybackslash}X@{\hspace{9pt}}r@{}}
\toprule
Emulation & Emulates & Base in our stack & Captured & Not captured, or our choice & \mbox{GPU-h} \\
\midrule
TrackFormers- and AlphaHits-inspired & TrackFormers~\cite{caron2025}, AlphaHits~\cite{caron2026} & graph-free: dense attention, no edge messages, no decoder & hits grouped by predicted bins of track parameters (TrackFormers), factorised per parameter, with a signal head (AlphaHits) & TrackFormers-inspired: 16, 16 and 32 bins of $q/\pT$, $\eta$, $\phi$. AlphaHits-inspired: 32, 128 and 64 bins of $\pT$, $\eta$, $\phi$, 18 layers, register tokens, charge, regression and a local Refiner; no learned routing & \EmuScopeTrackFormersGPUHours, \EmuScopeAlphaHitsGPUHours{} \\
HEPTv2-inspired & HEPTv2~\cite{miao2026} & graph-free: RopeMF box with RoPE, our decoder with 256 queries & multi-positive InfoNCE on a hit embedding & LSH block attention only in the LSH row of \cref{tab:litemu_final}; no $\phi$-sector decoding with 3{,}000 slots, background head or HEPTv2 decoder loss; RoPE in place of a learned coordinate embedding & 80 \\
EGT-inspired & EGT~\cite{ou2026} & GraphMF encoder on the 64 nearest neighbours in the hidden state, our decoder & neighbours rebuilt from the hidden state at every layer & relative geometry through our edge state, not a scalar bias; our decoder in place of per-hit regression and clustering & 70 \\
Edge classification & Exa.TrkX~\cite{exatrkx2021}, GNN4ITk~\cite{gnn4itkPhysics2024} & GraphMF encoder on the module-map graph, no decoder & module-map graph, edge classifier, connected components & no interaction network, junction removal, walkthrough or staged training & 30 \\
Object condensation & object condensation~\cite{condensation2020,lieret2023} & GraphMF encoder on the module-map graph, no decoder & condensation loss and readout & no metric-learning graph, interaction network or edge classifier & 30 \\
VanillaMF & MaskFormer~\cite{vanstroud2024} & published architecture, 512-hit window & encoder, decoder and losses & 256 queries (published 2{,}100); nine hit inputs (published 17); our recipe & \EmuScopeVanillaMFGPUHours{} \\
Dynamic-query MaskFormer & dynamic-query MaskFormer~\cite{duckett2026} & published architecture & encoder, decoder, first-hit queries, mask-quality head & our recipe; at most 256 queries; first-hit threshold 0.1 in the tuned row (published 0.3) & \EmuScopeDynamicQueryGPUHours{} \\
\bottomrule
\end{tabularx}
\caption{What each emulation of a published track-finder captures at PU0. Every row uses our nine hit
inputs (\cref{tab:maskformer_recipe}), no hit filter and our training recipe. GPU-h: A100 GPU-hours of the emulation's screens, learning-rate tests
and final seeds in this study, to the nearest 10. The VanillaMF and dynamic-query MaskFormer numbers include the earlier runs of these
models at PU0: learning-rate tests, tests of the training length and earlier seeds.}
\label{tab:emulation_scope}
\end{table}

Among the emulations, edge classification and the two HEPTv2-inspired models have a higher tight efficiency than
the GraphMF default, and the HEPTv2-inspired models need no graph input. Only edge classification has a gain with a
95\% interval that excludes zero, of \EmuEdgeGain{} percentage points (\cref{tab:litemu_final}).

The LSH variant replaces the box attention of the HEPTv2-inspired model with the block attention of HEPTv2,
in which hits attend within blocks of 1{,}024 hits formed by LSH. Its tight efficiency is
\EmuLshTight\% against \EmuHeptTight\% with box attention. The paired difference over \EmuLshSeeds{} seeds is
$\EmuLshHeptDiff$ percentage points.

The TrackFormers-inspired model classifies each hit as signal or not, and into bins of $q/\pT$, $\eta$ and $\phi$
of its particle. A track is the set of signal hits with the same predicted bins. Errors in these predictions limit its tight
efficiency: with true signal labels and bins, it rises from \TokOraclePredPred\% to \TokOracleTrueTrue\%. The Refiner of AlphaHits~\citep{caron2026} assigns the hits of neighbouring bins
to local tracks. With it, the TrackFormers-inspired model has a tight efficiency of \EmuRefTight\% (\cref{tab:litemu_final}). The
AlphaHits-inspired model has \EmuAhrTight\%, close to that of VanillaMF.

\begin{table}[tbp]
\centering
\small
\resizebox{\textwidth}{!}{\begin{tabular}{lrrl}
\toprule
Configuration & \multicolumn{2}{c}{Test} & Difference to GraphMF default [pp] \\
 & tight [\%] & fake [\%] & 95\% interval \\
\midrule
\multicolumn{4}{l}{\textit{Module-map graph}} \\
GraphMF default & 92.02 & 0.28 &  \\
Edge classification & 92.68 & 0.53 & $+0.84$ [$+0.33$, $+1.35$] \\
Object condensation, untuned configuration & 85.57 & 0.49 & $-6.02$ [$-7.20$, $-4.84$] \\
Object condensation & 86.04 & 0.34 & $-5.55$ [$-7.42$, $-3.69$] \\
Condensation readout, auxiliary head & 85.77 & 0.84 & $-6.25$ [$-7.36$, $-5.14$] \\
\midrule
\multicolumn{4}{l}{\textit{No module-map graph}} \\
RopeMF default & 89.27 & 0.53 & $-2.60$ [$-3.38$, $-1.82$] \\
HEPTv2-inspired & 92.20 & 0.33 & $+0.35$ [$-1.13$, $+1.83$] \\
HEPTv2-inspired, LSH attention & 92.46 & 0.50 & $+0.62$ [$-0.03$, $+1.26$] \\
EGT-inspired & 90.93 & 0.30 & $-0.66$ [$-4.22$, $+2.90$] \\
VanillaMF & 72.92 & 1.16 & $-18.68$ [$-21.21$, $-16.14$] \\
Dynamic-query MaskFormer, published configuration & 66.07 & 1.05 & $-25.79$ [$-79.98$, $+28.39$] \\
Dynamic-query MaskFormer & 74.91 & 1.26 & $-17.01$ [$-21.28$, $-12.75$] \\
GraphMF without graph & 72.70 & 1.15 & $-18.90$ [$-20.51$, $-17.28$] \\
TrackFormers-inspired & 52.20 & 4.91 & $-39.39$ [$-44.00$, $-34.78$] \\
TrackFormers-inspired, with Refiner & 77.12 & 1.23 & $-14.47$ [$-16.07$, $-12.87$] \\
AlphaHits-inspired, with Refiner & 72.46 & 0.68 & $-19.13$ [$-21.64$, $-16.63$] \\
\bottomrule
\end{tabular}
\unskip}
\caption{Emulations and published MaskFormers at PU0: technical tight efficiency before the fit and loose
fake rate, means over seeds, on the \AblTestEvents{} test events. Difference:
paired difference in tight efficiency to the GraphMF default, with an unadjusted 95\% interval over seeds and events.
The GraphMF-without-graph row is the attention-to-all-hits
configuration of \cref{tab:ablation_final} on three of its seven seeds, with object and mask thresholds chosen as for
the emulations. Each difference uses only the seeds that the row shares with the GraphMF default, so it can differ from the difference of the printed means. The published dynamic-query configuration has two seeds, after one of three failed. pp: percentage points.}
\label{tab:litemu_final}
\end{table}

\section{Training and calibration recipes at a pileup of 200}
\label{app:pu200_training}

In this appendix, we give the training recipe shared by all MaskFormer models, the PU200 training schedule
and histories, the tuning of VanillaMF and the full calibration scans.

\subsection{Shared recipe}
\label{app:recipe}

Every MaskFormer model in this paper uses the recipe of \cref{tab:maskformer_recipe}, except where a PU0
configuration of \ref{app:ablation} changes it. We keep the published decoder and loss weights of
Refs.~\citep{vanstroud2024,duckett2026}. The variants differ from the published models in the encoder attention and
position encoding (\cref{tab:encoder_variants}), and \cref{tab:maskformer_recipe} lists our changes to the mask loss.
For the GNN, we keep the published warmup and
stepwise decay (\ref{app:gnn}).

\begin{table}[tbp]
\centering
\small
\begin{tabularx}{\textwidth}{@{}>{\raggedright\arraybackslash}p{3.4cm}>{\raggedright\arraybackslash}X@{}}
\toprule
Setting & Shared recipe (published value in brackets) \\
\midrule
Attention window & VanillaMF: 2{,}048 hits at a pileup of 200 and \RefWindow{} hits at PU0 (\RefWindow{}; \cref{sec:maskformer}). Other variants: \cref{tab:encoder_variants} \\
Hit inputs & the nine features \HitFeatures{}, with the conformal coordinates $u = x/r^2$, $v = y/r^2$ and the distance $s = \sqrt{r^2 + z^2}$ from the origin (17 features) \\
Optimiser & Lion~\citep{lion2023}, decoupled weight decay of 1.0 on the attention and dense weights of the encoder and decoder only ($10^{-5}$ on all parameters) \\
Precision and clipping & bf16 mixed precision, gradients clipped at 0.1 (as published) \\
Spike guard & updates with a gradient norm above 20 times the running median are skipped; if skips persist, we roll back to an earlier checkpoint and reset the optimiser momentum \\
Mask loss & focal loss normalised by the number of hits, no-particle mask term with weight 5, and at PU200 the loss of each particle weighted by its \pT \\
Assignment solver & lap1015 of hepattn~\citep{hepattn7cfdeeb}; the SciPy solver for the dynamic-query model, as in its published code \\
Learning-rate schedule & warmup-stable-decay~\citep{minicpm2024,hagele2024}: 1{,}500 warmup updates, a constant rate and a linear decay to zero at the end of training \\
Peak learning rate & $10^{-4}$ at a pileup of 200; $2.5\times10^{-5}$, half the published rate, at PU0 \\
\bottomrule
\end{tabularx}
\caption{Shared training recipe of the MaskFormer models.}
\label{tab:maskformer_recipe}
\end{table}

At PU0, we scan the peak learning rate of the published models over a factor of four, with two seeds per point. On
the development events, half the published rate is ahead of the published rate on every seed. It is the lowest rate of the scan, so a lower optimum is not excluded. At a pileup of 200, we compare $10^{-4}$ with half that rate, in runs of 15{,}000 updates with the rate decayed
from update 12{,}000. Half the rate gives a lower tight efficiency: \LrScreenRopeHalf\% against \LrScreenRopePeak\% for
RopeMF. For VanillaMF, it gives \LrScreenVanillaHalf\% against \LrScreenVanillaPeak\%.

\subsection{Training schedule}
\label{app:pu200_schedule}

GraphMF, RopeMF and GraphMF-kNN are trained on \GraphMFTrainEvents{} events for \PUTwoHundredFinalStep{}
updates. The learning rate is constant after the warmup and decays linearly to zero over the last
\PUTwoHundredDecayUpdates{} updates. VanillaMF has the same schedule (\ref{app:vanilla}).

\begin{figure}[tbp]
\centering
\includegraphics[width=\linewidth]{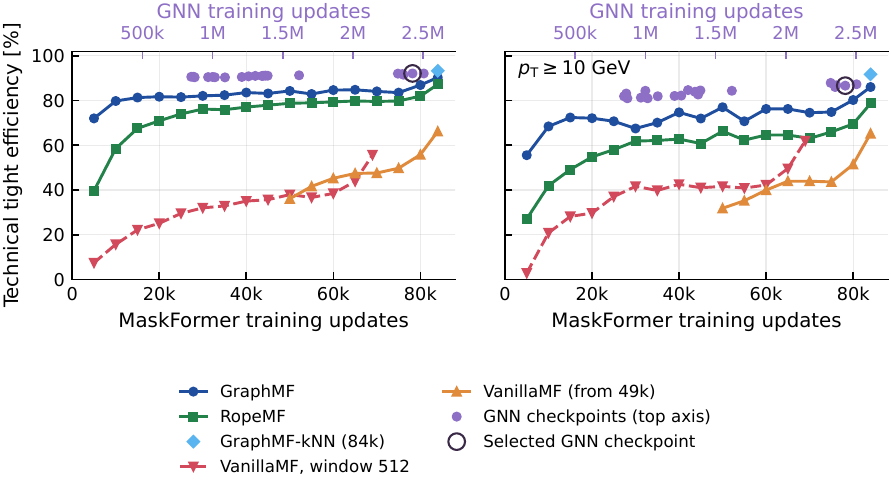}
\caption{ Technical tight efficiency before the fit on 128 development events at a
pileup of 200, for all technical targets (left) and those with $\pT \geq 10$~GeV (right). Bottom axis: MaskFormer
updates, at object threshold 0.2 and mask threshold 0.5. Top axis: GNN updates, with FastWalkthrough at the edge-score
thresholds 0.01, 0.1 and 0.6, not the selected thresholds of \ref{app:gnn-track-builders}.}
\label{fig:training_histories}
\end{figure}

The top axis of \cref{fig:training_histories} is scaled at 31 GNN updates per MaskFormer update, the ratio
of their mean A100 GPU times per update. A GNN update takes 0.79~s on one A100 (80\,GB),
including data-loading waits. A MaskFormer update takes on average 24.5 GPU-seconds on four A100 GPUs, without data
loading and hit-filter training. This is about 12 GPU-seconds for GraphMF and about 30 for RopeMF and VanillaMF. Each
point is the checkpoint saved at that update.

\subsection{Tuning VanillaMF}
\label{app:vanilla}

We train VanillaMF of Sec.~\ref{sec:maskformer} with the shared recipe and two attention windows
(\cref{tab:vanilla_tunings}). The run with the published 512-hit window ends at update
69{,}000. The window-2{,}048 model continues this run from update 49{,}000 with the wider window and everything else
unchanged, and is the VanillaMF checkpoint of \cref{sec:baselines,sec:pu200}. At 20{,}000 updates, a run with the 2{,}048-hit window from
scratch has a similar tight efficiency to the window-512 run and a lower final-layer validation loss
(\cref{tab:vanilla_tunings}).

\begin{figure}[!htb]
\centering
\includegraphics[width=\linewidth]{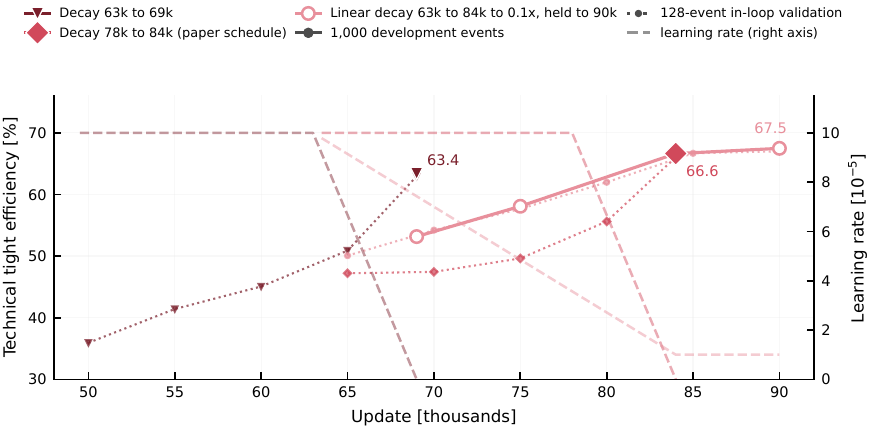}
\caption{VanillaMF at a pileup of 200: technical tight efficiency before the fit
(left axis) and learning rate (right axis, dashed) for three schedules branched from the window-2{,}048 run at update 63{,}000.
The paper schedule decays between updates 78{,}000 and 84{,}000.}
\label{fig:vanilla_decay_length}
\end{figure}

At the standard training budget, VanillaMF is not converged. The learning rate is constant until update 78{,}000,
and from update 65{,}000 to 75{,}000 its tight efficiency on the development events still rises by \VanillaPreDecayGain{}
percentage points. From update 75{,}000 to
84{,}000, which includes the decay, VanillaMF gains \LateGainVanillaMF{} percentage points. GraphMF gains
\LateGainGraphMF{} percentage points and RopeMF \LateGainRopeMF{}. A longer decay does not help
(\cref{fig:vanilla_decay_length}). It is tempting to point to the boost during the final learning-rate decay and argue that VanillaMF may eventually perform well with enough training. But in \cref{fig:vanilla_decay_length}, going from a recipe of 69{,}000 updates to one of 84{,}000 updates gives a marginal gain. With continued training at the decayed learning rate, the efficiency also plateaus. Under a fair training budget, VanillaMF does not close the gap to the other models explored in this work. We do not tune the filter working point, the number of queries
or the training-set size, and we calibrate the object and mask thresholds after training (\cref{sec:pu200_calibration}).

\begin{table}[tbp]
\centering
\small
\begin{tabular}{@{}>{\raggedright\arraybackslash}p{0.42\linewidth}rrr@{}}
\toprule
Run & Updates & \shortstack[r]{Tight\\eff. [\%]} & \shortstack[r]{Final-layer\\val.\ loss} \\
\midrule
Window 512 (published) & 69{,}000 & 55.7 & \VanillaLossWindowFiveTwelve \\
Window 2048 & 84{,}000 & 66.2 & 0.283 \\
Window 2048 from scratch & 20{,}000 & \VanillaScratchTight & \VanillaLossScratchTwenty \\
Window 512 at the same update & 20{,}000 & 25.1 & \VanillaLossWindowFiveTwelveTwenty \\
RopeMF & 84{,}000 & 87.2 & \VanillaLossRopeMF \\
GraphMF & 84{,}000 & 90.3 & \VanillaLossGraphMF \\
\bottomrule
\end{tabular}
\caption{VanillaMF tunings at a pileup of 200, on the 128 development events: technical tight efficiency before
the fit and final-layer validation loss recorded during training. The efficiencies use the object and mask
thresholds of \cref{fig:training_histories}.}
\label{tab:vanilla_tunings}
\end{table}

\subsection{Calibration scans}
\label{sec:appendix_pu200_calibration}

\begin{figure}[tbp]
\centering
\includegraphics[width=\textwidth]{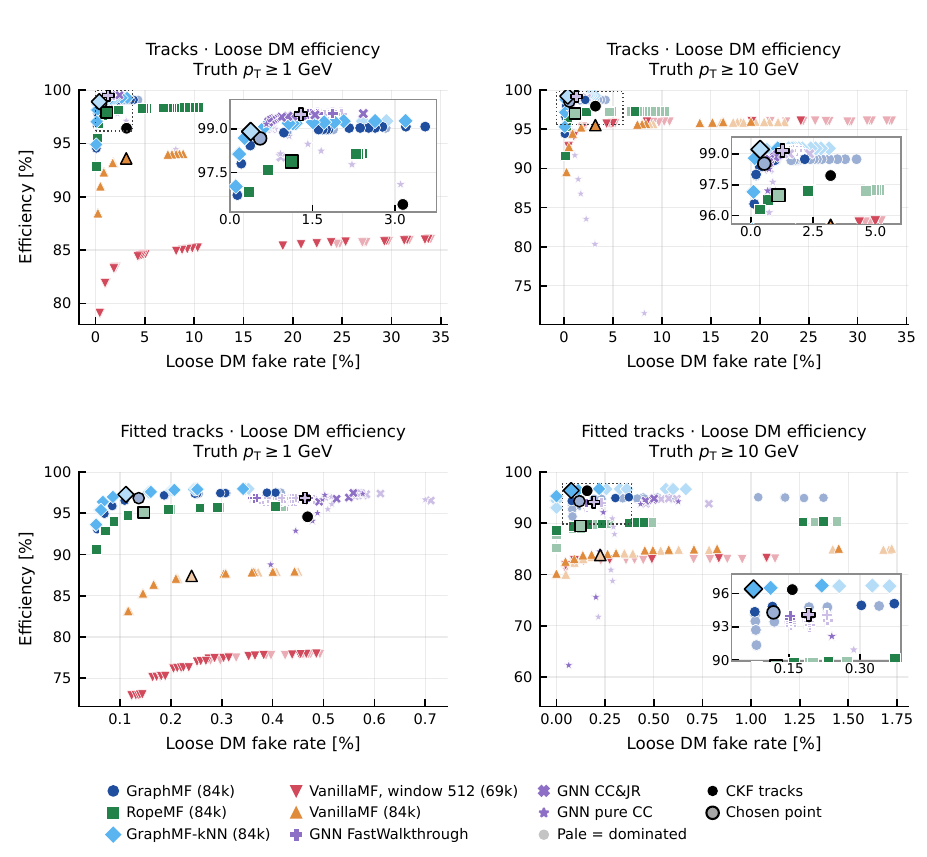}
\caption{Loose efficiency against the loose fake rate, before the fit (top) and after it (bottom), for the
calibration scans at a pileup of 200 with truth $\pT\geq1$~GeV (left) and $\pT\geq10$~GeV (right). The tight efficiency
before the fit is in \cref{fig:pu200_calibration}. The $\pT\geq1$~GeV scan and its CKF reference use the same 100
events, and the $\pT\geq10$~GeV scan and its reference the same 400 events. The legend
gives the training updates of each MaskFormer checkpoint, and black outlines mark the selected points. CC uses the
same 12 edge-score thresholds as CC\&JR. For the fake rate of fitted tracks, we require
a fitted $\pT\geq0.9$~GeV (left) and $\pT\geq10$~GeV (right).}
\label{fig:pu200_calibration_appendix}
\end{figure}

\Cref{fig:pu200_calibration_appendix} shows the loose efficiency of the calibration scans of
\cref{sec:pu200_calibration} against the loose fake rate, before and after the fit.

\section{Hit filters at a pileup of 200}
\label{app:hit_filters}

In this appendix, we give the calibration of the hit filters, and the efficiency of the track-finders behind
different filters, and of RopeMF without one.

\subsection{Calibration}
\label{app:hit_filter_calibration}

We calibrate the GraphMF and VanillaMF filters to about 97\% signal-hit efficiency
(the fraction of target-particle hits kept) on the 128 development events at PU200. The GraphMF
filter runs at a threshold of 0.097 and keeps about 36{,}000 hits per test event. The VanillaMF filter keeps 44.5\%
of the hits, about 110{,}000 per test event. The RopeMF
filter is set to keep about as many hits as the VanillaMF filter, with a threshold of 0.055. On the 128
events, it keeps 98.6\% of the target-particle hits. On the test events, it keeps about 114{,}000 hits per event.

\subsection{Track-finders behind different hit filters}
\label{app:filter_swap}
\label{app:no_filter}

We compare RopeMF and VanillaMF behind the GraphMF filter and behind their own filters in
\cref{sec:hitfilter}. \Cref{tab:filter_swap} gives the efficiency and fake rate of every run. Each track-finder is fine-tuned with its filter, or without one, from update \PUTwoHundredBranchStep{} to
\PUTwoHundredFinalStep{}, and evaluated with the same filter. The learning rate decays to zero over the last
\PUTwoHundredDecayUpdates{} updates.

\begin{table}[tbp]
\centering
\small
\begin{tabular}{lllrrr}
\toprule
Track-finder & Hit filter & Kept hits & \multicolumn{2}{c}{Technical efficiency [\%]} & Fake rate [\%] \\
 & & per event & Tight DM & Loose DM & Loose DM \\
\midrule
VanillaMF & VanillaMF & 110k & 66.36 & 93.46 & 3.20 \\
VanillaMF & RopeMF & 114k & 68.98 & 94.21 & 3.19 \\
VanillaMF & GraphMF & 36k & \textbf{83.70} & \textbf{98.48} & \textbf{1.06} \\
\midrule
RopeMF & RopeMF & 114k & 87.30 & 97.91 & 1.13 \\
RopeMF & GraphMF & 36k & \textbf{91.43} & \textbf{98.74} & \textbf{0.64} \\
RopeMF & none & 248k & 87.29 & 98.12 & 1.17 \\
\midrule
GraphMF & GraphMF & 36k & 90.34 & 98.68 & 0.55 \\
\bottomrule
\end{tabular}
\caption{Technical efficiency and loose fake rate of each track-finder behind different hit filters, on the
\DetailedPUEvents{} test events at a pileup of 200, after \PUTwoHundredFinalStep{} updates. Kept hits per event are means, rounded to the nearest thousand. Binomial errors are below 0.02 percentage points. Each row is one training run. The best value of each column is bold within each group of rows.}
\label{tab:filter_swap}
\end{table}

To reduce training costs, RopeMF without a filter starts from weights trained behind a filter. A track-finder trained without a filter from the start may reach a different efficiency.

\section{Additional results at a pileup of 200}
\label{app:technical}

In this appendix, we give the track metrics of \cref{tab:selection_metrics} for the physics and hard-scatter
selections, the hard-scatter efficiency in bins of truth \pT{} (\cref{tab:highpt_hardscatter}), the efficiency at other matching thresholds, the
completeness and purity of the tracks, the efficiency against the impact parameters and for each particle species,
and the track-parameter resolutions after the fit.

\begin{table}[tbp]
\centering
\resizebox{\linewidth}{!}{\begin{tabular}{llrrrr}
\toprule
 &  & \multicolumn{3}{c}{Loose DM [\%]} & Tight DM [\%] \\
Selection & Model & Efficiency & Fake rate & Duplicate rate & Efficiency \\
\midrule
Physics & GNN & $\mathbf{91.188}\pm0.010$ & $1.288\pm0.003$ & $0.0179\pm0.0005$ & $84.46\pm0.01$ \\
 & GraphMF & $90.022\pm0.010$ & $0.554\pm0.002$ & $0.4292\pm0.0023$ & $82.28\pm0.01$ \\
 & RopeMF & $89.347\pm0.010$ & $1.132\pm0.003$ & $0.6366\pm0.0028$ & $79.52\pm0.01$ \\
 & GraphMF-kNN & $90.204\pm0.010$ & $\mathbf{0.375}\pm0.002$ & $0.5076\pm0.0025$ & $\mathbf{84.99}\pm0.01$ \\
 & VanillaMF & $85.344\pm0.012$ & $3.201\pm0.006$ & $0.1713\pm0.0015$ & $60.44\pm0.02$ \\
 & CKF tracks & $88.376\pm0.011$ & $3.284\pm0.005$ & $\mathbf{0.0086}\pm0.0003$ & $75.52\pm0.01$ \\
\midrule
Hard scatter & GNN & $\mathbf{92.615}\pm0.039$ & $1.288\pm0.003$ & $0.0207\pm0.0022$ & $84.69\pm0.05$ \\
 & GraphMF & $91.686\pm0.041$ & $0.554\pm0.002$ & $0.7756\pm0.0135$ & $82.59\pm0.06$ \\
 & RopeMF & $91.024\pm0.042$ & $1.132\pm0.003$ & $0.9892\pm0.0152$ & $78.76\pm0.06$ \\
 & GraphMF-kNN & $91.905\pm0.040$ & $\mathbf{0.375}\pm0.002$ & $0.8184\pm0.0138$ & $\mathbf{85.83}\pm0.05$ \\
 & VanillaMF & $88.013\pm0.048$ & $3.201\pm0.006$ & $0.5520\pm0.0116$ & $61.97\pm0.07$ \\
 & CKF tracks & $90.430\pm0.043$ & $3.284\pm0.005$ & $\mathbf{0.0058}\pm0.0012$ & $80.24\pm0.06$ \\
\bottomrule
\end{tabular}
\unskip}
\caption{Track metrics before the fit for the physics and hard-scatter selections, on the \DetailedPUEvents{} test events. The
fake and duplicate rates use loose DM (Sec.~\ref{sec:evaluation}), and the fake rate is the same for both
selections. Errors are binomial. Tracks may share hits. The best value of each column is bold within each selection.}
\label{tab:selection_metrics_appendix}
\end{table}

\begin{table}[tbp]
\centering
\resizebox{\linewidth}{!}{\begin{tabular}{llrrrrrr}
\toprule
Metric & Truth $\pT$ [GeV] & GNN & GraphMF & RopeMF & GraphMF-kNN & VanillaMF & CKF tracks \\
\midrule
\multicolumn{8}{l}{\textit{Tight DM}} \\
Efficiency [\%] & 1--2 & 85.19 & 82.28 & 79.01 & \textbf{85.40} & 58.00 & 75.65 \\
 & 2--5 & 85.83 & 83.75 & 79.97 & \textbf{86.77} & 65.60 & 81.43 \\
 & 5--15 & 83.10 & 82.07 & 77.81 & 85.41 & 64.42 & \textbf{85.74} \\
 & 15--50 & 79.87 & 80.08 & 74.08 & 85.04 & 60.77 & \textbf{88.11} \\
\addlinespace
Duplicate rate [\%] & 1--2 & \textbf{0.000} & 0.003 & 0.019 & 0.002 & 0.016 & \textbf{0.000} \\
 & 2--5 & \textbf{0.000} & 0.008 & 0.023 & 0.006 & 0.025 & \textbf{0.000} \\
 & 5--15 & \textbf{0.000} & 0.019 & 0.058 & 0.015 & 0.081 & \textbf{0.000} \\
 & 15--50 & \textbf{0.000} & 0.066 & 0.119 & 0.057 & 0.196 & \textbf{0.000} \\
\midrule
\multicolumn{8}{l}{\textit{Loose DM}} \\
Efficiency [\%] & 1--2 & \textbf{92.43} & 91.27 & 90.59 & 91.44 & 86.01 & 89.52 \\
 & 2--5 & \textbf{92.56} & 91.82 & 91.27 & 92.03 & 89.12 & 90.41 \\
 & 5--15 & \textbf{92.84} & 91.97 & 91.45 & 92.25 & 89.68 & 91.70 \\
 & 15--50 & \textbf{93.92} & 93.28 & 92.13 & 93.65 & 90.85 & 93.28 \\
\addlinespace
Duplicate rate [\%] & 1--2 & 0.018 & 0.442 & 0.686 & 0.516 & 0.212 & \textbf{0.013} \\
 & 2--5 & 0.022 & 0.765 & 0.911 & 0.747 & 0.309 & \textbf{0.001} \\
 & 5--15 & 0.018 & 1.069 & 1.393 & 1.191 & 0.980 & \textbf{0.001} \\
 & 15--50 & 0.038 & 2.042 & 2.071 & 1.984 & 2.684 & \textbf{0.000} \\
\bottomrule
\end{tabular}
\unskip}
\caption{Track efficiency and duplicate rate for the hard-scatter selection on the \DetailedPUEvents{} test events, in four intervals of truth $\pT$, each including its lower edge. The best value of each row is bold.}
\label{tab:highpt_hardscatter}
\end{table}

\begin{table}[tbp]
\centering
\resizebox{\linewidth}{!}{\begin{tabular}{lrrrrrrrr}
\toprule
Model & \multicolumn{7}{c}{Technical efficiency [\%] at double-matching threshold} & Fake rate [\%] \\
 & 0.50 & 0.75 & 0.80 & 0.85 & 0.90 & 0.95 & 1.00 & loose DM \\
\midrule
GNN & \textbf{99.56} & \textbf{97.66} & 96.82 & 94.96 & 92.73 & 81.07 & 81.06 & 1.29 \\
VanillaMF & 93.46 & 87.82 & 83.32 & 74.56 & 66.36 & 40.17 & 40.15 & 3.20 \\
GraphMF & 98.68 & 96.92 & 95.96 & 93.54 & 90.34 & 74.56 & 74.53 & 0.55 \\
RopeMF & 97.91 & 96.26 & 94.98 & 91.47 & 87.30 & 62.41 & 62.37 & 1.13 \\
GraphMF-kNN & 98.92 & 97.62 & \textbf{96.98} & \textbf{95.34} & \textbf{93.31} & \textbf{82.17} & \textbf{82.16} & \textbf{0.38} \\
CKF tracks & 96.38 & 92.38 & 90.61 & 86.81 & 82.92 & 69.23 & 69.22 & 3.28 \\
\bottomrule
\end{tabular}
\unskip}
\caption{Technical efficiency before the fit at double-matching thresholds from 0.50 (loose DM) to 1.00 (perfect),
and the loose-DM fake rate, on the \DetailedPUEvents{} test events. The MaskFormer models are the
84{,}000-update checkpoints. Tracks may share hits (Sec.~\ref{sec:evaluation}). The best value of each column is bold.}
\label{tab:matching_tolerance}\label{app:matching}
\end{table}

\begin{figure}[tbp]
\centering
\includegraphics[width=\textwidth]{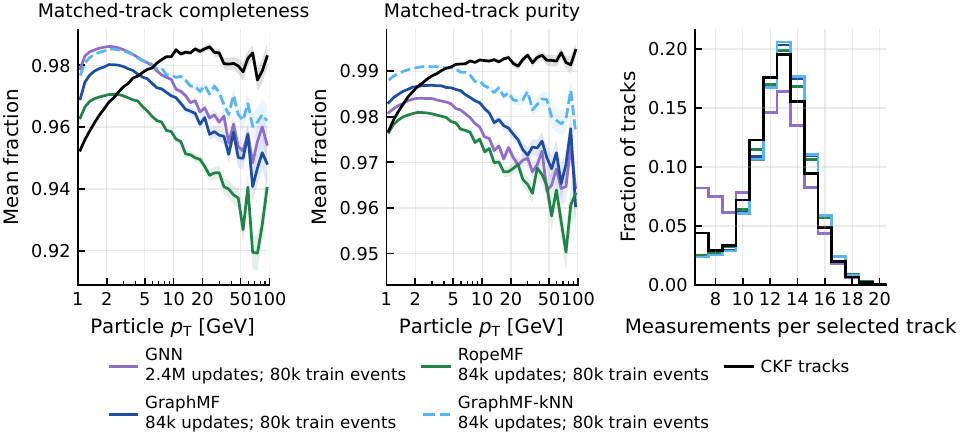}
\caption{Left and centre: mean completeness and purity versus truth \pT of tracks with a loose-DM match to a particle of the physics selection, on the \DetailedPUEvents{} events of Fig.~\ref{fig:pu200_comparison}. Bands show the standard errors of the means. GraphMF-kNN is drawn dashed, and VanillaMF is not shown.
Tracks may share hits (Sec.~\ref{sec:evaluation}). Right: measurements per selected track, normalised to unit area for each model and truncated at 20.}
\label{fig:pu200_quality}
\end{figure}

\begin{figure}[tbp]
\centering
\includegraphics[width=0.75\textwidth]{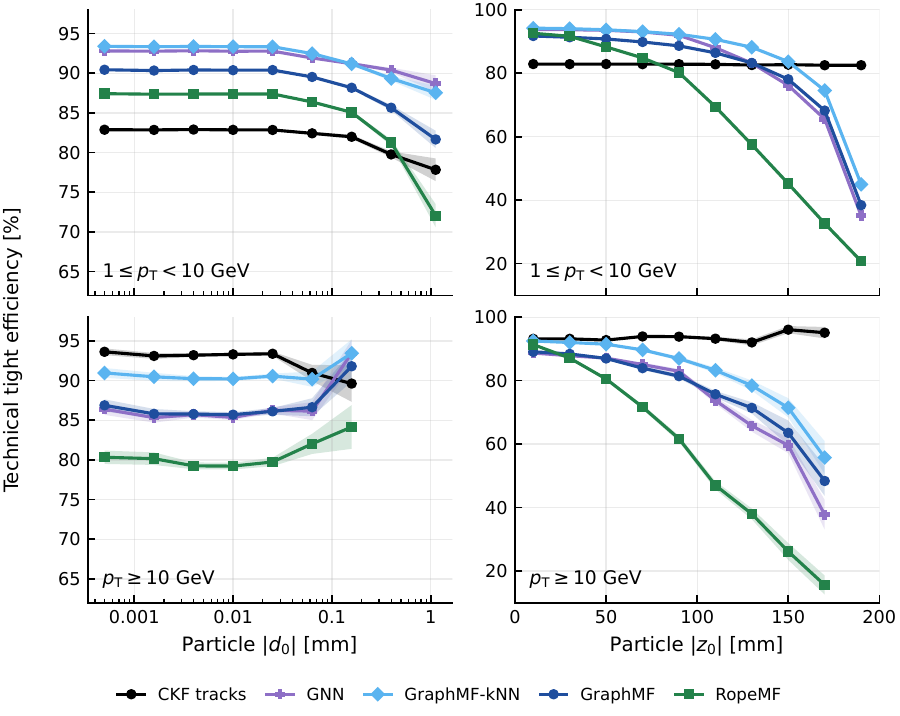}
\caption{Technical tight efficiency before the fit against the true $|d_0|$ (left) and $|z_0|$ (right), on the
\DetailedPUEvents{} test events. Top: particles with $1\leq\pT<10$~GeV. Bottom: particles with $\pT\geq10$~GeV. Bands show
the standard errors. Bins with fewer than 100 target particles are not drawn, and the first $|d_0|$ bin starts at zero.
VanillaMF is not shown.}
\label{fig:eff_d0_z0}
\end{figure}

\begin{figure}[tbp]
\centering
\includegraphics[width=0.75\textwidth]{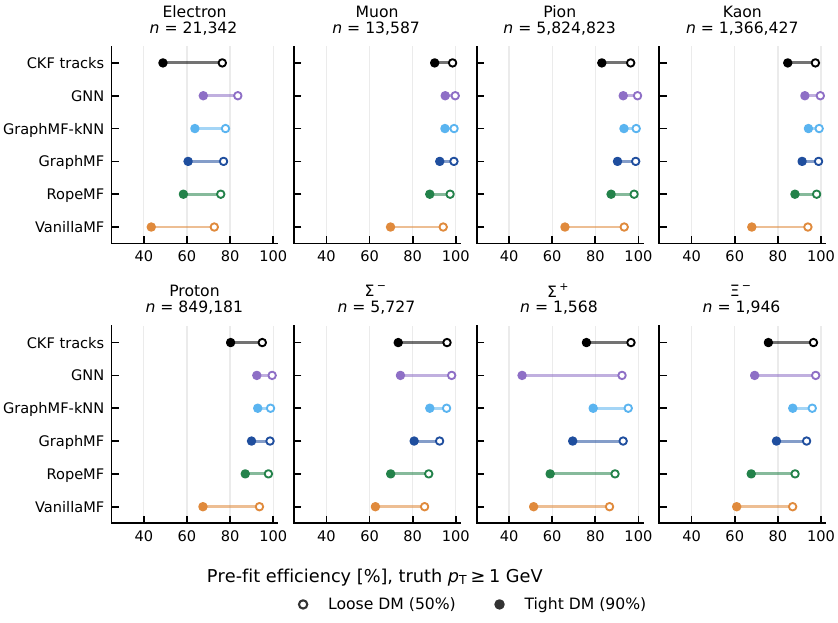}
\caption{Technical efficiency before the fit for each particle species, on the \DetailedPUEvents{} test events. Each
panel combines a species and its antiparticle, with $n$ target particles. Filled markers: tight DM. Open markers: loose DM.}
\label{fig:pid_prefit_efficiency}
\end{figure}

\Cref{fig:eff_d0_z0} shows the efficiency against the true transverse and longitudinal impact parameters, $d_0$
and $z_0$: the distance of closest approach of the particle to the beam axis, and its position along the beam axis at that point. The technical
selection requires a production point within 2~mm of the beam line, so this figure does not cover displaced tracks.
\Cref{fig:pid_prefit_efficiency} shows the efficiency for each particle species. ML track-finding methods have great promise in replacing the multiple particle-specific reconstructions
of classical tracking. For example, the largest improvement in \cref{fig:pid_prefit_efficiency} is in electron
tracking, where the tight efficiency of the GNN is \PidGnnElectronGain{} percentage points above that of the CKF
tracks. However, the GNN performs worse on $\Sigma^+$ hadrons, \PidGnnSigmaPlusLoss{} percentage points below
the CKF tracks. The GraphMF-kNN model is the only one that improves on the CKF tracks for all particle species
at tight DM. More study is needed here to understand particle-specific track-finding behaviour.

\begin{table}[tbp]
\centering
\small
\setlength{\tabcolsep}{5pt}
\resizebox{\linewidth}{!}{\begin{tabular}{@{}llrrrrrr@{}}
\toprule
Parameter & Truth $p_T$ [GeV] & GNN & GraphMF & RopeMF & GraphMF-kNN & VanillaMF & Truth tracks \\
\midrule
$d_0$ [$\mu$m] & \KFLowPtMinGeV--\KFLowPtMaxGeV & \KFGNNDZeroLowResolution\ (\KFGNNDZeroLowCorePercent) & \KFGraphMFDZeroLowResolution\ (\KFGraphMFDZeroLowCorePercent) & \KFRopeMFDZeroLowResolution\ (\KFRopeMFDZeroLowCorePercent) & \KFDynKnnDZeroLowResolution\ (\KFDynKnnDZeroLowCorePercent) & \KFMaskFormerDZeroLowResolution\ (\KFMaskFormerDZeroLowCorePercent) & \KFTruthDZeroLowResolution\ (\KFTruthDZeroLowCorePercent) \\
 & \KFHighPtMinGeV--\KFHighPtMaxGeV & \KFGNNDZeroHighResolution\ (\KFGNNDZeroHighCorePercent) & \KFGraphMFDZeroHighResolution\ (\KFGraphMFDZeroHighCorePercent) & \KFRopeMFDZeroHighResolution\ (\KFRopeMFDZeroHighCorePercent) & \KFDynKnnDZeroHighResolution\ (\KFDynKnnDZeroHighCorePercent) & \KFMaskFormerDZeroHighResolution\ (\KFMaskFormerDZeroHighCorePercent) & \KFTruthDZeroHighResolution\ (\KFTruthDZeroHighCorePercent) \\
\midrule
$z_0$ [$\mu$m] & \KFLowPtMinGeV--\KFLowPtMaxGeV & \KFGNNZZeroLowResolution\ (\KFGNNZZeroLowCorePercent) & \KFGraphMFZZeroLowResolution\ (\KFGraphMFZZeroLowCorePercent) & \KFRopeMFZZeroLowResolution\ (\KFRopeMFZZeroLowCorePercent) & \KFDynKnnZZeroLowResolution\ (\KFDynKnnZZeroLowCorePercent) & \KFMaskFormerZZeroLowResolution\ (\KFMaskFormerZZeroLowCorePercent) & \KFTruthZZeroLowResolution\ (\KFTruthZZeroLowCorePercent) \\
 & \KFHighPtMinGeV--\KFHighPtMaxGeV & \KFGNNZZeroHighResolution\ (\KFGNNZZeroHighCorePercent) & \KFGraphMFZZeroHighResolution\ (\KFGraphMFZZeroHighCorePercent) & \KFRopeMFZZeroHighResolution\ (\KFRopeMFZZeroHighCorePercent) & \KFDynKnnZZeroHighResolution\ (\KFDynKnnZZeroHighCorePercent) & \KFMaskFormerZZeroHighResolution\ (\KFMaskFormerZZeroHighCorePercent) & \KFTruthZZeroHighResolution\ (\KFTruthZZeroHighCorePercent) \\
\midrule
$\phi$ [mrad] & \KFLowPtMinGeV--\KFLowPtMaxGeV & \KFGNNPhiLowResolution\ (\KFGNNPhiLowCorePercent) & \KFGraphMFPhiLowResolution\ (\KFGraphMFPhiLowCorePercent) & \KFRopeMFPhiLowResolution\ (\KFRopeMFPhiLowCorePercent) & \KFDynKnnPhiLowResolution\ (\KFDynKnnPhiLowCorePercent) & \KFMaskFormerPhiLowResolution\ (\KFMaskFormerPhiLowCorePercent) & \KFTruthPhiLowResolution\ (\KFTruthPhiLowCorePercent) \\
 & \KFHighPtMinGeV--\KFHighPtMaxGeV & \KFGNNPhiHighResolution\ (\KFGNNPhiHighCorePercent) & \KFGraphMFPhiHighResolution\ (\KFGraphMFPhiHighCorePercent) & \KFRopeMFPhiHighResolution\ (\KFRopeMFPhiHighCorePercent) & \KFDynKnnPhiHighResolution\ (\KFDynKnnPhiHighCorePercent) & \KFMaskFormerPhiHighResolution\ (\KFMaskFormerPhiHighCorePercent) & \KFTruthPhiHighResolution\ (\KFTruthPhiHighCorePercent) \\
\midrule
$\theta$ [mrad] & \KFLowPtMinGeV--\KFLowPtMaxGeV & \KFGNNThetaLowResolution\ (\KFGNNThetaLowCorePercent) & \KFGraphMFThetaLowResolution\ (\KFGraphMFThetaLowCorePercent) & \KFRopeMFThetaLowResolution\ (\KFRopeMFThetaLowCorePercent) & \KFDynKnnThetaLowResolution\ (\KFDynKnnThetaLowCorePercent) & \KFMaskFormerThetaLowResolution\ (\KFMaskFormerThetaLowCorePercent) & \KFTruthThetaLowResolution\ (\KFTruthThetaLowCorePercent) \\
 & \KFHighPtMinGeV--\KFHighPtMaxGeV & \KFGNNThetaHighResolution\ (\KFGNNThetaHighCorePercent) & \KFGraphMFThetaHighResolution\ (\KFGraphMFThetaHighCorePercent) & \KFRopeMFThetaHighResolution\ (\KFRopeMFThetaHighCorePercent) & \KFDynKnnThetaHighResolution\ (\KFDynKnnThetaHighCorePercent) & \KFMaskFormerThetaHighResolution\ (\KFMaskFormerThetaHighCorePercent) & \KFTruthThetaHighResolution\ (\KFTruthThetaHighCorePercent) \\
\midrule
$q/p$ [$10^{-3}$ GeV$^{-1}$] & \KFLowPtMinGeV--\KFLowPtMaxGeV & \KFGNNQOverPLowResolution\ (\KFGNNQOverPLowCorePercent) & \KFGraphMFQOverPLowResolution\ (\KFGraphMFQOverPLowCorePercent) & \KFRopeMFQOverPLowResolution\ (\KFRopeMFQOverPLowCorePercent) & \KFDynKnnQOverPLowResolution\ (\KFDynKnnQOverPLowCorePercent) & \KFMaskFormerQOverPLowResolution\ (\KFMaskFormerQOverPLowCorePercent) & \KFTruthQOverPLowResolution\ (\KFTruthQOverPLowCorePercent) \\
 & \KFHighPtMinGeV--\KFHighPtMaxGeV & \KFGNNQOverPHighResolution\ (\KFGNNQOverPHighCorePercent) & \KFGraphMFQOverPHighResolution\ (\KFGraphMFQOverPHighCorePercent) & \KFRopeMFQOverPHighResolution\ (\KFRopeMFQOverPHighCorePercent) & \KFDynKnnQOverPHighResolution\ (\KFDynKnnQOverPHighCorePercent) & \KFMaskFormerQOverPHighResolution\ (\KFMaskFormerQOverPHighCorePercent) & \KFTruthQOverPHighResolution\ (\KFTruthQOverPHighCorePercent) \\
\midrule
Relative $q/p_T$ [\%] & \KFLowPtMinGeV--\KFLowPtMaxGeV & \KFGNNRelativeQOverPtLowResolution\ (\KFGNNRelativeQOverPtLowCorePercent) & \KFGraphMFRelativeQOverPtLowResolution\ (\KFGraphMFRelativeQOverPtLowCorePercent) & \KFRopeMFRelativeQOverPtLowResolution\ (\KFRopeMFRelativeQOverPtLowCorePercent) & \KFDynKnnRelativeQOverPtLowResolution\ (\KFDynKnnRelativeQOverPtLowCorePercent) & \KFMaskFormerRelativeQOverPtLowResolution\ (\KFMaskFormerRelativeQOverPtLowCorePercent) & \KFTruthRelativeQOverPtLowResolution\ (\KFTruthRelativeQOverPtLowCorePercent) \\
 & \KFHighPtMinGeV--\KFHighPtMaxGeV & \KFGNNRelativeQOverPtHighResolution\ (\KFGNNRelativeQOverPtHighCorePercent) & \KFGraphMFRelativeQOverPtHighResolution\ (\KFGraphMFRelativeQOverPtHighCorePercent) & \KFRopeMFRelativeQOverPtHighResolution\ (\KFRopeMFRelativeQOverPtHighCorePercent) & \KFDynKnnRelativeQOverPtHighResolution\ (\KFDynKnnRelativeQOverPtHighCorePercent) & \KFMaskFormerRelativeQOverPtHighResolution\ (\KFMaskFormerRelativeQOverPtHighCorePercent) & \KFTruthRelativeQOverPtHighResolution\ (\KFTruthRelativeQOverPtHighCorePercent) \\
\bottomrule
\end{tabular}
\unskip}
  \caption{Core parameter resolution of the selected tracks after a Kalman filter fit on the \DetailedPUEvents{} test events. The truth association uses the loose DM and the technical particle selection. The results are given for truth particles from \KFLowPtMinGeV{} to \KFLowPtMaxGeV~GeV and from \KFHighPtMinGeV{} to \KFHighPtMaxGeV~GeV in \pT. Here $\theta$ is the polar angle and $q/p$ the charge over the momentum. Parentheses give the fraction of matched tracks whose residual lies within \KFCoreNSigma{} fitted standard deviations of the fitted mean.}
\label{tab:kf_resolutions}
\end{table}

\section{Compute and training cost}
\label{app:compute}

In this appendix, we give the software and timing boundaries of the latency measurements, the component latencies
on three GPU models and the training cost of each pipeline.

\subsection{Inference latency}
\label{app:latency}

The networks run under
Python~\SoftwarePythonVersion{} with PyTorch~\SoftwareTorchVersion{} (CUDA~\SoftwareTorchCudaVersion). The VanillaMF
filter and the MaskFormer track-finders with a rank window run with FlashAttention~\SoftwareFlashAttnVersion. The MaskFormer
track-finders are implemented in hepattn~\citep{hepattn7cfdeeb}. The GNN is
implemented in Acorn~\citep{acorn7e10a43}, and its track builders, also from Acorn~\citep{acorn48b703b}, run with
PyTorch~\SoftwareBuilderTorchVersion{} (CUDA~\SoftwareBuilderCudaVersion). The module-map graph construction (ModuleMap in \cref{tab:refresh_compute}) runs through our forks of ModuleMapGraph~\citep{moduleMapGraph20ef7e1} and its Python interface PyMMG~\citep{pymmg9ae3a7a}. Tracking performance is evaluated with
ACTS~\SoftwarePyactsVersion~\citep{acts2022}. ModuleMapGraph and the track builders of Acorn are CUDA implementations developed within the GNN4ITk project.

Network latency measurements cover the forward pass on GPU-resident inputs with compilation and bf16 mixed precision. The
MaskFormer track-finders are timed after hit filtering, with contiguous decoder masks.\footnote{Decoder
cross-attention masks are stored contiguously in memory, so that PyTorch can use its fused attention kernel, which
speeds up the decoder. The model and the loss are unchanged.} The other algorithms are timed as follows.
ModuleMap starts with the hits on modules of the map, on the CPU, and returns edges on the CPU, including internal transfers.
The track builders start with a scored graph on the GPU. Both connected-components builders return per-hit
labels on the GPU, without the conversion into lists of tracks. FastWalkthrough includes the transfer of the remaining graph to the CPU and the CPU walk, including a
topological sort.

\Cref{tab:refresh_compute}
gives the latency of each component on an NVIDIA H100, an NVIDIA A100 and an NVIDIA RTX 5000 Ada. We apply no pruning or quantisation. Each pipeline latency is the sum of separately timed component medians,
each with its own timing boundary, and is not a measured throughput.

\begin{table}[tbp]
\centering
\small
\resizebox{\linewidth}{!}{\begin{tabular}{lrrrr}
\toprule
Component & H100 NVL & A100 SXM4 & RTX 5000 Ada & Peak [GiB] \\
\midrule
ModuleMap & 43 [38, 64] &  & 117 [98, 161] & 0.92 \\
\addlinespace
GraphMF filter & 88 [76, 108] & 181 [152, 244] & 265 [228, 341] & 5.55 \\
RopeMF filter & 142 [121, 205] & 200 [170, 295] & 233 [205, 325] & 3.12 \\
VanillaMF filter & 42 [39, 48] & 57 [53, 65] & 99 [91, 113] & 2.45 \\
\addlinespace
GNN & 29 [25, 38] & 198 [156, 299] & 178 [146, 249] & 5.93 \\
GraphMF track-finder & 37 [31, 52] & 82 [71, 114] & 100 [82, 143] & 2.82 \\
GraphMF-kNN track-finder & 144 [98, 207] & 244 [199, 365] & 268 [203, 423] & 6.28 \\
RopeMF track-finder & 145 [116, 185] & 261 [229, 343] & 338 [292, 443] & 7.94 \\
RopeMF track-finder, no filter & 351 [302, 439] &  &  & 15.31 \\
VanillaMF, window 512 & 93 [78, 119] & 194 [173, 235] & 261 [234, 323] & 7.53 \\
VanillaMF & 108 [92, 137] & 212 [190, 257] & 277 [249, 341] & 7.53 \\
\addlinespace
CC & 1 [1, 1] & 1 [1, 1] & 1 [1, 1] & 1.04 \\
CC\&JR & 2 [2, 2] & 3 [3, 3] & 2 [2, 2] & 1.09 \\
FastWalkthrough & 29 [25, 36] & 31 [27, 39] & 27 [24, 35] & 1.04 \\
\bottomrule
\end{tabular}
\unskip}
\caption{Component latency at a pileup of 200, rounded to the nearest millisecond. Entries give the median [16th, 84th percentile]
across 32 event medians, each from 40 timed calls. All three GPUs used the same events. The RTX reused the H100
track-finder inputs and GNN edge scores, and the A100 SXM4 (80\,GB) run prepared them independently and omitted ModuleMap.
The final column gives the peak allocated memory on the H100, including resident allocations. RopeMF without
a hit filter was timed on the H100 only. On the A100 and RTX (CUDA compute capability below 9.0), PyTorch~2.10 does
not fuse the GNN's bf16 scatter-add and runs it as a separate kernel with emulated bf16 atomic additions. In a
profile on the A100, this kernel takes \GNNScatterKernelMs{} of the \GNNBfKernelMs~ms per event. Without bf16
mixed precision, the GNN takes \GNNNoAutocastMs~ms there.}
\label{tab:refresh_compute}
\end{table}

In Fig.~\ref{fig:compute_headline}, the tight efficiency and the fake rate are those of
Table~\ref{tab:selection_metrics}, and the $\pT\geq10$~GeV panel uses the calibration scan of
Fig.~\ref{fig:pu200_calibration}. The latencies of GraphMF, RopeMF, VanillaMF and the GNN are measured at earlier checkpoints of the same trainings, and the GNN is timed with an edge-score cut of 0.03. For RopeMF
without a hit filter, the right panels of the figure use the evaluation of Table~\ref{tab:filter_swap}.

\subsection{Training cost}
\label{app:training_cost}

Update counts are not comparable between the pipelines. One MaskFormer update processes one event on each of
four GPUs, one GNN update a single event, and the two losses count different units (particles for the MaskFormer,
edges for the GNN). For the MaskFormers, we sum the logged update times on four A100 GPUs up to update \PUTwoHundredFinalStep{}, without
data loading, validation, checkpointing and the training of the hit filter. This gives about
\RopeMFLoggedGPUHoursAbout{} GPU-hours for RopeMF, \MaskFormerLoggedGPUHoursAbout{} for VanillaMF,
\GraphMFLoggedGPUHoursAbout{} for GraphMF and \DynKnnLoggedGPUHoursAbout{} for GraphMF-kNN. The training jobs of the three hit filters took \HitFilterTrainGPUHours{} A100 GPU-hours. The GNN took \AcornTrainGPUHours{} GPU-hours on \AcornTrainGPUCount{}
\AcornTrainGPUModel{} GPU up to the selected checkpoint, including in-run validation and without the module-map
construction.

\FloatBarrier
\providecommand{\eprint}[2][]{\href{https://arxiv.org/abs/#2}{arXiv:#2}}
\bibliographystyle{iopart-num}
\bibliography{refs}

\end{document}